\documentclass[useAMS,usenatbib,longauth]{aa}

\usepackage{txfonts}
\usepackage[T1]{fontenc}
\usepackage{ae,aecompl}
\usepackage{newtxtext,newtxmath}
\usepackage{graphicx}	
\usepackage{amsmath}	
\usepackage{euclid} 
\usepackage{silence} 
\usepackage{soul}
\usepackage[dvipsnames]{xcolor}
\usepackage[switch, modulo]{lineno} 
\usepackage{multirow} 
\usepackage{booktabs} 
\usepackage{rotating} 
\usepackage[normalem]{ulem} 

\usepackage[pdfpagelabels=false]{hyperref}	
\hypersetup{colorlinks=true,linkcolor=blue,citecolor=blue,filecolor=blue,urlcolor=blue,}

\makeatletter
\renewcommand*\aa@pageof{, page \thepage{} of \pageref*{LastPage}}
\makeatother
\begin{document}
\label{firstpage}

\defcitealias{Umetsu2026}{U26}
\defcitealias{Gavazzi2026}{G26}


\title{CHEX-MATE: Unveiling the connection between Cluster Mergers and Diffuse Radio Emission from Weak Lensing}


\author
{L.~Ingoglia\orcid{0000-0002-7587-0997}\thanks{\email{lorenzo.ingoglia@inaf.it}}\inst{\ref{aff1},\ref{aff2}}
\and R.~Cassano\orcid{0000-0003-4046-0637}\inst{\ref{aff1}}
\and K.~Umetsu\orcid{0000-0002-7196-4822}\inst{\ref{aff3}}
\and R.~Gavazzi\orcid{0000-0002-5540-6935}\inst{\ref{aff4},\ref{aff5}}
\and C.~Giocoli\orcid{0000-0002-9590-7961}\inst{\ref{aff6},\ref{aff7}}
\and M.~Balboni\orcid{0009-0001-3048-0020}\inst{\ref{aff2},\ref{aff8}}
\and G.~F.~Lesci\orcid{0000-0002-4607-2830}\inst{\ref{aff1},\ref{aff2}}
\and N.~Okabe\orcid{0000-0003-2898-0728}\inst{\ref{aff9},\ref{aff10},\ref{aff11}}
\and L.~Moscardini\orcid{0000-0002-3473-6716}\inst{\ref{aff2},\ref{aff6},\ref{aff7}}
\and A.~Botteon\orcid{0000-0002-9325-1567}\inst{\ref{aff1}}
\and L.~Trobbiani\inst{\ref{aff1},\ref{aff2}}
\and J.~Sayers\orcid{0000-0002-8213-3784}\inst{\ref{aff12}}
\and A.~Bonafede\orcid{0000-0002-5068-4581}\inst{\ref{aff1},\ref{aff2}}
\and L.~Chappuis\inst{\ref{aff13}}
\and D.~Eckert\inst{\ref{aff14}}
\and S.~Ettori\orcid{0000-0003-4117-8617}\inst{\ref{aff6},\ref{aff7}}
\and F.~Gastaldello\orcid{0000-0002-9112-0184}\inst{\ref{aff8}}
\and M.~Gitti\orcid{0000-0002-0843-3009}\inst{\ref{aff1},\ref{aff2}}
\and L.~Lovisari\inst{\ref{aff8}}
\and G.~W.~Pratt\inst{\ref{aff15}}
\and M.~Rossetti\orcid{0000-0002-9775-732X}\inst{\ref{aff8}}
}

\institute{INAF, Istituto di Radioastronomia, Via Piero Gobetti 101, 40129 Bologna, Italy\label{aff1}
\and
Dipartimento di Fisica e Astronomia "Augusto Righi" - Alma Mater Studiorum Universit\`a di Bologna, via Piero Gobetti 93/2, 40129 Bologna, Italy\label{aff2}
\and
Academia Sinica Institute of Astronomy and Astrophysics (ASIAA), No. 1, Section 4, Roosevelt Road, Taipei 106319, Taiwan\label{aff3}
\and
Laboratoire d'Astrophysique de Marseille, Aix-Marseille Univ., CNRS, CNES, Marseille, France\label{aff4}
\and
Institut d'Astrophysique de Paris, UMR 7095, CNRS \& Sorbonne Universit\'e, 98 bis Boulevard Arago, 75014 Paris, France\label{aff5}
\and
INAF, Osservatorio di Astrofisica e Scienza dello Spazio di Bologna, Via Piero Gobetti 93/3, 40129 Bologna, Italy\label{aff6}
\and
INFN, Sezione di Bologna, Viale Berti Pichat 6/2, 40127 Bologna, Italy\label{aff7}
\and
INAF, IASF Milano, Via Alfonso Corti 12, 20133 Milano, Italy\label{aff8}
\and
Department of Physical Science, Hiroshima University, 1-3-1 Kagamiyama, Higashi-Hiroshima, Hiroshima 739-8526, Japan\label{aff9}
\and
Hiroshima Astrophysical Science Center, Hiroshima University, 1-3-1 Kagamiyama, Higashi-Hiroshima, Hiroshima 739-8526, Japan\label{aff10}
\and
Core Research for Energetic Universe, Hiroshima University, 1-3-1 Kagamiyama, Higashi-Hiroshima, Hiroshima 739-8526, Japan\label{aff11}
\and
California Institute of Technology, 1200 East California Boulevard, Pasadena, CA 91125, USA\label{aff12}
\and
Universit\'e Paris-Saclay, CEA, 91190 Gif-sur-Yvette, France\label{aff13}
\and
Department of Astronomy, University of Geneva, Ch. d'Ecogia 16, 1290 Versoix, Switzerland\label{aff14}
\and
Universit\'e Paris-Saclay, Universit\'e Paris Cit\'e, CEA, CNRS, AIM, 91191 Gif-sur-Yvette, France\label{aff15}}




\abstract
{
Diffuse radio emission in galaxy clusters is thought to be powered by turbulence and shocks generated during mergers, yet the underlying mechanisms remain poorly understood. Recent LOFAR observations have detected radio haloes in clusters that appear only moderately disturbed in X-ray maps, suggesting that the halo--merger connection spans a wider range of dynamical states than the classical picture implies.
}{
We use weak lensing (WL) mass maps and shear profiles to characterise, at the population level, the projected mass distribution of galaxy clusters with and without diffuse radio emission, and to assess whether WL observables provide a complementary diagnostic of the merger activity associated with radio haloes.
}{
We analyse 33 CHEX-MATE clusters covered by LoTSS-DR3 and MeerKAT radio observations, using the AMALGAM shear catalogues with background galaxies selected in colour--colour space or, for 11 clusters, with an empirical cluster-membership score. We reconstruct convergence maps and detect projected substructures with a selection calibrated for each cluster on simulated 2:1 mergers. We measure the apparent separations between the X-ray peak, the brightest cluster galaxy, and the main WL peak, and the $\kappa$-aperture ratio between the two most significant WL peaks. We fit the stacked shear profiles with a truncated NFW plus two-halo model, constraining mass, concentration, and miscentring offset scale jointly, with the offset scale anchored by the measured separations between the stacking centre and the WL centre.
}{
All three separations correlate with the X-ray disturbance parameter, $D$, most strongly the WL-to-X-ray separation ($\rho_{\mathrm{S}} = 0.53 \pm 0.05$, $p = 0.002$), followed by the X-ray-to-optical ($\rho_{\mathrm{S}} = 0.52 \pm 0.01$, $p = 0.003$) and WL-to-optical ($\rho_{\mathrm{S}} = 0.42 \pm 0.05$, $p = 0.019$) separations. The $\kappa$-aperture ratio of the 17 clusters with two WL peaks also correlates with $D$ ($\rho_{\mathrm{S}} = 0.63 \pm 0.15$, $p = 0.006$), including at fixed peak separation in units of the map resolution. In the stacked profiles, relaxed and disturbed clusters, defined relative to the sample median of $D$, differ mainly in offset scale ($\sigma_{\mathrm{off}} = 0.038 \pm 0.021$ and $0.119 \pm 0.021$~cMpc, $2.7\,\sigma$). Their concentrations ($c_{200\mathrm{c}} = 3.51 \pm 0.46$ and $2.47 \pm 0.43$) differ by $1.6\,\sigma$, compared with $2.4\,\sigma$ when miscentring is not modelled. Clusters hosting giant radio haloes have a larger offset scale than those hosting mini haloes ($0.131 \pm 0.026$ against $0.043 \pm 0.027$~cMpc, $2.3\,\sigma$), but a similar concentration ($2.19 \pm 0.41$ and $2.15 \pm 0.63$).
}{
Apparent centre separations, projected substructure, and the miscentring of stacked profiles all follow the X-ray dynamical state of our sample, showing that weak lensing is a complementary gravitational probe of cluster mass structure. Giant radio haloes are preferentially found in clusters with large offsets between their X-ray and mass centres, in line with the merger--radio halo connection, although this result relies on small radio subsamples that largely overlap with the disturbed population.
}




\authorrunning{L. Ingoglia et al.}
\titlerunning{CHEX-MATE radio - weak lensing}
\maketitle


\section{Introduction} \label{sec: Introduction}

Galaxy clusters are the most massive gravitationally bound structures in the Universe and, as such, serve as powerful laboratories for studying both the physics of the intracluster medium (ICM) and the large-scale assembly of cosmic structure. Their radio emission arises from two distinct components: discrete sources powered by active galactic nuclei (AGN) and diffuse non-thermal emission that is physically associated with the ICM itself. This second component, fainter, more extended, and spectrally steeper than AGN emission, is notoriously difficult to detect due to its low surface brightness \citep[e.g.,][]{Feretti2012, vanWeeren2019}.

Diffuse cluster radio emission is commonly classified into radio haloes, mini haloes, and radio relics. Radio haloes are found near cluster centres, co-spatial with the hot X-ray-emitting gas, and are thought to trace turbulence in the ICM. Mini haloes are smaller diffuse radio sources located around the brightest cluster galaxy in relaxed, cool-core clusters, typically extending over a few hundred kiloparsecs. Radio relics, by contrast, are typically peripheral, arc-shaped structures associated with merger-driven shock waves propagating through the cluster outskirts. In all cases, the emission is powered by relativistic electrons diffusing in cluster-scale magnetic fields, and the origin of these non-thermal components remains a matter of active debate \citep{Feretti2012, Brunetti2014, vanWeeren2019, Cuciti2022, Cassano2023}.

The leading theoretical picture for radio haloes links their formation to turbulent re-acceleration \citep{Brunetti2001, Petrosian2001}: cluster mergers inject
turbulence on large scales, which cascades to smaller scales and accelerates particles through wave--particle interactions \citep{Brunetti2014}. This scenario predicts a strong link between the presence of radio haloes and the dynamical activity of their host clusters, a prediction well supported by statistical studies correlating radio halo occurrence with X-ray morphological disturbance \citep{Cassano2010, Cuciti2021}. Megaparsec-scale radio haloes are preferentially found in clusters with high centroid shifts and low X-ray concentration, both being indicators of an unrelaxed dynamical state, and they tend to disappear in systems that appear relaxed in X-rays \citep{Brunetti2009}.

However, not all merging clusters show radio haloes \citep{Venturi2008, Cassano2023}, and how efficiently merger energy is converted into non-thermal emission through turbulent re-acceleration is still not well understood. Moreover, recent deep MeerKAT and LOFAR observations have revealed large-scale diffuse radio emission in clusters spanning a much wider range of dynamical states than previously recognised, including systems that appear relatively relaxed based on their X-ray morphology \citep{Bonafede2014, Cassano2023, Biava2024, vanWeeren2024, vanWeeren2026}.

These discoveries have considerably complicated the traditional picture, suggesting that X-ray morphology alone may not capture all forms of dynamical perturbation, that lower-power diffuse emission can also be generated by minor mergers or gas sloshing, and that the distinction between giant radio haloes, mini haloes, and other forms of diffuse cluster radio emission may not always be clear-cut. Understanding the origin of these systems and the connection between diffuse radio emission and the cluster dynamical state is one of the main motivations of the present work.

A complementary and physically distinct probe of cluster dynamics is provided by weak gravitational lensing (WL). Unlike X-ray or radio observations, which respond directly to the baryonic and non-thermal components, WL traces the projected total mass distribution, dominated by dark matter, through the distortion of background galaxy shapes. This makes WL particularly suitable for dynamical studies: it is sensitive to the total matter distribution regardless of the thermodynamic state of the gas, it does not require the assumption of hydrostatic equilibrium, and it can resolve the dark matter substructure in merging systems \citep[e.g.,][]{Clowe2004, OkabeUmetsu2008, Okabe2014, Medezinski2016, Finner2025}. Despite these advantages, WL studies of the radio halo--merger connection have been limited. Most WL analyses of clusters with diffuse radio emission have focused on individual well-known systems \citep[e.g.,][]{Okabe2010, Finner2021, HyeongHan2024, HyeongHan2025}. Population-level studies of the connection between radio halo hosts and their dynamical states have not yet been performed with a well-defined, uniformly observed sample.

In this work, we present a WL analysis of 33 galaxy clusters from the CHEX-MATE survey \citep{CHEXMATE2021}, combining radio classifications from the LOFAR Two-metre Sky Survey third data release \citep[LoTSS-DR3;][]{Shimwell2026} and targeted MeerKAT observations \citep{Balboni2026} with weak lensing mass maps and shear profiles reconstructed from the AMALGAM shear catalogues \citep[][hereafter G26]{Gavazzi2026}. We adopt the background source samples of the AMALGAM weak lensing analysis of \citet[][hereafter U26]{Umetsu2026}. That work calibrated the WL masses of the 41 CHEX-MATE-AMALGAM clusters, constrained their concentration--mass--redshift relation, and used the separations between the X-ray and WL peaks as qualitative diagnostics of the projected mass distribution. Here, we use the same data to relate the projected mass structure to the dynamical state and to the diffuse radio emission of the clusters. We calibrate the detection of projected substructures in the convergence maps with simulated mergers, measure the WL positional uncertainties, and constrain the concentration and miscentring of cluster populations jointly from stacked shear profiles. By comparing clusters with giant radio haloes, mini haloes, and no detected diffuse emission, we aim to quantify how the projected dark matter distribution, as characterised by apparent centre separations, $\kappa$-aperture ratios, concentration, and miscentring, differs between these populations. We pay particular attention to the interplay between the radio-based and X-ray-based dynamical classifications and to the systematic effects introduced by centring choices in disturbed systems.

Our analysis is part of the broader CHEX-MATE science programme, but the methodology developed here is designed to scale naturally to the upcoming \Euclid data releases \citep{Laureijs11, Scaramella-EP1, EuclidSkyOverview}, which will provide deep, wide-field shear measurements for a much larger cluster sample.

The paper is organised as follows. Section~\ref{sec: Data} describes the data sets and cluster catalogues. In Sect.~\ref{sec: Lensing measurements}, we detail the WL measurements and reconstruction techniques. In Sect.~\ref{sec: Simulated mergers}, we use simulated mergers to calibrate the detection of projected substructures and to characterise the positional accuracy of the WL peaks. Results are presented in Sect.~\ref{sec: Results}, and summarised in Sect.~\ref{sec: Conclusion}.

We adopt a flat $\Lambda$CDM cosmology consistent with \textit{Planck} 2018 results \citep{Planck2018}, with parameters $H_{0} = 67.66~\mathrm{km\,s^{-1}\,Mpc^{-1}}$, $\Omega_{\mathrm{b},0} = 0.049$, $\Omega_{\mathrm{m},0} = 0.3111$, $n_{\mathrm{s}} = 0.9665$, and $\sigma_{8} = 0.8102$. All distances and derived quantities are computed within this cosmological framework. $R_{\Delta\mathrm{c}}$, $M_{\Delta\mathrm{c}}$, and $c_{\Delta\mathrm{c}}$ denote the radius, mass, and concentration measured within a sphere of overdensity $\Delta$ times the critical density of the Universe at the cluster redshift. Physical distances are quoted in proper units and comoving distances are indicated by a ``c'' prefix.



\section{X-ray, radio, and optical observations} \label{sec: Data}

\begin{figure*}[ht!]
    \centering
    \includegraphics[width=\textwidth]{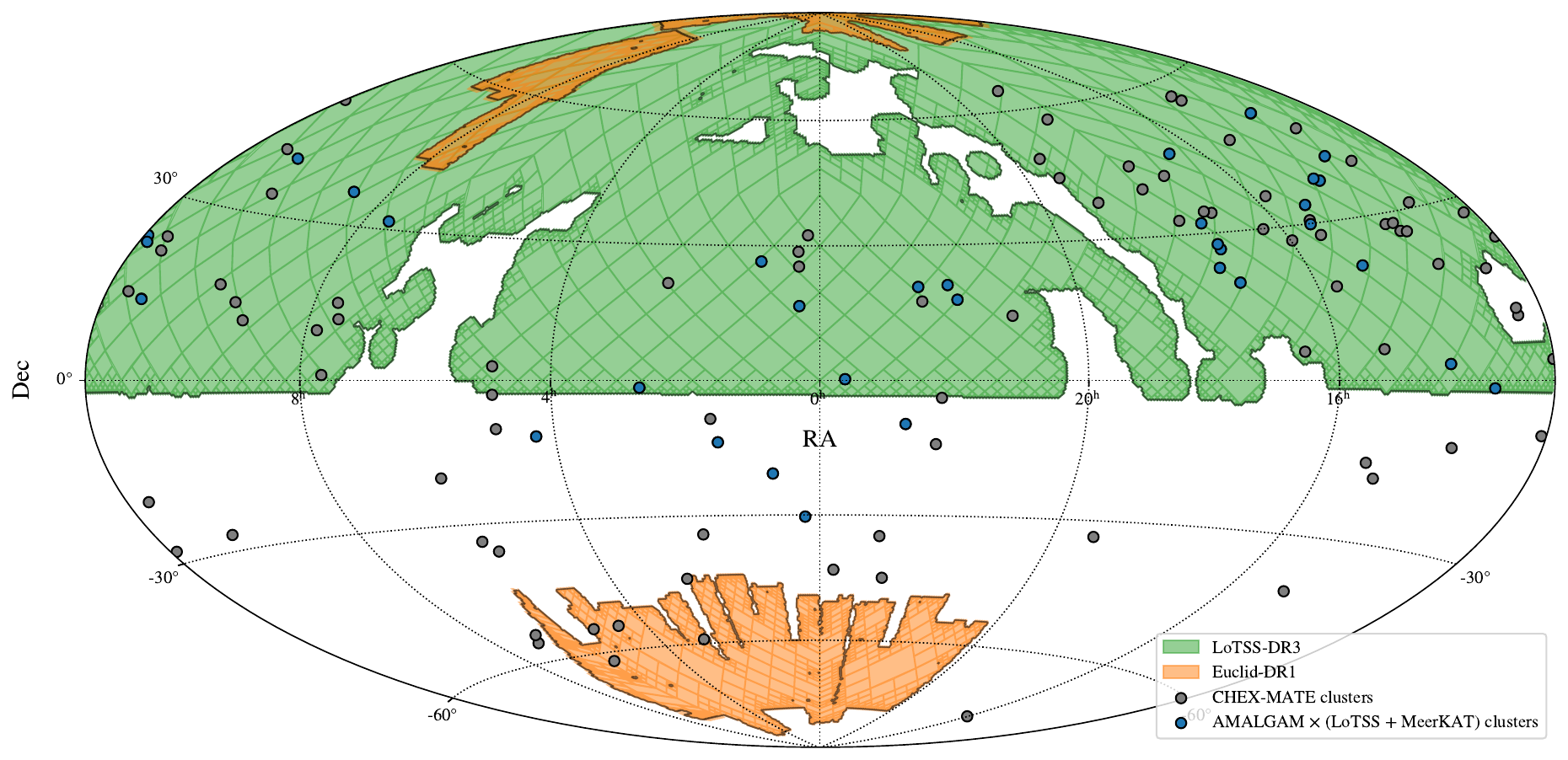}
    \caption{Sky coverage of the surveys and cluster samples used in this work, shown in equatorial coordinates. The \Euclid DR1 footprint is also shown for reference: its partial overlap with the current radio survey coverage, combined with its superior WL depth and resolution, makes it a prime data set for extending this type of analysis to larger and higher-redshift cluster samples.}
    \label{fig: sky_coverage}
\end{figure*}

In this work, we use the CHEX-MATE cluster sample to investigate the connection between the diffuse radio emission observed in merging systems and the distribution of total mass traced by weak gravitational lensing. We focus on the CHEX-MATE clusters covered by the AMALGAM data products and by the latest release of LoTSS or by MeerKAT observations. The sky coverage of all surveys and cluster samples used in this work is shown in equatorial coordinates in Fig.~\ref{fig: sky_coverage}.

\subsection{The CHEX-MATE cluster sample} \label{sec: The CHEX-MATE sample}

CHEX-MATE is an \textit{XMM-Newton} Heritage Programme designed to obtain homogeneous and deep X-ray observations of a minimally biased, signal-to-noise-selected sample of galaxy clusters detected by the \textit{Planck} satellite via the Sunyaev--Zeldovich (SZ) effect \citep{Planck2016}. A full description of the survey design, selection criteria, and scientific objectives is provided in \citet{CHEXMATE2021}.

\begin{figure}[ht!]
    \centering
	\includegraphics[width=\columnwidth]{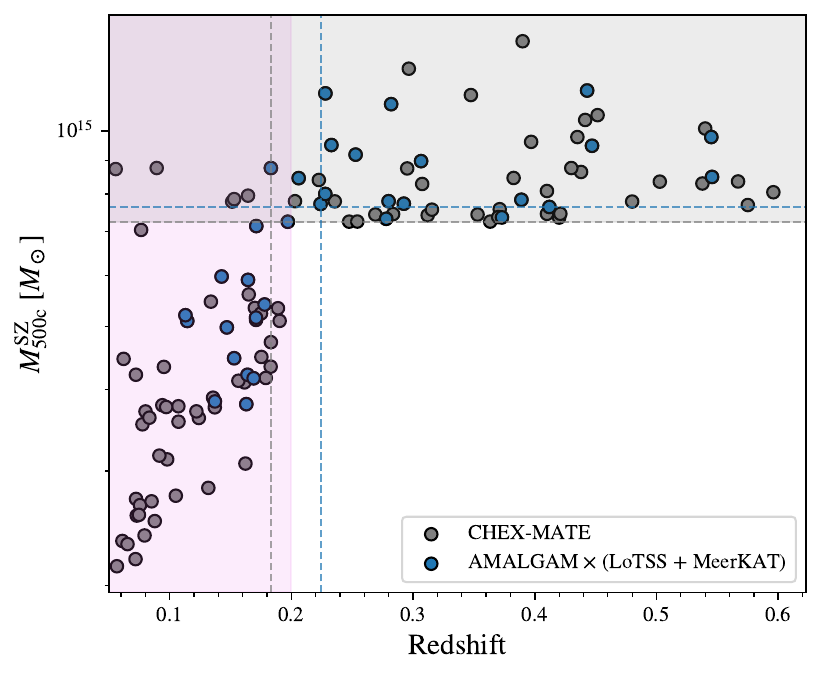}
    \caption{SZ mass--redshift distribution of the CHEX-MATE sample and the AMALGAM subsample. The purple and grey shaded regions indicate the Tier~1 ($z < 0.2$) and Tier~2 ($M_{500\mathrm{c}}^{\mathrm{SZ}} > 7.25 \times 10^{14}~M_\odot$) cluster populations, respectively. The grey and blue dashed lines show the medians of the CHEX-MATE sample and AMALGAM subsample, respectively.}
    \label{fig: massSZ_redshift_distribution}
\end{figure}

The sample consists of 118 galaxy clusters selected through their \textit{Planck} SZ signal, with a detection threshold of signal-to-noise ratio (S/N) larger than 6.5, and is divided into two well-defined tiers. Tier~1 includes 61 clusters located at low redshift ($0.05 < z < 0.2$) and in the northern sky (Dec $> 0$), with masses in the range $2 \times 10^{14}~M_\odot < M_{500\mathrm{c}}^{\mathrm{SZ}} < 9 \times 10^{14}~M_\odot$. This subsample provides an unbiased view of the population of massive clusters in the local Universe. Tier~2 comprises 61 of the most massive clusters in the sky ($M_{500\mathrm{c}}^{\mathrm{SZ}} > 7.25 \times 10^{14}~M_\odot$), extending out to $z = 0.6$, and includes some of the most extreme systems formed earlier in the history of cosmic structure formation. Four clusters are shared between the two tiers. The distributions in mass and redshift of the two tiers are shown in Fig.~\ref{fig: massSZ_redshift_distribution}.

\subsubsection{AMALGAM shear catalogues} \label{sec: AMALGAM}

For the weak lensing analysis, we use the AMALGAM shear catalogues produced within the CHEX-MATE collaboration \citepalias{Gavazzi2026}, and the background source samples and WL analysis of \citetalias{Umetsu2026}. Galaxy shapes are measured from deep, high-quality imaging in at least two optical bands obtained with Subaru/Suprime-Cam and CFHT/MegaCam. The CHEX-MATE-AMALGAM sample comprises the 41 CHEX-MATE clusters covered by the current AMALGAM data products \citepalias{Umetsu2026}, without any selection on the WL signal: 15 from Tier~1, 24 from Tier~2, and two clusters that meet both tier definitions.

Source redshifts are estimated by matching the multi-band photometry of each source to the 30-band COSMOS catalogue over the 2~deg$^2$ field \citep{Laigle2016}, which provides the moments of its redshift distribution. The same matching provides, for each source, the first two moments of the lensing efficiency and an empirical cluster-membership score, $S_{\rm mem}$, used for the background selection. Full details of the image processing, shape measurements, multi-band photometry, redshift estimation, and catalogue construction for AMALGAM are presented in \citetalias{Gavazzi2026}. The weak lensing mass calibration for the CHEX-MATE-AMALGAM sample is presented in \citetalias{Umetsu2026}.


\subsubsection{Classification of cluster dynamical states}
\label{sec: Classification of cluster dynamical states}

X-ray observations provide direct insight into the dynamical state of galaxy clusters through morphological diagnostics. A comprehensive morphological analysis of the CHEX-MATE sample is presented in \citet{Campitiello2022}, who measured the light concentration parameter $c$ \citep{Santos2008}, the centroid shift $w$ \citep{Poole2006, Maughan2008}, and the power ratios $P_2 / P_0$ and $P_3 / P_0$ \citep{BuoteTsai1995}. These indicators are combined into a single parameter, $M_\mathrm{C}$, quantifying the degree of relaxation of each cluster. Among these, $c$ and $w$ are the most robust diagnostics, carrying ${\sim}\,78\%$ of the total morphological variance and showing orientation-induced systematic errors of only $7\%$ and $48\%$, compared to $180\%$ and $263\%$ for $P_2/P_0$ and $P_3/P_0$, respectively \citep{Campitiello2022}. Power ratios are also considerably harder to constrain from photon-limited real data than from the noise-free conditions of hydrodynamical simulations, as they are strongly affected by Poisson noise and background subtraction \citep{Weissmann2013}.

In this work, we adopt a $c$--$w$ classification scheme to characterise the dynamical state of our sample, following the methodology of \citet{Cuciti2023}, with the $c$ and $w$ values of \citet{Campitiello2022}.
Appendix~\ref{sec: D vs M} shows that $c$ and $w$ alone capture most of the information encoded in $M_\mathrm{C}$, which motivates our choice to measure the dynamical disturbance from these two indicators only.
Specifically, we characterise the cluster dynamical state using the disturbance parameter $D$ \citep{Cuciti2021}, defined as the orthogonal projection onto the best-fitting linear relation between the normalised light concentration, $c_{\rm norm}$, and the normalised centroid shift, $w_{\rm norm}$. The normalised quantities are computed as
\begin{equation}
X_{\rm norm} = \frac{\log(X) - \log(X)_{\rm min}}{\log(X)_{\rm max} - \log(X)_{\rm min}} \, ,
\end{equation}
where $X$ is either $c$ or $w$. The disturbance parameter is then computed relative to the best-fitting relation
\begin{equation}
c_{\rm norm} = m \times w_{\rm norm} + q \, .
\label{eq: Disturbance}
\end{equation}

\begin{figure}[ht!]
\centering
\includegraphics[width=\columnwidth]{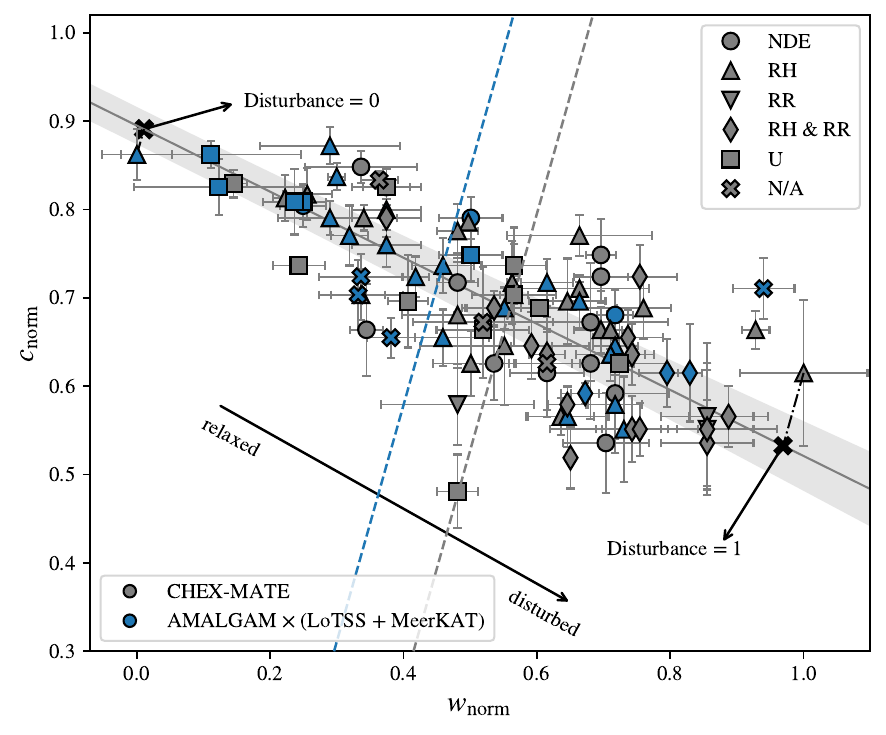}
\caption{Distribution of the normalised light concentration ($c_{\rm norm}$) and centroid shift ($w_{\rm norm}$)
of the CHEX-MATE sample and the AMALGAM subsample. Clusters are shown with different symbols corresponding to their radio classification. Radio classes are: RH (radio halo), RR (radio relic), RH\,\&\,RR (both), NDE (no diffuse emission), U (uncertain), and N/A (classification not applicable).
The grey line shows the best-fitting BCES regression line, while the grey and blue dashed lines represent the median disturbance of the CHEX-MATE sample and AMALGAM subsample, respectively.}
\label{fig: cnorm_vs_wnorm_regression_ref}
\end{figure}

The BCES \citep[][standing for Bivariate Correlated Errors and intrinsic Scatter]{AkritasBershady1996, Nemmen2012} fit to the complete CHEX-MATE sample gives $m = -0.374 \pm 0.033$ and $q = 0.895 \pm 0.021$. Figure~\ref{fig: cnorm_vs_wnorm_regression_ref} shows the distribution of the CHEX-MATE clusters in the $c_{\rm norm}$--$w_{\rm norm}$ plane, together with the best-fitting linear relation. Clusters in our sample are then classified as relaxed or disturbed by splitting the distribution of the disturbance at its median value $D = 0.47$. Table~\ref{tab: general cluster properties} gives the dynamical state of the clusters along with the $c$, $w$, and $D$ parameters.

While the complete CHEX-MATE sample provides a representative view of massive and dynamically active galaxy clusters, the AMALGAM subsample shows, on average, a more relaxed dynamical state (median $D = 0.47$) compared to the parent CHEX-MATE population ($D = 0.59$). This X-ray-based morphological classification is used throughout the paper to investigate correlations between the cluster dynamical state, the presence of diffuse radio emission, and the properties of the weak lensing mass distribution.

\subsection{LOFAR Two-metre Sky Survey and MeerKAT} \label{sec: LoTSS + MeerKAT}

The LOFAR Two-metre Sky Survey (LoTSS; \citealt{Shimwell2017, Shimwell2019, Shimwell2022}) is a deep, high-resolution low-frequency radio survey conducted with the LOw-Frequency ARray (LOFAR; \citealt{vanHaarlem2013}) at 144~MHz. The third LoTSS data release covers 88\% of the northern sky \citep{Shimwell2026}. In the LoTSS-DR3 footprint, 82 CHEX-MATE clusters are covered, of which 26 also belong to the AMALGAM sample.

We complete the southern hemisphere radio coverage using MeerKAT 1.28~GHz data \citep{Jonas2016}, combining public observations from the MeerKAT Galaxy Cluster Legacy Survey \citep[MGCLS;][]{Knowles2022} with proprietary data for 12 additional clusters, as described in \citet{Balboni2026}. In total, seven AMALGAM clusters are currently covered by these observations.

Of the 41 CHEX-MATE-AMALGAM clusters, the 33 covered by LoTSS-DR3 (26) or MeerKAT (7) form the sample analysed in this work.

\subsubsection{Classification of cluster diffuse emissions} \label{sec: classification of cluster diffuse emissions}

Diffuse radio emission in galaxy clusters is commonly classified according to its location, morphology, spatial extent, and spectral properties. The main classes include radio haloes and radio relics. Radio haloes are typically located in cluster centres and trace turbulent regions of the intracluster medium, while radio relics are generally found in the outskirts and are associated with merger-driven shock waves \citep[e.g.,][]{vanWeeren2019}.
Recent systematic studies based on LOFAR and MeerKAT observations have considerably improved the identification and classification of the diffuse sources in the CHEX-MATE sample \citep{Botteon2022, Balboni2026}.

\begin{figure}[ht!]
\centering
\includegraphics[width=\columnwidth]{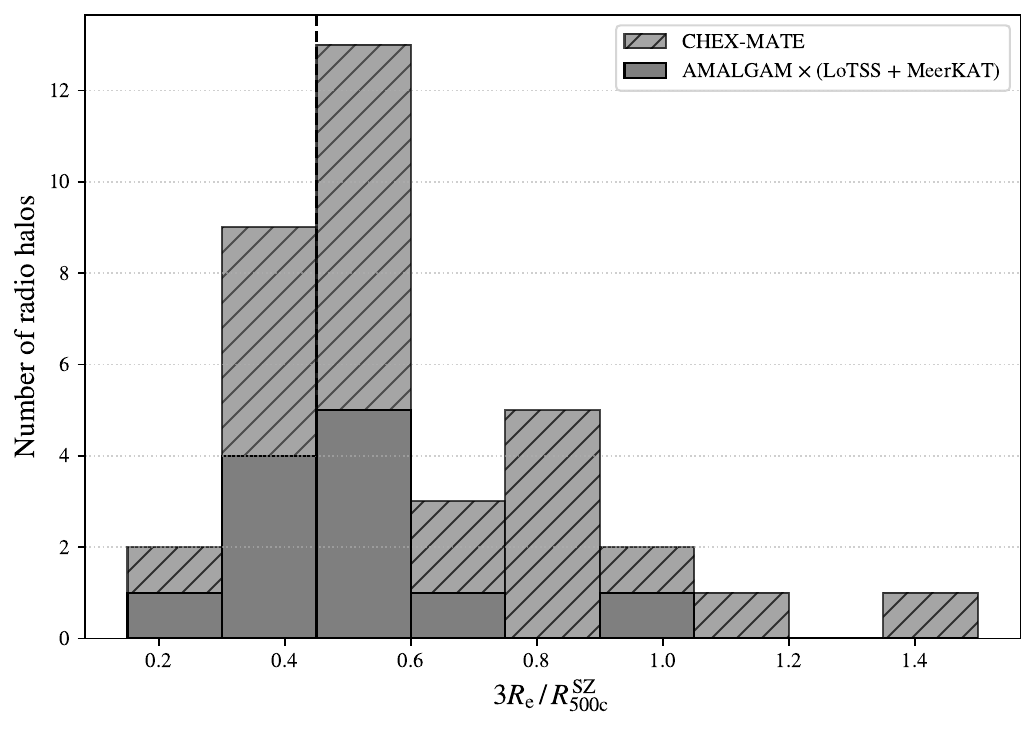}
    \caption{Distribution of radio halo sizes for the radio haloes with a measured $R_{\rm e}$ among the 95 CHEX-MATE clusters with radio coverage and the AMALGAM subsample. The dashed vertical line shows the limit $3R_{\rm e}/R_{500\mathrm{c}}^{\mathrm{SZ}} = 0.45$.}
    \label{fig: Re_R500_histogram}
\end{figure}

To further refine the classification of diffuse radio emission, radio haloes are subdivided into mini haloes, which are confined to the cluster core, and giant haloes, which extend over megaparsec scales.
We note that the increasing sensitivity of LOFAR and MeerKAT is progressively blurring the boundaries between these classes, and the distinction based on size alone may not fully capture the physical origin of the emission \citep[e.g.,][]{Botteon2022}. We nevertheless retain this terminology for practical purposes, as it allows a coarse but useful separation of the halo population in our sample.
We characterise the size of the emission using the effective radius $R_{\rm e}$, derived from radio halo surface brightness models, and normalise it by $R_{500\mathrm{c}}^{\mathrm{SZ}}$. The radio halo size distribution is shown in Fig.~\ref{fig: Re_R500_histogram}.

Clusters of our sample with $3 R_{\rm e}/R_{500\mathrm{c}}^{\mathrm{SZ}} > 0.45$ are classified as hosting giant radio haloes, corresponding to megaparsec-scale emission.
This criterion is preferred over a fixed physical scale threshold because $R_{\rm e}/R_{500\mathrm{c}}^{\mathrm{SZ}}$ encodes the spatial extent of the emission relative to the cluster size.
Systems with smaller extents are visually inspected, and classified as mini haloes when the emission is confined to the cluster core, or as giant haloes otherwise (A697, A1758, and A2034). The values of $R_{\rm e}$ are listed in Table~\ref{tab: general cluster properties}. For LoTSS-DR3 clusters without available size measurements, the classification is based solely on visual inspection of the radio emission.
Two clusters lack a size measurement due to the low S/N of their diffuse radio emission and are therefore left unclassified.
We note that for clusters classified as mini haloes on the basis of visual inspection alone, the assignment carries additional uncertainty, and the observed trend that all five mini-halo hosts in our sample fall in the relaxed dynamical category should be interpreted with this caveat in mind.

\begin{figure*}[ht!]
    \centering
	\includegraphics[width=\textwidth]{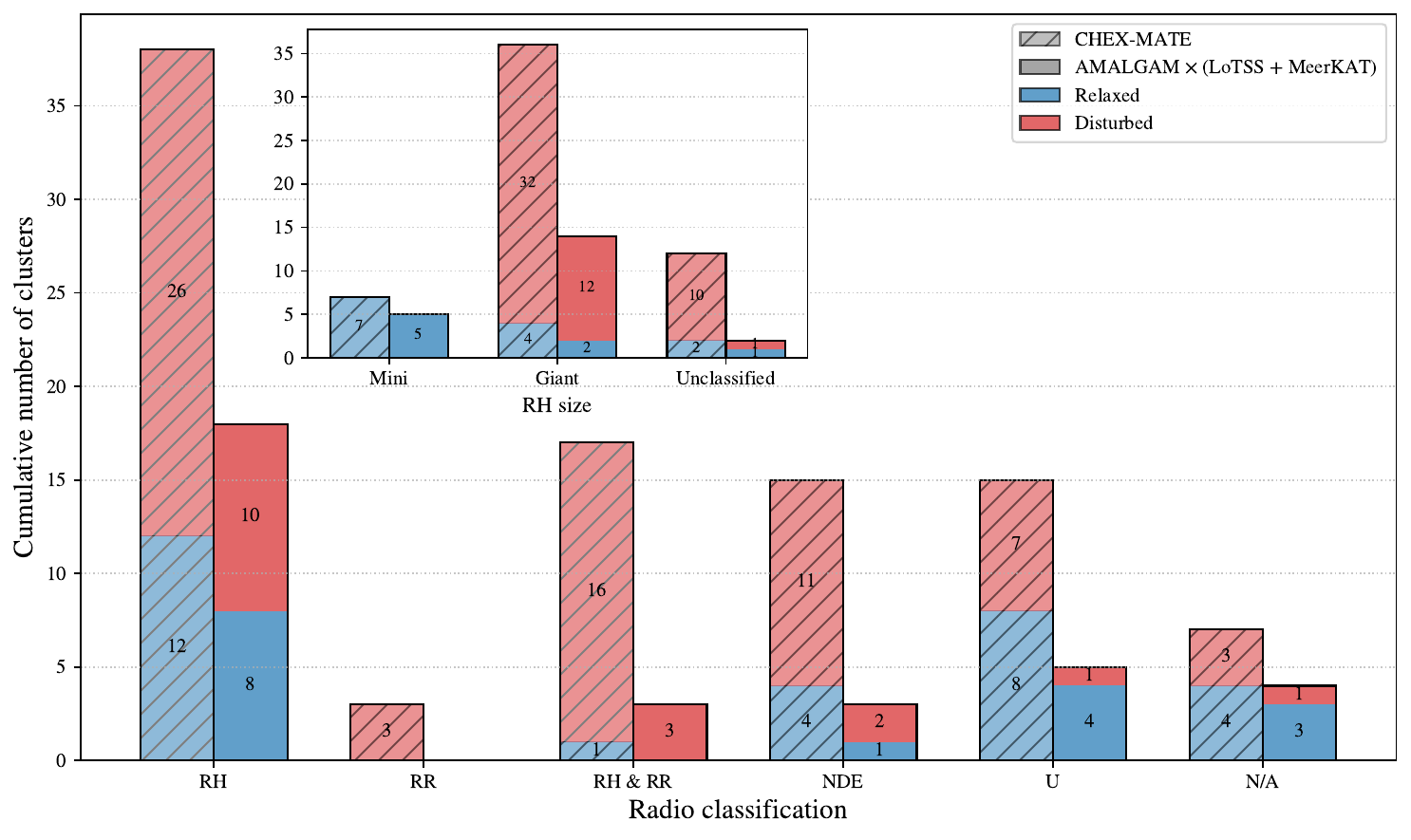}
    \caption{Distribution of diffuse radio emission classifications for the 95 CHEX-MATE clusters with radio coverage and the AMALGAM subsample, split by dynamical state. Radio classes are: RH (radio halo), RR (radio relic), RH\,\&\,RR (both), NDE (no diffuse emission), U (uncertain), and N/A (classification not applicable). The inset shows the classification by radio halo size (mini, giant, unclassified) for clusters hosting a radio halo.}
    \label{fig: classification_historgram}
\end{figure*}

The distribution of the different classes within the CHEX-MATE sample is presented in Fig.~\ref{fig: classification_historgram} and summarised in Table~\ref{tab: general cluster properties}.

\section{Lensing measurements} \label{sec: Lensing measurements}

The gravitational lensing signal produced by a foreground mass, such as a galaxy cluster, leads to distortions in the observed shapes of background galaxies. For a single source plane, the local lensing distortion is described by two quantities: the convergence $\kappa$, which describes isotropic magnification, and the shear $\gamma$, which characterises anisotropic stretching of galaxy images. We present in this section methods to derive the total 1D and 2D matter density distributions from the shear and convergence. For a detailed review of cluster weak lensing formalism, we refer the reader to \citet{BartelmannSchneider2001}, \citet{Schneider2006}, \citet{Kilbinger2015}, and \citet{Umetsu2020}.

\subsection{Lensing formalism} \label{sec: Lensing formalism}

In this section, we consider azimuthally averaged radial profiles, where $R$ is the projected distance from the adopted cluster centre. The azimuthally averaged convergence is related to the azimuthally averaged surface mass density $\Sigma$ at radius $R$ through
\begin{equation}
\Sigma(R) = \kappa(R)\, \Sigma_{\rm cr} \, ,
\label{eq: Sigma}
\end{equation}
where $\Sigma_{\rm cr}$ is the critical surface mass density. The latter is a geometric factor that depends on the relative distances between the observer, the lens, and the background source, and is given by
\begin{equation}
\Sigma_{\rm cr} = \frac{c^2}{4\pi G} \frac{D_{\rm s}}{D_{\rm d} D_{\rm ds}},
\label{eq:Sigma_cr}
\end{equation}
where $D_{\rm s}$, $D_{\rm d}$, and $D_{\rm ds}$ are the angular diameter distances to the source, to the lens (deflector), and between the lens and the source, respectively. For each lens--source pair, $\Sigma_{\rm cr}$ is evaluated directly from the lensing efficiency $\beta \equiv D_{\rm ds}/D_{\rm s}$ provided by the AMALGAM source-redshift products. The lensing efficiency is estimated for each source by matching its multi-band photometry to the COSMOS reference catalogue \citep{Laigle2016}, as detailed in \citetalias{Gavazzi2026}.

The observable quantity used to trace the projected mass distribution is the excess surface mass density, $\Delta \Sigma$, which quantifies the difference between the average surface density enclosed within a radius $R$ and the surface density at that radius. It is related to the azimuthally averaged tangential component of the shear $\gamma_{\rm t}$ by
\begin{equation}
\Delta \Sigma(R) = \gamma_{\rm t}(R)\, \Sigma_{\rm cr} \, .
\label{eq: Delta_Sigma}
\end{equation}

In weak lensing observations, however, we measure the reduced shear, defined as
\begin{equation}
g_{\rm t} = \frac{\gamma_{\rm t}}{1 - \kappa} \, .
\label{eq: g_t}
\end{equation}
When applied to radial profiles, the azimuthally averaged reduced shear is approximated by evaluating Eq.~(\ref{eq: g_t}) with the azimuthally averaged shear and convergence. This is exact for an axisymmetric lens, and a mean-field approximation for a non-axisymmetric mass distribution \citep{Umetsu2026b}.

In the weak lensing regime, where $\kappa \ll 1$, the reduced shear approximates the true shear, $g_{\rm t} \simeq \gamma_{\rm t}$. Under this assumption, the observed excess surface mass density becomes
\begin{equation}
\Delta \Sigma_g(R) = g_{\rm t}(R)\, \Sigma_{\rm cr} \, .
\label{eq:DeltaSigma_obs}
\end{equation}

\subsection{Background selection} \label{sec: Background selection}

A secure selection of background galaxies is essential for cluster weak lensing measurements, as contamination by unlensed foreground or cluster-member galaxies leads to dilution of the shear signal and biased mass estimates \citep[e.g.,][]{BroadhurstTakadaUmetsu2005, Medezinski2010, Okabe2013, Okabe2016}. Specifically, residual cluster-member contamination introduces a radially dependent suppression of the lensing signal that is strongest towards the cluster centre.

We adopt the background samples defined by \citetalias{Umetsu2026} for the CHEX-MATE-AMALGAM clusters, which use one of two selections depending on the available photometry. For the 22 clusters with three or four Subaru/Suprime-Cam or CFHT/MegaCam bands that define a suitable colour--colour space, background galaxies are selected with the colour--colour (CC) method \citep{Medezinski2010, Medezinski2018}. Conservative cuts in this space define two populations of background galaxies, commonly referred to as `blue' and `red', which avoid the locus of foreground and cluster galaxies. For the other 11 clusters (A697, A1068, A1201, A1763, A1902, A2009, A2069, A2254, A2259, A2813, and MACSJ1731), the available bands do not allow a robust CC selection, and background galaxies are instead required to have $S_{\rm mem} < 0.25$ and $\beta > 0$. The score $S_{\rm mem}$ quantifies the enhancement, in multi-band magnitude space, of COSMOS galaxies at the cluster redshift. Low values of this empirical indicator, combined with $\beta > 0$, preferentially select background galaxies \citepalias{Umetsu2026}.

The two selections suppress similar foreground and cluster-member contaminants, but they select different source populations. Their completeness, contamination level, and lensing efficiency have been quantified by \citetalias{Umetsu2026} with stacked diagnostics based on photometric redshifts, cluster membership, and weak lensing signal tests. These background catalogues include the cuts of \citetalias{Umetsu2026} in the shape-measurement band (\texttt{snr\_win}~$> 15$, $21 < m_{\rm shape} < 27$, and \texttt{SPREAD\_MODEL}~$> 0.005$), the quality cuts of the AMALGAM catalogues \citepalias{Gavazzi2026}, and the masking of bad regions.

\subsection{Two-dimensional mass reconstruction} \label{sec: 2D mass reconstruction}

\subsubsection{Gaussian-smoothed convergence maps} \label{sec: Aperture mass maps}

To detect significant mass peaks and characterise the projected substructure of each cluster, we reconstruct two-dimensional mass distributions from the convergence field, $\kappa$, as defined in Eq.~\eqref{eq: Sigma}. As a first step, we estimate the reduced shear components on a $64 \times 64$ regular grid. The grid resolution is chosen such that each pixel contains, on average, two source galaxies. The mean reduced shear component in pixel $j$ is then
\begin{equation}
\langle g_\alpha \rangle_j =
\frac{\sum_i w_{s,i} G(\boldsymbol{\theta}_i - \boldsymbol{\theta}_j) g_{\alpha,i}}
{\sum_i w_{s,i} G(\boldsymbol{\theta}_i - \boldsymbol{\theta}_j)} ,
\label{eq: g_alpha_av}
\end{equation}
where $\alpha = 1,2$ denotes the two components of the reduced shear and $\boldsymbol{\theta}$ the angular position on the sky. The kernel $G(\boldsymbol{\theta}) \propto \exp\left[-\boldsymbol{\theta}^2 / (2\sigma_\mathrm{g}^2)\right]$ is a Gaussian smoothing function, with smoothing scale $\sigma_\mathrm{g}$ chosen such that the corresponding circular aperture contains, on average, ten background galaxies. The associated full width at half maximum is $\mathrm{FWHM} = 2\sqrt{2\ln 2} \sigma_{\mathrm{g}}$. The resulting FWHM ranges from 198 to 661~kpc across the sample. The source weight is defined as
\begin{equation}
w_{\rm s} = \frac{1}{\epsilon_{\rm rms}^2 + \sigma_\epsilon^2} ,
\end{equation}
where $\epsilon_{\rm rms} = 0.28$ is the RMS intrinsic ellipticity per component, and $\sigma_\epsilon$ is the measurement uncertainty on the ellipticity.

We reconstruct convergence maps from the smoothed reduced shear field in Fourier space using the mass inversion method of \citet{KaiserSquires1993}. To reduce artefacts arising from the finite field boundaries, the reduced shear maps are zero-padded on all sides with a width equal to the original map size. Near the cluster centre, $\kappa$ is not negligible, and the reduced shear departs from the shear. We therefore adopt the iterative scheme described in \citet{Kaiser1995} and \citet{SeitzSchneider1996}, which generalises the Kaiser \& Squires inversion beyond the linear approximation. In this approach, the convergence is initialised to zero, and at each iteration, the shear estimate is corrected using the current convergence estimate, following Eq.~(\ref{eq: g_t}). The procedure is iterated until the convergence field changes by less than $0.1\%$ between successive steps (which requires two to eight iterations across the sample).

\subsubsection{Cluster centres}
\label{sec: Weak-lensing cluster centres}

Throughout this work, we consider three reference centre definitions: the peak of the X-ray emission \citep[hereafter the X-ray centre;][]{CHEXMATE2021, Bartalucci2023}, the position of the brightest cluster galaxy \citep[BCG, hereafter the optical centre;][]{WenHan2024}, and the WL centres defined below. In the cluster catalogue of \citet{WenHan2024}, built from the DESI Legacy Imaging Surveys, the BCG is selected as the central massive galaxy of each cluster, based on its $r$, $z$, and $W1$ magnitudes, redshift, and stellar mass, and its spectroscopic redshift is adopted for the cluster when available.

WL centres are identified from S/N$_{\kappa}$ maps derived from the convergence reconstruction. As a first estimate of the noise level for each cluster, we compute the standard deviation of the B-mode convergence map, $\sigma_{\rm B}$, which provides an estimate of the shape-noise contribution in the absence of a true lensing signal. This noise level is used to define the significance contours in the convergence maps.

To obtain a more robust estimate of the noise, we generate pixel-level noise maps from 1000 bootstrap realisations of the source catalogue. In each realisation, we rotate the ellipticity of each source by a random angle and randomly reassign the source positions, which removes the coherent lensing signal while preserving the source density, weights, and ellipticity distribution. We reconstruct the corresponding convergence maps with the same smoothing and padding as the observed map. The standard deviation of these realisations at each pixel provides an empirical estimate of the local noise level and of the pixel-level convergence S/N.

For any pixel region $\mathcal{R}$, we define the region-integrated significance as
\begin{equation}
\mathrm{S/N}_\kappa^{(\mathcal{R})} = \frac{\sum_j w_j\, \kappa_{{\rm E},j}}{\left(\sum_j w_j\right) \sigma_{\mathcal{R}}} \, ,
\label{eq: SNR_kappa_region}
\end{equation}
where the sum runs over pixels $j$ within $\mathcal{R}$, $w_j = 1/\sigma_{\kappa,j}^2$ is the inverse-variance weight of pixel $j$ from the bootstrap noise map, and $\sigma_{\mathcal{R}}$ is the standard deviation, across the 1000 bootstrap realisations, of the inverse-variance-weighted mean convergence within $\mathcal{R}$.

We define the WL centre as the S/N$_{\kappa}$-weighted centroid of the E-mode convergence map within $R_{500{\rm c}}^{\rm SZ}$ of the X-ray centre, and $\mathrm{S/N}_\kappa^{< R_{500{\rm c}}^{\rm SZ}}$ as the corresponding region-integrated significance within this aperture. Since it averages over the full projected mass distribution within $R_{500{\rm c}}^{\rm SZ}$, the WL centre provides a stable single-point estimate, and we use it to centre the individual and stacked WL shear profiles, and as the reference position for the offsets that constrain the miscentring of the stacks.

We define WL peaks as the S/N$_{\kappa}$-weighted centroids of the watershed basins that pass the peak selection described in Sect.~\ref{sec: Subhalos detection}. The main WL peak, which corresponds to the selected basin with the highest region-integrated significance, targets the dominant mass component rather than the full projected mass distribution. We use it to measure the separations from the X-ray and optical centres and, together with the second WL peak, the $\kappa$-aperture ratio between the two components.

Shape noise and smoothing can displace WL peaks from the mass centre, especially at low S/N \citep{Clowe2006, Dietrich2012}. We estimate this positional uncertainty for the WL centre and peaks from the same bootstrap realisations. We add each of the 1000 noise-only convergence maps to the observed one, compute the corresponding S/N$_{\kappa}$ map with the same pixel noise level, and re-measure each position inside the region in which it was identified on the observed map. We define the positional uncertainty as the root mean square of the displacement from the observed position over the 1000 realisations. The basins of the main WL peaks have equivalent radii $(\Omega/\pi)^{1/2}$, with $\Omega$ the basin area, between 0.6 and 1.5~FWHM, with a median of 1.1~FWHM.

Individual mass maps and WL centre measurements for the full cluster sample are presented in Figs.~\ref{fig: single_mass_maps_profiles_part1}, \ref{fig: single_mass_maps_profiles_part2}, and~\ref{fig: single_mass_maps_profiles_part3} and Table~\ref{tab: wl 2d properties}.

\subsection{One-dimensional mass profile} \label{sec: 1D mass profile}

\subsubsection{Surface density profiles} \label{sec: Surface density profiles}

We characterise one-dimensional cluster mass profiles with Eq.~\eqref{eq:DeltaSigma_obs}. In the WL regime, the intrinsic shape noise of background galaxies dominates over the lensing signal. We therefore derive cluster projected density profiles by averaging the shear measurements in radial bins. The excess surface mass density in the $j$-th annulus is estimated as
\begin{equation}
\langle \Delta \Sigma_g \rangle_j = \frac{\sum_{i \in j} w_{\Delta\Sigma,i}\, g_{{\rm t},i}\, \Sigma_{{\rm cr},i}}{\sum_{i \in j} w_{\Delta\Sigma,i}} \, ,
\label{eq: Delta_Sigma_av}
\end{equation}
where the weight assigned to the $i$-th source is
\begin{equation}
w_{\Delta\Sigma,i} = w_{{\rm s}, i}\, \Sigma_{{\rm cr},i}^{-2} \, .
\end{equation}

The statistical uncertainty on the mean excess surface mass density in the $j$-th radial bin is estimated from the dispersion of the cross-component of the reduced shear, $g_{\times}$. It is computed as the variance of the weighted mean,
\begin{equation}
\sigma_{\Delta\Sigma , j}^2 =
\frac{\sum_{i \in j} w_{\Delta\Sigma,i}^2 \, g_{\times,i}^2 \, \Sigma_{{\rm cr},i}^2}
{\left(\sum_{i \in j} w_{\Delta\Sigma,i}\right)^2}.
\label{eq: Delta_Sigma_err}
\end{equation}

The effective radial position of each annulus is calculated as the shear-weighted radius \citep{Okabe2016},
\begin{equation}
\langle R \rangle_j = \frac{\sum_{i \in j} w_{\Delta\Sigma,i}}{\sum_{i \in j} w_{\Delta\Sigma,i}\, R_i^{-1}}.
\label{eq: R_av}
\end{equation}

The effective source redshift of each bin, $\langle z_{\rm s} \rangle_j$, is defined through the source-weighted inverse critical surface mass density \citep{Ingoglia2022},
\begin{equation}
\Sigma_{\rm cr}^{-1} ( \langle z_{\rm s} \rangle_j ) = \frac{\sum_{i \in j} w_{{\rm s},i}\, \Sigma_{{\rm cr},i}^{-1}}{\sum_{i \in j} w_{{\rm s},i}} .
\label{eq: Sigma_cr_back}
\end{equation}

Finally, we compute the S/N of the weak lensing detection for each cluster as a function of the radial extent $R$ as
\begin{equation}
\mathrm{S/N}_{\Delta\Sigma}^{<R} = \frac{\sum_{i,j} (C^{-1})_{ij}\, \langle\Delta\Sigma_g\rangle_j}{\left[\sum_{i,j} (C^{-1})_{ij}\right]^{1/2}} \, ,
\label{eq: SNR_DS}
\end{equation}
where $i$ and $j$ run over the radial bins $R_i, R_j < R$, and $C$ is the covariance matrix of the profile, including both statistical uncertainties and the cosmic shear induced by uncorrelated large-scale structure along the line of sight (hereafter LSS noise), which correlates the radial bins.

In the following, we use eight (ten) logarithmically spaced radial bins between $0.4$ and $4.0$ (comoving) Mpc from the cluster centre to construct the single (stacked) 1D excess surface mass density profiles. For the individual profiles, which are measured in physical units, the inner limit corresponds to 0.45--0.62~cMpc over the redshift range of the sample, and the first bin of the stacked profiles has an effective radius of 0.45~cMpc. This inner limit is close to that of \citetalias{Umetsu2026}, $0.3\,h^{-1}$~cMpc, and limits the residual dilution by cluster members.

\subsubsection{Cluster ensemble averages} \label{sec: Cluster ensemble averages}

\begin{figure}[ht!]
    \centering
    \includegraphics[width=\columnwidth]{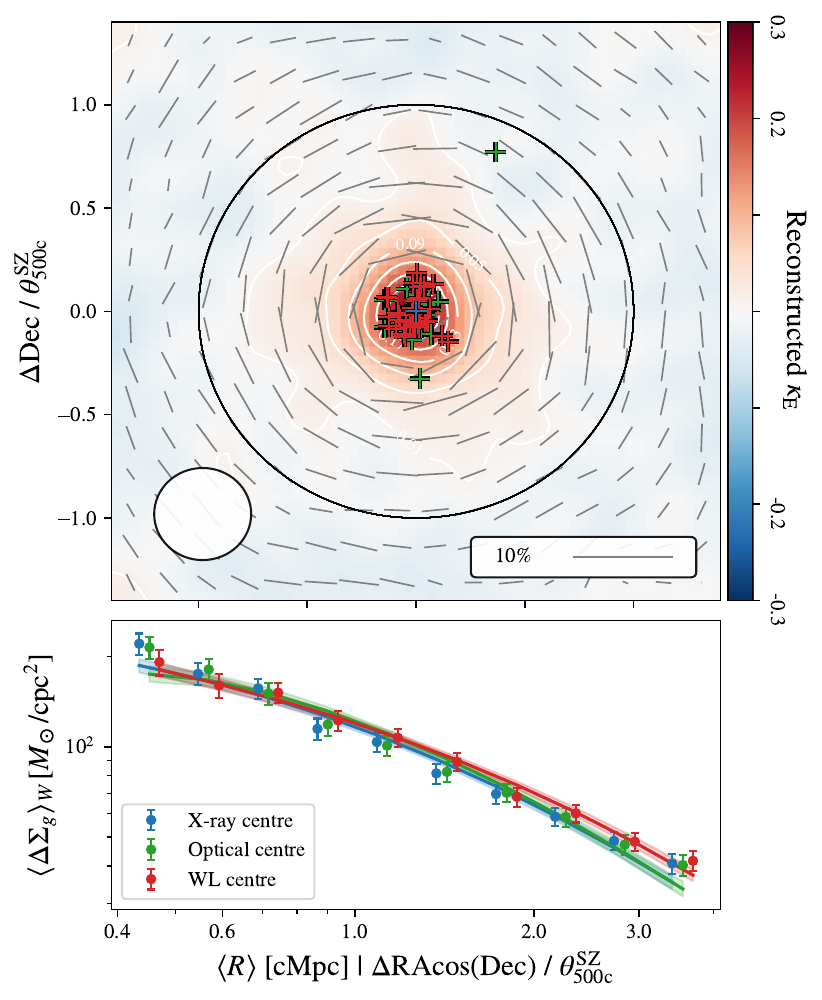}
    \caption{
    \textit{Top}: Stacked WL mass map for the full cluster sample. The blue, green, and red crosses indicate the X-ray, optical, and WL centres, respectively. The bottom left white circle shows the FWHM of the Gaussian smoothing kernel, and the bottom right horizontal bar indicates the 10\% reduced shear reference. The black circle represents $R_{500\mathrm{c}}^{\mathrm{SZ}}$.
    \textit{Bottom}: Corresponding stacked WL radial profiles. The coloured points show the profiles measured using the X-ray (blue), optical (green), and WL (red) centres, with the data and best-fitting model for each centre choice horizontally shifted by $\pm0.04$~cMpc for visual clarity. Solid lines and shaded regions indicate the median and 16th--84th percentiles of the model posteriors: the miscentred model for the X-ray and optical centres, and the centred model for the WL centre.
    }
    \label{fig: stacked_maps_profiles_all}
\end{figure}

Stacking the WL signal over an ensemble of clusters considerably improves the measurement precision compared to individual analyses \citep{Ingoglia2022, Lesci2025}. This approach reduces statistical uncertainties and improves the measurement of average mass properties for subsamples defined by dynamical state or the presence of diffuse radio emission.

To combine clusters with different physical scales, we rescale two-dimensional mass distributions by $R_{500\mathrm{c}}^{\mathrm{SZ}}$. Specifically, projected distances are normalised by the angular scale $\theta_{500\mathrm{c}}^{\mathrm{SZ}} \equiv R_{500\mathrm{c}}^{\mathrm{SZ}} / D_{\rm d}$. Applying the same target of ten background galaxies per smoothing aperture to the stacked catalogue would give a smaller aperture, since the source density is higher. For a stack of $N$ clusters, we instead target $10 \times N$ galaxies per aperture, to keep the smoothing scale comparable to that of the individual maps.

The stacked excess surface mass density profile is computed by inverse-covariance weighting of the individual-cluster profiles $\langle \Delta\Sigma_g \rangle_n$, using their covariance matrices $C_n$ (\citetalias{Umetsu2026} and \citealt[][Sect.~4.5]{Umetsu2020}),
\begin{equation}
\langle \Delta\Sigma_{g} \rangle_W = \frac{\sum_{n} C_n^{-1}\, \langle \Delta\Sigma_g \rangle_n}{\sum_{n} C_n^{-1}} \, ,
\label{eq: DeltaSigma_stack}
\end{equation}
with covariance matrix $C_W = \left(\sum_{n} C_n^{-1}\right)^{-1}$. The adopted effective cluster redshift for our lens model is \citepalias{Umetsu2026}
\begin{equation}
\langle z_\mathrm{d} \rangle_{W} = \frac{\sum_{n} \mathrm{Tr}(C_n^{-1})\, z_{\mathrm{d}, n}}{\sum_{n} \mathrm{Tr}(C_n^{-1})} \, .
\label{eq: z_eff}
\end{equation}

We express the stacked profiles in comoving units. Each physical length measured at the cluster redshift is converted to comoving units by multiplying it by $(1+z_{\rm d})$. Surface densities, which scale as a mass per unit area, are therefore divided by $(1+z_{\rm d})^{2}$, and their covariance by $(1+z_{\rm d})^{4}$. The model of a stack is computed in physical units at the effective redshift $\langle z_{\rm d} \rangle_W$, and converted in the same way.

Figure~\ref{fig: stacked_maps_profiles_all} shows the stacked map and profiles for the complete cluster sample. Each profile is centred on the X-ray, optical, or WL centre.

\subsubsection{Mass models} \label{sec: Mass models}

We derive the lensing observables, namely the WL mass $M_{200\mathrm{c}}$ and concentration $c_{200\mathrm{c}}$, by fitting parametric models of the halo density profile to the measured excess surface mass density profiles. As a reference, and to account for the finite extent of haloes and the steepening of the density profile at large radii, we adopt a truncated Navarro--Frenk--White (NFW) profile \citep[BMO;][]{NFW1996, NFW1997, BMO2009}, with the truncation radius fixed to $R_{\rm t} = 3\,R_{200\mathrm{c}}$ \citep{OguriHamana2011, Bellagamba2019},
\begin{equation}
    \rho_{\rm BMO}(r) = \frac{\rho_{\rm s}}{(r/r_{\rm s})\,(1+r/r_{\rm s})^{2}} \left( \frac{R_{\rm t}^{2}}{r^{2}+R_{\rm t}^{2}} \right)^{2} ,
    \label{eq: rho_BMO}
\end{equation}
where $r_{\rm s}$ is the scale radius of the NFW component, and the last factor truncates the profile. We define $M_{200\mathrm{c}}$ and $R_{200\mathrm{c}}$ from the truncated profile, and use $M_{200\mathrm{c}}$ to set $\rho_{\rm s}$ \citep{OguriHamana2011}. The concentration is $c_{200\mathrm{c}} = R_{200\mathrm{c}}/r_{\rm s}$. This mass differs from that of the underlying NFW component, adopted by \citetalias{Umetsu2026}. For the same $\rho_{\rm s}$ and $r_{\rm s}$, our $M_{200\mathrm{c}}$ and $c_{200\mathrm{c}}$ are lower by about 0.04 and 0.015~dex, respectively, for $c_{200\mathrm{c}} = 3$--5.

At large radii ($\gtrsim R_{200\mathrm{c}}$), the lensing signal is increasingly affected by correlated large-scale structure, known as the two-halo term and arising from neighbouring haloes and filaments. This contribution is modelled using the linear matter power spectrum scaled by the halo bias factor $b_{\rm h}$ \citep[e.g.,][]{Ingoglia2022}, for which we adopt the prescription of \citet{Tinker2010}. At $R \simeq 4$~Mpc, the two-halo term contributes at the level of ${\sim}\,10$--20\% of the total signal. The density profile of a halo observed from its true centre is then
\begin{equation}
    \rho_{\rm cen}(r) = \rho_{\rm BMO}(r) + b_{\rm h}(M_{200\mathrm{c}}, z_{\rm d})\, \bar{\rho}_{\rm m}(z_{\rm d})\, \xi_{\rm lin}(r, z_{\rm d}) ,
    \label{eq: rho_cen}
\end{equation}
where $\bar{\rho}_{\rm m}$ is the mean matter density and $\xi_{\rm lin}$ is the linear matter correlation function. The corresponding surface density, $\Sigma_{\rm cen}(R) = \Sigma_{\rm 1h}(R) + \Sigma_{\rm 2h}(R)$, is obtained by projecting Eq.~(\ref{eq: rho_cen}) along the line of sight, and the excess surface density follows as $\Delta\Sigma(R) = \bar{\Sigma}(<R) - \Sigma(R)$. Including the nonlinear correction for the reduced shear, the model compared with the measured profile in the $j$-th radial bin is
\begin{equation}
\langle \Delta\Sigma_g \rangle_j^{\rm mod} = \frac{\Delta\Sigma(\langle R \rangle_j)}{1 - \Sigma_{\rm cr}^{-1}(\langle z_{\rm s} \rangle_j)\, \Sigma(\langle R \rangle_j)} \, ,
\label{eq: DeltaSigma_model}
\end{equation}
where $\Sigma_{\rm cr}^{-1}(\langle z_{\rm s} \rangle_j)$ is given by Eq.~(\ref{eq: Sigma_cr_back}). In the miscentred model, $\Sigma$ and $\Delta\Sigma$ are replaced by their miscentred counterparts.

For individual clusters, the lensing signal is modelled as the sum of the one-halo and two-halo terms, assuming a centred profile. Miscentring effects are taken into account only in stacked analyses, where the higher S/N$_{\Delta\Sigma}$ allows additional parameters to be constrained.

Miscentring arises when the adopted centre (e.g., X-ray peak or BCG position) is offset from the true centre of the dark matter halo. This effect suppresses the inner shear signal and can bias mass estimates low if not properly modelled \citep{Johnston2007, Skibba2011, George2012, EP-Ingoglia}. We model this effect at the population level by averaging the centred one-halo surface density over a Rayleigh distribution of projected offsets \citep{Yang2006, Johnston2007, Melchior2017},
\begin{equation}
    P(R_{\rm off}\,|\,\sigma_{\rm off}) = \frac{R_{\rm off}}{\sigma_{\rm off}^{2}} \exp\left( -\frac{R_{\rm off}^{2}}{2\,\sigma_{\rm off}^{2}} \right) ,
    \label{eq: P_off}
\end{equation}
where the offset scale $\sigma_{\rm off}$ is the dispersion of the projected offsets along each axis. We assume that all clusters in a stack are miscentred. The miscentred surface density is then
\begin{equation}
\begin{split}
    \Sigma_{\rm mis}(R) = & \int_{0}^{\infty} {\rm d}R_{\rm off}\, P(R_{\rm off}\,|\,\sigma_{\rm off}) \, \frac{1}{2\pi} \int_{0}^{2\pi} {\rm d}\varphi \\
    & \times \Sigma_{\rm 1h}\!\left( \sqrt{R^{2} + R_{\rm off}^{2} + 2\,R\,R_{\rm off}\cos\varphi} \right) + \Sigma_{\rm 2h}(R) ,
\end{split}
\label{eq: Sigma_mis}
\end{equation}
where only the one-halo term is miscentred, since the two-halo term varies slowly on the scale of the offsets. The offset scale $\sigma_{\rm off}$ is defined in comoving units, and converted to physical units at $\langle z_{\rm d} \rangle_W$ in the model.

\subsubsection{Fitting procedure} \label{sec: Fitting procedure}

We derive the cluster lensing properties by fitting the excess surface mass density profile estimated from the reduced shear (Eq.~\ref{eq: Delta_Sigma_av}). The analysis is performed within a Bayesian framework, assuming a Gaussian likelihood and a covariance matrix that accounts for both statistical uncertainties due to the intrinsic ellipticity dispersion of background galaxies and the contribution from uncorrelated large-scale structure along the line of sight \citep{Schneider1998, Hoekstra2003}. The LSS covariance is computed following \citet{Hoekstra2003} from the nonlinear matter power spectrum, for a single source plane at the redshift that reproduces the mean lensing efficiency of the sources of each cluster.

For individual cluster profiles, the parametric model has two free parameters: the halo mass $\log(M_{200\mathrm{c}}/10^{14}\,M_\odot)$ (hereafter abbreviated as $\log M_{200\mathrm{c}}$) and concentration $\log c_{200\mathrm{c}}$.
For stacked cluster profiles, we fit two models: (i) a centred model with free $\log M_{200\mathrm{c}}$ and $\log c_{200\mathrm{c}}$, and (ii) a miscentred model with free $\log M_{200\mathrm{c}}$, $\log c_{200\mathrm{c}}$, and $\sigma_{\rm off}$. Concentration and miscentring are partially degenerate, since both lower the inner signal: a suppressed inner profile can be fitted either by a lower concentration or by a larger offset scale \citep{George2012, Ingoglia2022}. Rather than imposing a mass--concentration relation, which would pull all populations towards the same concentration, we use additional information on $\sigma_{\rm off}$ from the 2D mass maps.

For each cluster $i$ in a stack, we measure the projected separation $d_i$ between the stacking centre (X-ray peak or BCG) and the WL centre, defined as the S/N$_\kappa$-weighted centroid within $R_{500\mathrm{c}}^{\rm SZ}$, together with its positional uncertainty $\sigma_{{\rm pos},i}$ along each axis, equal to its bootstrap RMS displacement divided by $\sqrt{2}$. Both are converted from angular to comoving units with the comoving distance to the cluster. We treat the intrinsic displacement of the halo centre and the measurement error of the WL centre as independent, centred, isotropic Gaussian vectors, with dispersions $\sigma_{\rm off}$ and $\sigma_{{\rm pos},i}$ along each axis, so that the length of the first follows Eq.~(\ref{eq: P_off}). Their sum has a dispersion $s_i$ along each axis, with $s_i^{2} = \sigma_{\rm off}^{2} + \sigma_{{\rm pos},i}^{2}$, and the measured separations follow a Rayleigh distribution with scale $s_i$. The log-likelihood of the miscentred model is therefore
\begin{equation}
    \ln \mathcal{L} = \ln \mathcal{L}_{\Delta\Sigma}(M_{200\mathrm{c}}, c_{200\mathrm{c}}, \sigma_{\rm off}) + \sum_{i} \left[ \ln \frac{d_i}{s_i^{2}} - \frac{d_i^{2}}{2\,s_i^{2}} \right] ,
    \label{eq: like_off}
\end{equation}
where $\mathcal{L}_{\Delta\Sigma}$ is the Gaussian likelihood of the stacked profile.
The two terms are derived from the same shape catalogues. As an approximation, we neglect their covariance and treat them as independent for given parameters. The profiles are centred on the X-ray or optical centre, so the WL centre does not enter their measurement. In the bootstrap realisations, the shift of the WL centre along the offset direction is only weakly correlated with the tangential shear of the same noise in the two innermost radial bins, where miscentring affects the profile most, with mean correlation coefficients of $-0.02$ and $-0.06$, and below 0.2 in absolute value for all clusters.
Mass, concentration, and offset scale are thus constrained jointly, with $\sigma_{\rm off}$ anchored by the measured offsets. This is similar to the use of X-ray--optical centre offsets to calibrate miscentring in stacked WL analyses \citep{Simet2017, McClintock2019}, but here the offsets are measured on the same clusters and fitted together with the shear profile. For WL-centred stacks, the separations vanish by construction, and we fit only the centred model.

We adopt uniform priors in the ranges $\log M_{200\mathrm{c}} \in [-1, 2]$, $\log c_{200\mathrm{c}} \in [0, \log 20]$, and $\sigma_{\rm off} \in [0, 0.7]$~cMpc.

The posterior distribution is sampled using the affine-invariant ensemble sampler \texttt{emcee} \citep{GoodmanWeare2010, ForemanMackey2013}, with 16 walkers and 500 steps per walker for individual clusters, and 1000 steps per walker for stacks. Convergence is assessed using the autocorrelation time, and a burn-in phase corresponding to twice this value is discarded.

Parameter estimates are obtained using the biweight location and biweight scale estimators \citep[CBI and SBI;][]{Beers1990}, which we adopt as the fiducial values and associated uncertainties, respectively. We compare our individual masses and concentrations with those of \citetalias{Umetsu2026} in Appendix~\ref{sec: Mass comparison with Umetsu et al.}. In the 2:1 merger examples of Fig.~\ref{fig: simulated merger}, the masses fitted about the barycentre, the main halo, and the WL centre agree with the total input mass $M_{200\mathrm{c},1} + M_{200\mathrm{c},2}$ within 0.1~dex, and lie 0.1--0.25~dex above the mass of the main halo alone. We adopt the masses derived from shear profiles centred on the X-ray peak as our fiducial mass estimates, since this centre is independent of the WL maps from which the masses are measured.

All single mass profiles and their best-fitting models are shown in Figs.~\ref{fig: single_mass_maps_profiles_part1}, \ref{fig: single_mass_maps_profiles_part2}, and~\ref{fig: single_mass_maps_profiles_part3}, and the best-fitting parameters are listed in Table~\ref{tab: wl 1d properties}.




\section{Simulation of a 2:1 merger} \label{sec: Simulated mergers}

We use idealised mergers, observed with the source catalogue of each cluster, to characterise the detection of projected substructures in the convergence maps. After describing the mocks and illustrating the full procedure on one cluster of each tier, we calibrate the detection and quantify its performance. These dark-matter-only mocks contain no baryonic effects, no model of the X-ray emission, and no observational systematic effects beyond shape noise.

\subsection{Mock generation} \label{sec: Mocks generation}

For each cluster, we model a 2:1 merger in $M_{200\mathrm{c}}$. The total mass $M_{200\mathrm{c},\mathrm{tot}}$ is that of a single NFW halo with $M_{500\mathrm{c}} = M_{500\mathrm{c}}^{\mathrm{SZ}}$ and the concentration of \citet{DiemerJoyce2019}. We split it into a main and a secondary halo with $M_{200\mathrm{c},2}/M_{200\mathrm{c},1} = 1/2$, each with its own \citet{DiemerJoyce2019} concentration. The haloes are elliptical NFW profiles with projected axis ratios of 0.6 (main) and 0.8 (secondary).

From these haloes, we build four sets of input convergence and shear maps: (i) noise only (noise-only mocks), (ii) the main halo alone, centred on the X-ray position (main-halo mocks), (iii) the secondary halo alone, centred on the X-ray position (second-halo mocks), and (iv) the two haloes separated by $R_{\rm sep} = R_{500\mathrm{c}}^{\mathrm{SZ}}/4$, $R_{500\mathrm{c}}^{\mathrm{SZ}}/2$, and $R_{500\mathrm{c}}^{\mathrm{SZ}}$, with their barycentre on the X-ray position (merger mocks). Each realisation uses one of four sets of halo position angles and a random rotation of the whole configuration. We generate 200 realisations of each of the sets.

The mock shear catalogues use the positions and weights of the observed sources of each cluster. Source redshifts are drawn from a Gamma distribution calibrated on COSMOS data \citepalias{Gavazzi2026}, each source is lensed with its own lensing efficiency, and Gaussian shape noise with $\epsilon_{\rm rms} = 0.28$ per component is added. With this noise level, the $\kappa_{\rm B}$ noise of the mocks matches that of the data to within about 10\%. Each catalogue is reconstructed exactly as the data, with the same smoothing scale. The local noise $\sigma_{\kappa}(\boldsymbol{\theta})$ of the mocks is estimated from 1000 bootstrap realisations of a noise-only catalogue, as for the data.

\begin{figure*}[ht!]
\centering
\includegraphics[width=\textwidth]{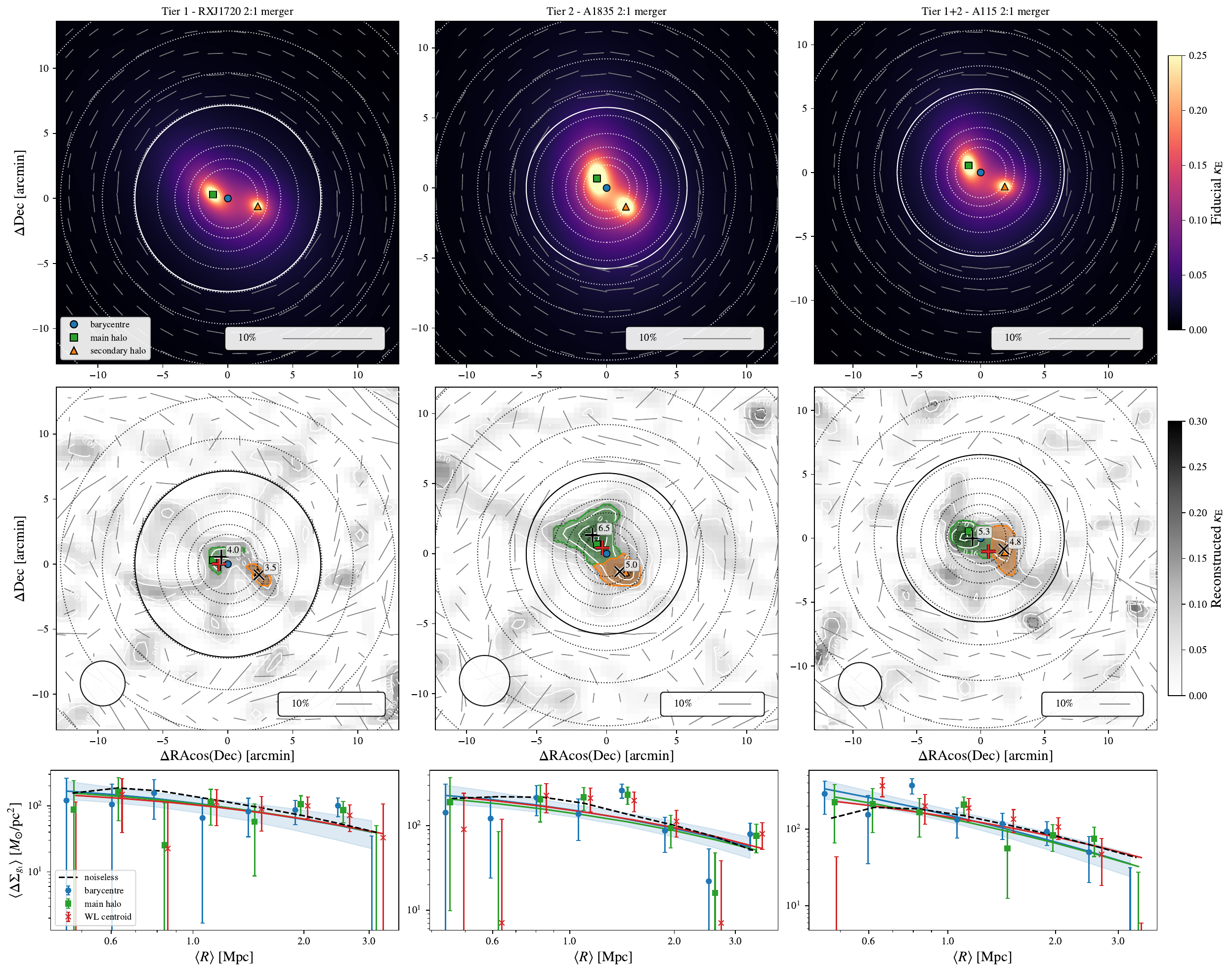}
\caption{Simulated 2:1 merger configurations at $R_{\rm sep} = R_{500\mathrm{c}}^{\mathrm{SZ}}/2$ and corresponding WL reconstructions for three representative CHEX-MATE clusters.
\textit{Top panels:} Input (fiducial) convergence and reduced shear maps derived from the superposition of two elliptical NFW haloes. Markers indicate the barycentre (blue circle), the main halo (green square), and the secondary halo (orange triangle). The white circle corresponds to $R_{500\mathrm{c}}^{\mathrm{SZ}}$ and the dotted circles to the radial bins of the shear profiles.
\textit{Middle panels:} Reconstructed convergence and reduced shear maps from the simulated shear catalogues, with the watershed basins of the detections matched to the main (green) and secondary (orange) haloes, and the basin floor (dashed contour). The black crosses indicate the detected WL peaks (vertical: main detection), labelled with their significance $\mathrm{S/N}_\kappa^{(\mathcal{R})}$, and the red cross the WL S/N$_{\kappa}$ centroid within $R_{500\mathrm{c}}^{\mathrm{SZ}}$. The black circle corresponds to $R_{500\mathrm{c}}^{\mathrm{SZ}}$, and the circle in the lower left corner indicates the Gaussian smoothing scale used in the reconstruction. The horizontal bar shows the 10\% reduced shear reference.
\textit{Bottom panels:} Excess surface density profiles from the azimuthally averaged reduced tangential shear. The dashed black line shows the profile of the noiseless catalogue, while coloured points correspond to measurements centred on the barycentre (blue), the main halo (green), and the WL S/N$_{\kappa}$ centroid within $R_{500\mathrm{c}}^{\mathrm{SZ}}$ (red). Coloured lines and the shaded region indicate the median and 16th--84th percentiles of the model posterior (shown for the barycentre).}
\label{fig: simulated merger}
\end{figure*}

Figure~\ref{fig: simulated merger} illustrates the procedure for a 2:1 merger at $R_{\rm sep} = R_{500\mathrm{c}}^{\mathrm{SZ}}/2$, for one representative cluster of each tier, whose merger-detection rate is close to the median of its tier: RXJ1720 (Tier~1), A1835 (Tier~2), and A115 (Tier~1+2). The input convergence and shear are sampled at the positions of the observed sources. In the reconstructed maps, the two haloes appear as distinct peaks, smoothed by the kernel and perturbed by shape noise, and the detection steps described below recover a basin for each of them. The excess surface density profiles measured about the barycentre, the main halo, and the WL centroid follow the profile of the noiseless catalogue within the uncertainties at all radii. Fitted with the same model as the data, they give $M_{200\mathrm{c}}/(10^{14}\,M_\odot) = 9.1 \pm 5.4$, $15.8 \pm 5.8$, and $9.6 \pm 3.6$ about the barycentre, for total input masses $(M_{200\mathrm{c},1} + M_{200\mathrm{c},2})/(10^{14}\,M_\odot) = 8.6$, 13.4, and 10.6. For the three centres, the fitted masses agree with the total mass of the merger within 0.1~dex (less than $0.5\,\sigma$), and lie 0.1--0.25~dex above the mass of the main halo alone. A single-halo fit thus recovers the total mass of the merger at this separation, independently of the adopted centre.

\subsection{Detection and calibration of projected substructures} \label{sec: Subhalos detection}

\begin{figure*}[ht!]
\centering
\includegraphics[width=\textwidth]{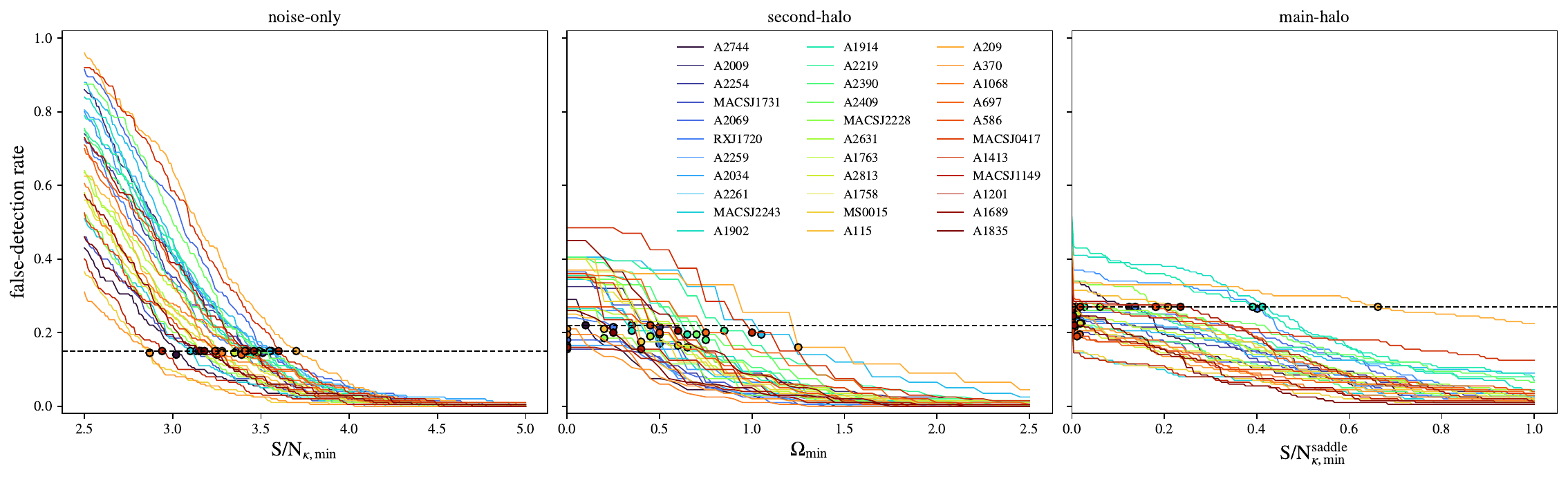}
\caption{Calibration of the three detection steps. For each cluster, false-detection rate of the mocks as a function of the threshold of each step: $\mathrm{S/N}_{\kappa,\rm min}$ on the noise-only mocks (left), $\Omega_{\rm min}$, in units of the area of a disc of diameter FWHM, on the second-halo mocks after step 1 (middle), and $\mathrm{S/N}_{\kappa,\rm min}^{\rm saddle}$ on the main-halo mocks after steps 1 and 2 (right). The dashed lines show the target rates and the dots the calibrated thresholds. A dot at the lower end of the range means that the target is met without this step.}
\label{fig: detection steps}
\end{figure*}

We detect projected substructures in the S/N$_\kappa$ map within $R_{500{\rm c}}^{\rm SZ}$ of the X-ray centre, in three successive steps. Each step removes a different type of false detection, and its threshold is calibrated for each cluster on the mocks, using the detections kept by the previous steps. A detection is counted as false when it lies farther than one FWHM from every input halo. The false-detection rate of a set of mocks is the fraction of maps that contain at least one false detection, and the merger-detection rate is the fraction of merger mocks in which both haloes are detected. Each threshold is the least strict value for which the false-detection rate does not exceed a target value. The targets are chosen to keep the merger-detection rate high. Figure~\ref{fig: detection steps} shows the calibration of each step for every cluster, and Table~\ref{tab: detection calibration} gives the rates after each step, averaged over the 33 clusters.

\subsubsection{Step 1: local maxima detection}

We first identify the local maxima of the S/N$_\kappa$ map within $R_{500{\rm c}}^{\rm SZ}$, defined as the pixels above $\mathrm{S/N}_\kappa = 3$ \citep{Wei2018} that are higher than their eight neighbours. Two maxima closer than the smoothing scale $\sigma_{\rm g}$ are not independent in the smoothed map. Going through the maxima by decreasing S/N$_\kappa$, we therefore discard any maximum closer than $\sigma_{\rm g}$ to one already kept. A local maximum is retained if
\begin{equation}
\mathrm{S/N}_\kappa(\boldsymbol{\theta}_{\rm max}) \geq \mathrm{S/N}_{\kappa,\rm min} \, .
\label{eq: SNR_min}
\end{equation}
This threshold controls the peaks produced by shape noise alone. We calibrate it on the noise-only mocks, as the value exceeded by the highest local maximum within $R_{500{\rm c}}^{\rm SZ}$ in at most 15\% of the 200 maps. Keeping all the local maxima above $\mathrm{S/N}_\kappa = 3$ would instead leave a false detection in 33\% of the noise-only maps. On the merger mocks, this step reduces the false-detection rate from 65--69\% to 49--52\%, while the merger-detection rate decreases from 16\%, 58\%, and 69\% to 14\%, 52\%, and 61\% at $R_{\rm sep} = R_{500\mathrm{c}}^{\mathrm{SZ}}/4$, $R_{500\mathrm{c}}^{\mathrm{SZ}}/2$, and $R_{500\mathrm{c}}^{\mathrm{SZ}}$, respectively.

\subsubsection{Step 2: watershed basin area}

Each retained local maximum is used to draw a watershed basin \citep{Soille1990} in the inverted S/N$_\kappa$ map, extending down to $\mathrm{S/N}_\kappa = 3$. The watershed transform is commonly used to identify cosmic voids as cavities in the density field \citep{Nadathur2015, Xiong2026}. Applied to the inverted map, it assigns each significant pixel to the basin of one local maximum. A halo seen through the smoothing kernel produces a basin at least as extended as the kernel itself, whereas noise fluctuations produce more compact peaks. We therefore keep a basin $\mathcal{R}$ if
\begin{equation}
\Omega^{(\mathcal{R})} \geq \Omega_{\rm min} \, ,
\label{eq: Omega_min}
\end{equation}
where $\Omega^{(\mathcal{R})} = \sum_{j \in \mathcal{R}} \Delta\Omega_j$ is the integrated surface of the region $\mathcal{R}$ and $\Delta\Omega_j$ the solid angle of pixel $j$. We calibrate $\Omega_{\rm min}$ on the second-halo mocks, which contain the least massive component we aim to detect, as the smallest value for which at most 22\% of the 200 maps contain a false detection. A larger $\Omega_{\rm min}$ would also reject faint secondary haloes, of which only the central part rises above the basin floor. This step removes compact noise peaks while keeping the detection of most secondary haloes, which are recovered in 51\% of the second-halo mocks on average, compared with 57\% before this step. On the merger mocks, it reduces the false-detection rate from 49--52\% to 39--41\%, for a loss in merger detection of less than 5 percentage points (14\%, 50\%, and 56\% at $R_{\rm sep} = R_{500\mathrm{c}}^{\mathrm{SZ}}/4$, $R_{500\mathrm{c}}^{\mathrm{SZ}}/2$, and $R_{500\mathrm{c}}^{\mathrm{SZ}}$, respectively).

\subsubsection{Step 3: significance of connected basins}

Noise fluctuations superimposed on the signal of a massive halo are lifted above the detection threshold, so false detections are more frequent around a massive halo than in an empty field. These fluctuations often form basins connected to the basin of the main halo, which rise only slightly above their common border, whereas a real secondary halo rises well above it. We define the saddle of two connected basins as the highest S/N$_\kappa$ pixel on their common border. We define the saddle level of a basin, $\mathrm{S/N}_{\kappa,\rm s}$, as the highest S/N$_\kappa$ pixel on its border with a connected basin of higher maximum. For a basin with no higher connected neighbour, such as the highest one or an isolated basin, the saddle level is the basin floor. We keep a basin if the convergence above its saddle level is significant,
\begin{equation}
\mathrm{S/N}_{\kappa - \kappa_{\rm s}}^{(\mathcal{R}_{\rm s})} \geq \mathrm{S/N}_{\kappa,\rm min}^{\rm saddle} \, ,
\label{eq: SNR_saddle}
\end{equation}
where $\mathcal{R}_{\rm s}$ is the region of the basin above the saddle level, $\kappa_{\rm s} = \mathrm{S/N}_{\kappa,\rm s}\, \sigma_\kappa$ is the convergence at the saddle level, and the left-hand side is the significance of Eq.~(\ref{eq: SNR_kappa_region}) of the excess convergence $\kappa_{\rm E} - \kappa_{\rm s}$ over $\mathcal{R}_{\rm s}$. We calibrate $\mathrm{S/N}_{\kappa,\rm min}^{\rm saddle}$ on the main-halo mocks, where noise fluctuations are lifted by the halo signal, as the least strict value for which at most 27\% of the 200 maps contain a false detection. A stricter threshold would also reject secondary haloes connected to the main one, whose excess above the saddle decreases when the two haloes overlap. On the merger mocks, this step reduces the false-detection rate from 39--41\% to 28--31\%, for a loss in merger detection of 5, 9, and 2 percentage points at $R_{\rm sep} = R_{500\mathrm{c}}^{\mathrm{SZ}}/4$, $R_{500\mathrm{c}}^{\mathrm{SZ}}/2$, and $R_{500\mathrm{c}}^{\mathrm{SZ}}$, respectively. The loss is largest at $R_{\rm sep} = R_{500\mathrm{c}}^{\mathrm{SZ}}/2$, where 44\% of the basins of the secondary halo are connected to that of the main halo, compared with 15--19\% at the two other separations.

\subsubsection{Ranking of the detections}

The three steps apply to every basin, including the most significant one. Among the basins kept, the main detection is the one with the highest region-integrated significance $\mathrm{S/N}_\kappa^{(\mathcal{R})}$, and the other detections are ranked by decreasing $\mathrm{S/N}_\kappa^{(\mathcal{R})}$. The calibrated thresholds of each cluster are listed in Table~\ref{tab: wl 2d properties}.
Applied to the data, the selection retains at least one WL peak in 32 of the 33 clusters (none in A2259), and at least two in 17 clusters: 12 with two peaks, three with three (RXJ1720, A1413, and A2813), A209 with four, and A2034 with five.

\begin{table}[ht!]
\caption{Mean false-detection and merger-detection rates of the mocks after each step of the detection, averaged over the 33 clusters.}
\label{tab: detection calibration}
\centering
\begin{tabular}{lcccc}
\toprule
 & Local max. & Step 1 & Step 2 & Step 3 \\
\midrule
False, noise-only & 0.33 & 0.15 & 0.08 & 0.07 \\
False, second-halo & 0.51 & 0.31 & 0.19 & 0.17 \\
False, main-halo & 0.63 & 0.44 & 0.33 & 0.25 \\
\addlinespace
False, $R_{\rm sep} = R_{500\mathrm{c}}^{\mathrm{SZ}}/4$ & 0.65 & 0.49 & 0.39 & 0.28 \\
False, $R_{\rm sep} = R_{500\mathrm{c}}^{\mathrm{SZ}}/2$ & 0.66 & 0.51 & 0.41 & 0.30 \\
False, $R_{\rm sep} = R_{500\mathrm{c}}^{\mathrm{SZ}}$ & 0.69 & 0.52 & 0.41 & 0.31 \\
\addlinespace
Merger, $R_{\rm sep} = R_{500\mathrm{c}}^{\mathrm{SZ}}/4$ & 0.16 & 0.14 & 0.14 & 0.09 \\
Merger, $R_{\rm sep} = R_{500\mathrm{c}}^{\mathrm{SZ}}/2$ & 0.58 & 0.52 & 0.50 & 0.42 \\
Merger, $R_{\rm sep} = R_{500\mathrm{c}}^{\mathrm{SZ}}$ & 0.69 & 0.61 & 0.56 & 0.54 \\
\bottomrule
\end{tabular}
\tablefoot{Local max.: all the local maxima above $\mathrm{S/N}_\kappa = 3$. False: fraction of the mock maps with at least one detection farther than one FWHM from every input halo, for the noise-only, second-halo, and main-halo mocks, and for the merger mocks at separation $R_{\rm sep}$. Merger: fraction of the merger mocks at separation $R_{\rm sep}$ in which both haloes are detected.}
\end{table}

\subsection{Detection performance} \label{sec: Detection performance}

After the three steps, a false detection is found in 7\% of the noise-only mocks, 17\% of the second-halo mocks, and 25\% of the main-halo mocks on average (Table~\ref{tab: detection calibration}). On the merger mocks, the main halo is recovered in 85--93\% of the realisations, and both haloes in 9\%, 42\%, and 54\% at $R_{\rm sep} = R_{500\mathrm{c}}^{\mathrm{SZ}}/4$, $R_{500\mathrm{c}}^{\mathrm{SZ}}/2$, and $R_{500\mathrm{c}}^{\mathrm{SZ}}$, respectively.

\begin{figure}[ht!]
\centering
\includegraphics[width=\columnwidth]{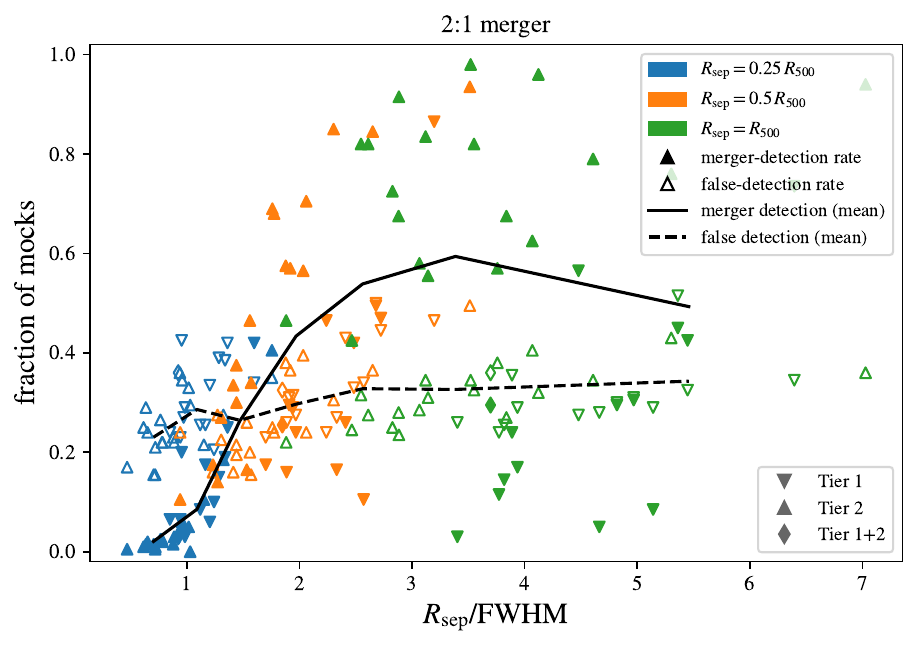}
\caption{Merger-detection rate and false-detection rate of the 2:1 merger mocks of each cluster, as a function of the separation of the two haloes in units of the FWHM. Colours indicate the separation, $R_{\rm sep} = R_{500\mathrm{c}}^{\mathrm{SZ}}/4$, $R_{500\mathrm{c}}^{\mathrm{SZ}}/2$, and $R_{500\mathrm{c}}^{\mathrm{SZ}}$, and symbols the CHEX-MATE tier. The solid and dashed lines show the mean merger-detection and false-detection rates in bins of $R_{\rm sep}/{\rm FWHM}$.}
\label{fig: detection calibration}
\end{figure}

Figure~\ref{fig: detection calibration} shows the merger-detection and false-detection rates of each cluster as a function of the separation of the two haloes in units of the FWHM. The merger-detection rate increases with $R_{\rm sep}/{\rm FWHM}$, from 4\% on average for $R_{\rm sep} < {\rm FWHM}$ to about 40\% for $R_{\rm sep} \simeq 1.5$--$2\,{\rm FWHM}$, and flattens at 50--65\% above about $2.5\,{\rm FWHM}$. Two components closer than about the map resolution are therefore rarely resolved, while above a few FWHM the separation no longer limits their detection. The level of this plateau depends on the tier. Above $2.5\,{\rm FWHM}$, both haloes are detected in 74--81\% of the Tier 2 merger mocks, but only in 26--36\% of the Tier 1 ones. When the two haloes no longer overlap, each of them must exceed $\mathrm{S/N}_{\kappa,\rm min}$ on its own. Tier 1 clusters are at lower redshift and on average less massive than Tier 2 clusters, and the lensing signal of a given mass is weaker at low redshift, where the critical surface density is higher, so that their secondary halo alone rarely reaches the detection threshold. At large separation, the detection of a 2:1 merger is thus limited by the signal of the secondary halo rather than by the map resolution.

The false-detection rate of the merger mocks remains around 30\% at all separations (28\%, 30\%, and 31\% on average at $R_{\rm sep} = R_{500\mathrm{c}}^{\mathrm{SZ}}/4$, $R_{500\mathrm{c}}^{\mathrm{SZ}}/2$, and $R_{500\mathrm{c}}^{\mathrm{SZ}}$). As in the main-halo mocks, it is set by the noise fluctuations lifted by the halo signal rather than by the presence of a second halo. This rate counts the maps with at least one false detection, and does not imply that the detections are systematically contaminated: only 21--23\% of the kept detections are false, and the main detection is false in only 2--7\% of the maps. When at least two detections are found at $R_{\rm sep} \geq R_{500\mathrm{c}}^{\mathrm{SZ}}/2$, the second one is a real halo in 68--74\% of the maps. At $R_{\rm sep} = R_{500\mathrm{c}}^{\mathrm{SZ}}/4$, this fraction falls to 23\%, so that a second detection within about one FWHM of the main one is more likely to be a noise peak.

\subsection{Positional accuracy of the WL peaks} \label{sec: Positional accuracy}

We measure the positional accuracy of the WL peaks on the mocks, as the distance between each detection matched to an input halo (within one FWHM) and the position of this halo. For the merger mocks, we also measure the shift of each detection along the direction of the other halo, positive when the detection is displaced towards it. For each cluster, we take the median and the 84th percentile of these quantities over the realisations, and Table~\ref{tab: positional accuracy} gives their medians over the 33 clusters.

For an isolated halo, the WL peak lies at a median distance of 0.29~FWHM from the main halo, with 84\% of the detections within 0.53~FWHM. The scatter is larger for the less massive secondary halo, 0.34~FWHM with 84\% within 0.62~FWHM, since its peak has a lower S/N$_\kappa$ and is more easily displaced by noise fluctuations. In both cases, the scatter is a fraction of the smoothing scale, and of the same order of magnitude as the bootstrap uncertainties of the WL peaks in the data.

In the merger mocks, the two haloes behave as isolated haloes as long as they are well separated. For $R_{\rm sep} = R_{500\mathrm{c}}^{\mathrm{SZ}}$ and $R_{500\mathrm{c}}^{\mathrm{SZ}}/2$, the scatter of both detections is 0.30--0.36~FWHM, close to that of the isolated haloes, and the residual overlap of their profiles shifts them towards each other by less than 0.1~FWHM. The main WL peak therefore traces the main halo, and its distance from the barycentre of the merger follows the distance of the main halo, $R_{\rm sep}/3$. At $R_{\rm sep} = R_{500\mathrm{c}}^{\mathrm{SZ}}/4$, about one FWHM, the two haloes blend. The scatter increases to 0.42--0.43~FWHM, and the main WL peak is shifted by 0.33~FWHM towards the secondary halo, so that the merger appears as a single peak close to its barycentre. The few detections of the secondary halo at this separation are instead displaced away from the main halo, probably because the secondary peak is separated from the blend only when shape noise displaces it to the far side.

\begin{table}[ht!]
\caption{Positional accuracy of the WL peaks in the mocks.}
\label{tab: positional accuracy}
\centering
\begin{tabular}{llccc}
\toprule
Mocks & Halo & Median & 84\% & Shift \\
\midrule
Main-halo & main & 0.29 & 0.53 & -- \\
Second-halo & secondary & 0.34 & 0.62 & -- \\
\addlinespace
$R_{\rm sep} = R_{500\mathrm{c}}^{\mathrm{SZ}}/4$ & main & 0.43 & 0.65 & $+0.33$ \\
 & secondary & 0.42 & 0.68 & $-0.16$ \\
$R_{\rm sep} = R_{500\mathrm{c}}^{\mathrm{SZ}}/2$ & main & 0.35 & 0.62 & $+0.08$ \\
 & secondary & 0.36 & 0.61 & $+0.08$ \\
$R_{\rm sep} = R_{500\mathrm{c}}^{\mathrm{SZ}}$ & main & 0.30 & 0.54 & $+0.03$ \\
 & secondary & 0.33 & 0.58 & $+0.06$ \\
\bottomrule
\end{tabular}
\tablefoot{Distances in units of the FWHM between the detections matched to an input halo (within one FWHM) and the position of this halo: median and 84th percentile over the realisations of each cluster, then median over the 33 clusters. Shift: median displacement along the direction of the other halo of the merger, positive towards it.}
\end{table}




\section{Results}
\label{sec: Results}

\subsection{Cluster populations}
\label{sec: Cluster populations}

\begin{figure*}[ht!]
    \centering
    \includegraphics[width=\textwidth, keepaspectratio]{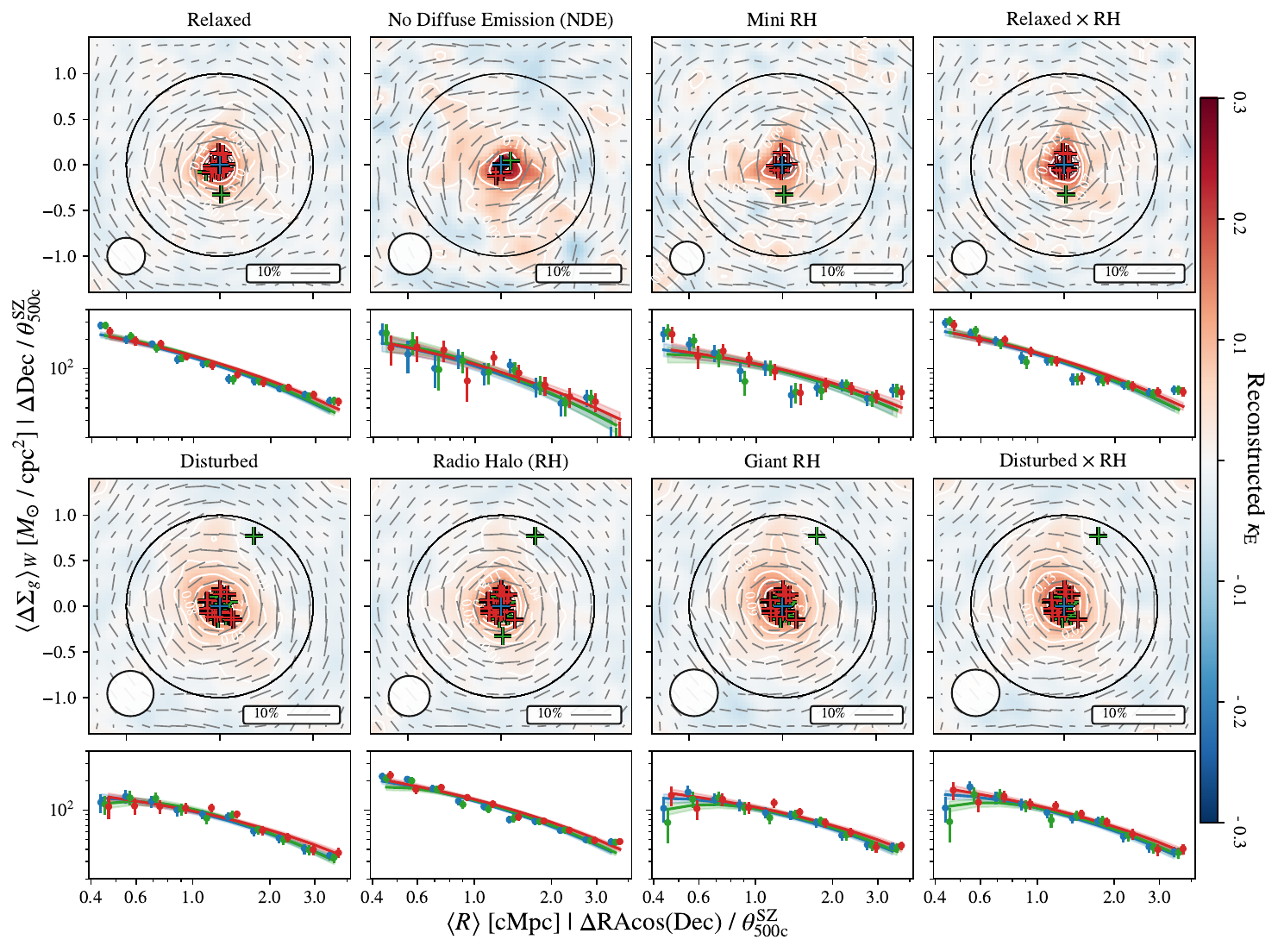}
    \caption{
    Stacked WL mass maps and radial profiles for the different cluster populations. As for Fig.~\ref{fig: stacked_maps_profiles_all}, but split according to the dynamical and radio classifications. The scatter in the positions of the  optical and WL centres in the stacked mass maps and the flattening of the inner shear profiles illustrate the impact of miscentring across the different cluster populations.
    }
    \label{fig: stacked_maps_profiles}
\end{figure*}

To investigate the connection between the cluster dynamical state, its diffuse radio emission, and its WL signal, we divide the 33 clusters of the CHEX-MATE-AMALGAM sample into several populations.

First, clusters are classified according to their dynamical state, by separating relaxed and disturbed systems using the median value of the disturbance parameter $D$, so that these labels denote relatively low and high disturbance within the sample.

Second, we consider the presence of diffuse radio emission, separating clusters without detected diffuse emission (NDE) from those hosting radio haloes (RH). However, the limited number of NDE systems ($N=3$) prevents a robust statistical comparison with the RH population ($N=21$).

Third, we consider the size of the diffuse radio emission, separating clusters hosting mini haloes from those hosting giant radio haloes. As for the NDE population, the limited number of mini haloes ($N=5$) compared to giant radio haloes ($N=14$) limits the robustness of this comparison.

Finally, we define combined populations by intersecting the dynamical and radio classifications, yielding two categories: relaxed clusters with RH, and disturbed clusters with RH. We note that these populations are not statistically independent, since individual clusters can contribute to multiple subsamples. Therefore, the consistency observed between overlapping populations could reflect shared membership rather than fully independent constraints.

Stacked WL mass maps and radial profiles for these populations are shown in Fig.~\ref{fig: stacked_maps_profiles}. We will use these stacked measurements and single mass maps to characterise systematic differences in mass distribution, concentration, and centroid alignment across cluster populations.

Selection effects should be kept in mind when interpreting these population trends. The AMALGAM sample is not a random subsample of the parent CHEX-MATE survey, and our 33 clusters are on average less disturbed than the parent sample. This may impact the relative fractions of relaxed and disturbed clusters, as well as the incidence of diffuse radio emission in the sample. The observed differences in apparent centre offsets, concentration, and miscentring parameters between populations therefore apply to the selected sample (Appendix~\ref{sec: selection effects}). A more quantitative assessment of this selection effect will be explored in future work.

\subsection{Centre separations from single WL mass maps} \label{sec: Centre offsets from single WL mass maps}

\begin{figure}[ht!]
    \centering
    \includegraphics[width=\columnwidth]{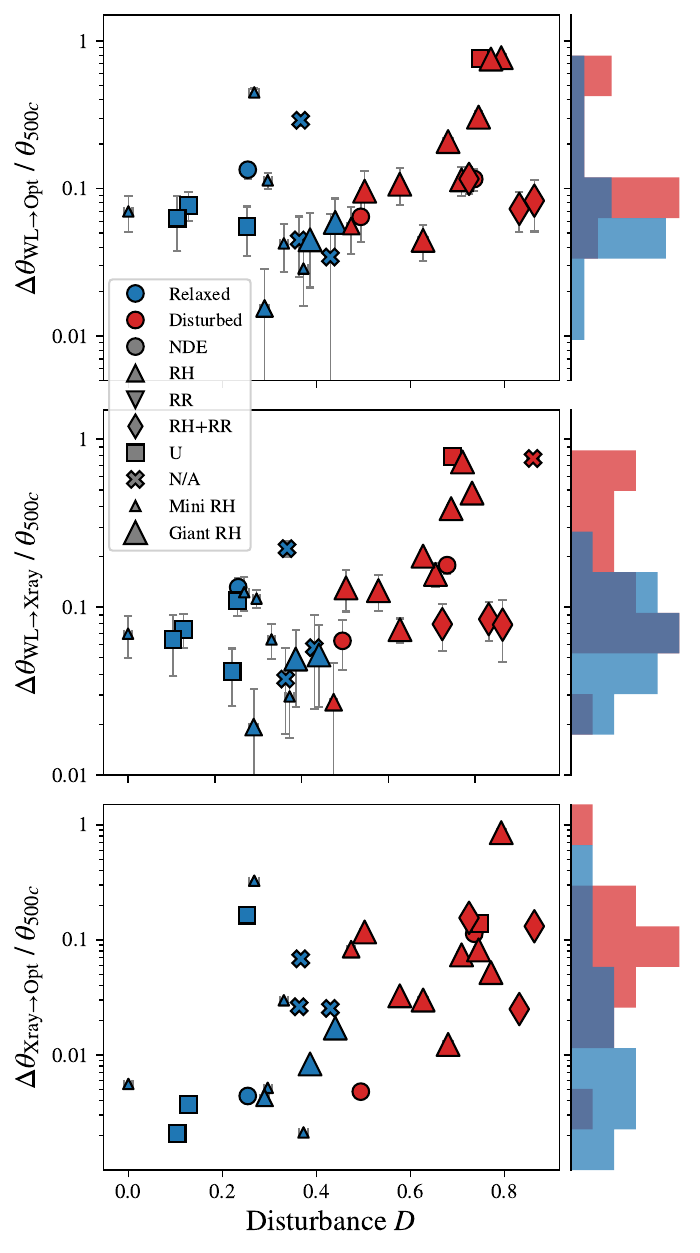}
    \caption{Apparent separations between the gas peak (X-ray), the BCG position (optical), and the main WL peak (WL), as a function of the disturbance parameter $D$ for each cluster in the sample. Vertical error bars show the RMS displacement of the main WL peak within its basin over the 1000 bootstrap realisations, and horizontal error bars the uncertainty on $D$. The side panels show the marginal distributions for relaxed (blue) and disturbed (red) populations.}
    \label{fig: center_offsets}
\end{figure}

The relative positions of cluster centres provide a diagnostic of the dynamical state of galaxy clusters. In Fig.~\ref{fig: center_offsets}, we present the distribution of apparent separations between three centre definitions as a function of the X-ray disturbance parameter $D$. We prefer the main WL peak to the WL centre for the separation measurement, because it targets the dominant dark matter component rather than averaging over the full projected mass distribution, making it a closer counterpart to the X-ray and optical point estimates. Positional noise in the WL peak makes the measured separations larger on average, so we treat them as apparent separations, following \citetalias{Umetsu2026}, and use them only to study their association with other cluster properties. The X-ray-to-optical separations are not affected, since their positional uncertainties are negligible. Individual separations and their uncertainties are listed in Table~\ref{tab: wl 2d properties}. To quantify the trends visible in Fig.~\ref{fig: center_offsets}, we compute the Spearman rank correlation coefficient $\rho_{\rm S}$ and its associated $p$-value, which measure the strength and statistical significance of a monotonic association between two variables. We propagate the uncertainties on $D$ and on the WL peak positions with 2000 Monte Carlo realisations, and quote half the 16th--84th percentile range of $\rho_{\rm S}$ as its uncertainty. We also recompute $\rho_{\rm S}$ with each cluster removed in turn, to check that no single system drives a correlation. When relevant, we report the median separation of a population with the 16th--84th percentiles of its cluster-to-cluster distribution, which include positional noise.

\subsubsection{X-ray-to-optical offsets}
\label{sec: X-ray-to-optical offsets}

The X-ray-to-optical offset is the most direct tracer of gas--galaxy decoupling and shows a clear, statistically significant positive correlation with the disturbance parameter $D$ across the 31 clusters with an optical centre ($\rho_{\rm S} = 0.52 \pm 0.01$, $p = 0.003$), which holds when any single cluster is removed ($p \leq 0.009$), confirming that this offset is a genuine dynamical signal rather than scatter. In relaxed systems, the BCG sits close to the hot gas peak, and several individual clusters have near-zero separations, such as A2261 ($0.002\,R_{500\mathrm{c}}^{\mathrm{SZ}}$), A1689 ($0.004\,R_{500\mathrm{c}}^{\mathrm{SZ}}$), A1413 ($0.005\,R_{500\mathrm{c}}^{\mathrm{SZ}}$), and RXJ1720 ($0.006\,R_{500\mathrm{c}}^{\mathrm{SZ}}$). Conversely, the collisionless nature of galaxies and dark matter leads to a decoupling of the galaxy distribution from the gas in merging systems \citep{Markevitch2004}, producing the larger separations of the disturbed clusters.

The most extreme individual case is A2069 ($0.854\,R_{500\mathrm{c}}^{\mathrm{SZ}}$, $D = 0.79$), a disturbed system hosting a giant radio halo. A2069 is a known multi-component cluster (A2069A/B), and its large offset likely reflects the presence of multiple mass clumps rather than a simple gas--galaxy displacement \citep[e.g.,][]{Drabent2015}. Notably, A2744 ($0.131\,R_{500\mathrm{c}}^{\mathrm{SZ}}$, $D = 0.86$), the most dynamically disturbed cluster with an optical centre in the sample, shows a considerably smaller offset, indicating that the degree of gas--galaxy decoupling does not scale simply with $D$.

Splitting the sample by population, the clearest difference in X-ray-to-optical separation appears in the combined dynamical--radio classification, with a median of $0.007^{+0.021}_{-0.003}\,R_{500\mathrm{c}}^{\mathrm{SZ}}$ for Relaxed$\times$RH ($N=8$) and $0.082^{+0.058}_{-0.052}\,R_{500\mathrm{c}}^{\mathrm{SZ}}$ for Disturbed$\times$RH ($N=13$) clusters (16th--84th percentiles of the cluster-to-cluster distribution). This suggests that radio haloes occur across a range of dynamical states rather than being confined to disturbed systems alone.

\subsubsection{WL centre offsets}
\label{sec: WL centre offsets}

The main WL peak, tracing the dominant dark matter component, shows a positive trend with $D$ for both the WL-to-X-ray and WL-to-optical separations. The correlation with $D$ is significant over the full sample for both the WL-to-X-ray separation ($\rho_{\rm S} = 0.53 \pm 0.05$, $p = 0.002$) and the WL-to-optical separation ($\rho_{\rm S} = 0.42 \pm 0.05$, $p = 0.019$). The WL-to-X-ray trend is consistent with asymmetric and multi-component mass distributions in merging systems shifting the dominant convergence peak away from the X-ray centre \citep{Zhang2023}. The weaker WL-to-optical correlation is expected, since $D$ is derived from X-ray morphological parameters and traces the gas distribution rather than the galaxy or dark matter distributions, whereas the WL-to-optical separation does not involve the X-ray centre.

Both correlations hold when any single cluster is removed, with $\rho_{\rm S} = 0.48$--$0.57$ and $p \leq 0.006$ for the WL-to-X-ray separation, and $\rho_{\rm S} = 0.38$--$0.51$ and $p \leq 0.04$ for the WL-to-optical separation. We find no evidence that the within-basin centroid scatter of the main WL peaks, in units of $R_{500\mathrm{c}}^{\mathrm{SZ}}$, correlates with $D$ ($\rho_{\rm S} = 0.07$, $p = 0.70$). To assess the sensitivity of the correlations to changes in which component ranks first, we repeat the peak selection on each of the 1000 perturbed maps and take the basin with the highest $\mathrm{S/N}_\kappa^{(\mathcal{R})}$ as the main WL peak. The component of the observed main peak remains first in 84\% of the maps, another component takes its place in 15\%, and no peak passes the selection in 0.2\%. Most of these changes occur in disturbed clusters with two components of comparable significance. Since each realisation adds a noise map to the observed one, the perturbed maps are noisier than the data, and the rate of rank changes depends on this added noise as well as on how close in significance the competing peaks are in the observed map. With the main WL peak reselected in each map, the WL-to-X-ray correlation persists ($\rho_{\rm S} = 0.47 \pm 0.12$, $p < 0.05$ in 83\% of the maps), whereas the weaker WL-to-optical correlation becomes marginal ($\rho_{\rm S} = 0.34 \pm 0.13$, $p < 0.05$ in 42\% of the maps).

The largest individual WL-to-X-ray separations are found in A2034 ($0.790 \pm 0.014\,R_{500\mathrm{c}}^{\mathrm{SZ}}$, $D = 0.75$, giant RH), A115 ($0.769 \pm 0.013\,R_{500\mathrm{c}}^{\mathrm{SZ}}$, $D = 0.93$), and A2254 ($0.733 \pm 0.019\,R_{500\mathrm{c}}^{\mathrm{SZ}}$, $D = 0.77$, giant RH), all strongly disturbed systems likely undergoing major mergers. A115 has long been recognised as a double cluster, with \citet{Beers1983} and \citet{Feretti1984} identifying two distinct X-ray peaks and, correspondingly, two separate structures in the galaxy distribution. \citet{Barrena2007} further characterised the merger via optical spectroscopy, reporting a hot, shock-heated region located between the two subclusters, and \citet{Botteon2016} detected a radio relic co-spatial with an X-ray surface-brightness discontinuity, interpreted as the shock front driven by the ongoing collision. A notable exception is A1068, a relaxed mini radio halo cluster ($D = 0.27$), which exhibits a large WL-to-optical separation ($0.448 \pm 0.028\,R_{500\mathrm{c}}^{\mathrm{SZ}}$) despite a moderate WL-to-X-ray separation ($0.123 \pm 0.028\,R_{500\mathrm{c}}^{\mathrm{SZ}}$). \citet{Govoni2009} identified two bright central radio galaxies in A1068, which likely explains the displacement of the optical centre from both the X-ray and WL peaks rather than reflecting a genuine dynamical perturbation of the cluster as a whole.

Overall, all three apparent separations correlate significantly with $D$ across the full sample, with the WL-to-X-ray separation showing the strongest association, closely followed by the X-ray-to-optical separation and, more weakly, the WL-to-optical separation, which is also the least robust to the reselection of the main WL peak. The separation of the main WL peak provides a complementary view of the same trend, consistent with the expectation that merger activity perturbs the projected dark matter distribution \citep{Cui2018, Zhang2023}.

These results can be compared with the WL-to-X-ray peak separations reported by \citetalias{Umetsu2026} for the 41 CHEX-MATE-AMALGAM clusters. They measured the separation between the X-ray peak and the maximum of the E-mode convergence map smoothed with a fixed Gaussian FWHM of 4~arcmin, and found a median of 0.54~arcmin, or $0.10\,R_{500\mathrm{c}}^{\mathrm{WL}}$, with about 80\% of the clusters within $0.2\,R_{500\mathrm{c}}^{\mathrm{WL}}$. For the 32 clusters of our sample with a WL peak, we find a median apparent separation of 0.49~arcmin, or $0.082\,R_{500\mathrm{c}}^{\mathrm{SZ}}$, with 78\% of the clusters within $0.2\,R_{500\mathrm{c}}^{\mathrm{SZ}}$. The two results are in good agreement, although they are not directly comparable: our sample is the subset of AMALGAM clusters with radio coverage, our maps use an adaptive smoothing (FWHM between 0.9 and 2.1~arcmin), our WL peak is the S/N$_{\kappa}$-weighted centroid of the most significant watershed basin rather than the map maximum, and we normalise separations by $R_{500\mathrm{c}}^{\mathrm{SZ}}$ rather than $R_{500\mathrm{c}}^{\mathrm{WL}}$. The three largest separations of \citetalias{Umetsu2026}, in A115, A2254, and A2069, are also among the four largest in our sample, together with A2034.

\subsection{Convergence aperture ratios from single WL maps}
\label{sec: subhalo mass ratios from single WL mass maps}

\begin{figure}[ht!]
\centering
\includegraphics[width=\columnwidth]{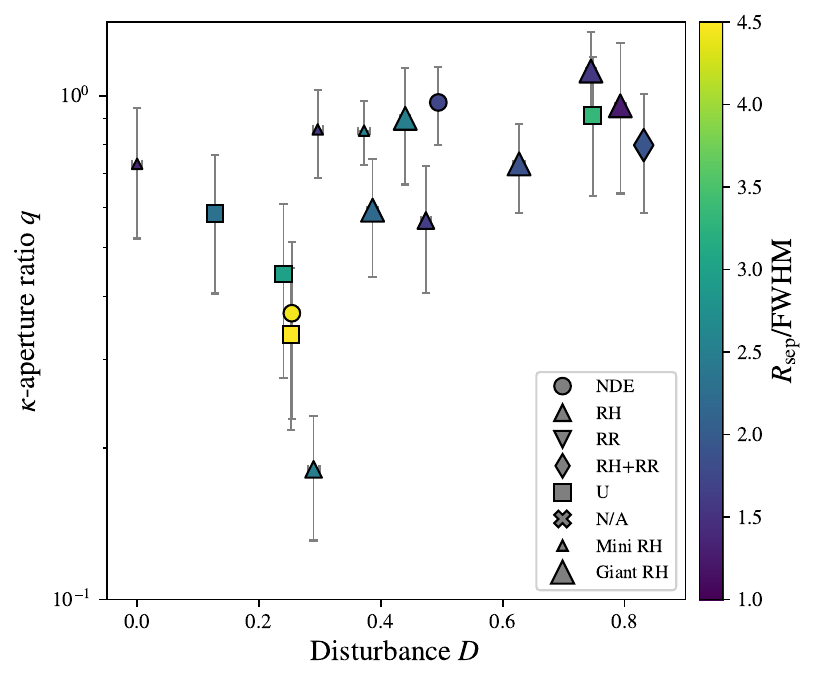}
    \caption{$\kappa$-aperture ratio $q$ between the second and main WL peaks as a function of the disturbance parameter $D$, for the 17 clusters with at least two WL peaks. The colour of the points gives the projected separation of the two peaks in units of the FWHM. Error bars show the noise uncertainty on $q$.}
    \label{fig: mass_ratio_vs_D}
\end{figure}

To characterise the level of projected substructure in the maps, we compare the convergence of the two most significant WL peaks in the 17 clusters where at least two peaks pass the selection. We define the $\kappa$-aperture ratio
\begin{equation}
q \equiv \frac{\bar{\kappa}_{\rm E}^{(2)}}{\bar{\kappa}_{\rm E}^{(1)}} \, ,
\label{eq: mass_ratio}
\end{equation}
where $\bar{\kappa}_{\rm E}^{(i)}$ is the inverse-variance weighted mean of $\kappa_{\rm E}$ within a circular aperture centred on the main ($i = 1$) or second ($i = 2$) WL peak. Both apertures have a radius of one FWHM, reduced to half the separation of the peaks for pairs closer than two FWHM so that they do not overlap. The ratio $q$ compares the mean convergence of the two components within the same aperture, which depends on their mass but also on their concentration and on the smoothing. A ratio close to unity indicates two components of comparable central convergence, whereas a low ratio indicates a dominant main component. \citet{Kong2026} ranked the merger state of simulated clusters by scaling a similar ratio by the projected separation of the two components, but this removes the amplitude information. We therefore keep the ratio alone, and consider the separation $R_{\rm sep}$ of the two peaks separately. The uncertainty on $q$ is the scatter of the ratio measured in the same apertures on the $\kappa_{\rm E}$ map perturbed by each of the bootstrap noise realisations. This uncertainty does not include changes in which components are detected, which we quantify with the mocks. For the 16 clusters with fewer than two WL peaks, $q$ is not defined, which means that two components could not be measured with the adopted resolution and detection criteria, not that these clusters lack substructure.

We find a significant positive correlation between $q$ and $D$ ($\rho_{\rm S} = 0.63 \pm 0.15$, $p = 0.006$, Fig.~\ref{fig: mass_ratio_vs_D}), with the uncertainty on $\rho_{\rm S}$ propagated from those on $q$ and $D$ as for the separations. The correlation holds when any single cluster is removed ($\rho_{\rm S} = 0.60$--$0.69$, $p \leq 0.015$). The ratio also decreases with the separation of the two peaks ($\rho_{\rm S} = -0.51 \pm 0.15$, $p = 0.04$), as expected when the apertures of close pairs sample the blended convergence of the two components, but the correlation with $D$ persists at fixed $R_{\rm sep}/{\rm FWHM}$ (partial $\rho_{\rm S} = 0.58$, $p = 0.02$). The clusters with a measured $q$ still have a finer median resolution than the others (FWHM of 303 and 359~kpc, respectively), so the correlation applies to the clusters in which two components could be resolved.

The highest ratios are found in disturbed clusters: MACSJ1149 ($q = 1.12 \pm 0.22$, $D = 0.74$), A2390 ($q = 0.97 \pm 0.17$, $D = 0.49$), A2069 ($q = 0.96 \pm 0.32$, $D = 0.79$), and A2034 ($q = 0.91 \pm 0.28$, $D = 0.75$). A ratio above unity, as in MACSJ1149, arises because the peaks are ranked by the significance integrated over their basins, whereas $q$ compares the mean convergence within the apertures: an extended main basin can be more significant than a second, more concentrated peak.

Several clusters classified as dynamically relaxed nonetheless show a high ratio. A697 and A2261 both have only moderate disturbance parameters ($D = 0.44$ and $D = 0.37$, respectively), yet $q = 0.90 \pm 0.24$ and $0.85 \pm 0.12$ for well-separated pairs (2.5 and 2.6~FWHM). For A697, this is further supported by the presence of a radio halo with an unusually steep spectral index, $\alpha \simeq 1.7$--$1.8$ between 325~MHz and 1.4~GHz \citep{Macario2010}. A2261 shows an east--west elongated convergence morphology and hosts a compact radio source, $R_{\rm e} = 72$~kpc, consistent with the typical size of mini haloes \citep{Botteon2022}, despite an earlier classification as a megaparsec-scale source \citep{Sommer2017}. A1413 ($D = 0.30$), which hosts only a mini halo \citep{Savini2019, Riseley2023, Lusetti2024}, also shows a high ratio ($q = 0.86 \pm 0.17$), but for one of the closest pairs of the sample ($R_{\rm sep} = 310$~kpc, or 1.6~FWHM), where the two apertures sample a partly blended convergence. MACSJ0417 ($D = 0.39$) shows a moderate ratio ($q = 0.59 \pm 0.16$) for the second most widely separated pair of the sample ($R_{\rm sep} = 1065$~kpc, after A1914). \citet{Pandge2019} classified this cluster as a dissociative merger with a low-mass subcluster ($M_{200\mathrm{c}} = 2\times10^{14}\,M_\odot$) trailing the main halo ($M_{200\mathrm{c}} = 11.5\times10^{14}\,M_\odot$), qualitatively consistent with the unequal and well-separated pair we recover here. A697 and MACSJ0417 are further discussed in Appendix~\ref{sec: outliers}.

A2069 and A209 illustrate the same trend at the disturbed end of the sample: both are strongly disturbed clusters ($D = 0.79$ and $D = 0.63$, respectively) hosting giant radio haloes, with high ratios ($q = 0.96 \pm 0.32$ and $0.73 \pm 0.15$) consistent with their independently reported merging morphologies. A2069 is a known double cluster system with extended diffuse radio emission detected in both components \citep{Drabent2015, Botteon2022}, while A209 shows reported shock and cold-front features in the north-west and south-east, respectively \citep{Feng2024}. At the relaxed end, A1689 ($D = 0.29$) shows the lowest ratio of the sample ($q = 0.18 \pm 0.05$), followed by A1914 ($q = 0.34 \pm 0.12$) and A1902 ($q = 0.37 \pm 0.14$, both with $D = 0.25$), consistent with a strongly dominant main component. A1689's low $q$ is in tension with independent evidence that the cluster is strongly elongated along the line of sight \citep{Chappuis2025}, indicating that 2D indicators such as $D$ and $q$ cannot fully capture the three-dimensional dynamical state of a cluster.

\subsection{Mass, concentration and miscentring from stacked WL mass profiles}
\label{sec: Mass, concentration and miscentring from stacked WL mass profiles}

\begin{figure}[ht!]
    \centering
    \includegraphics[width=\columnwidth]{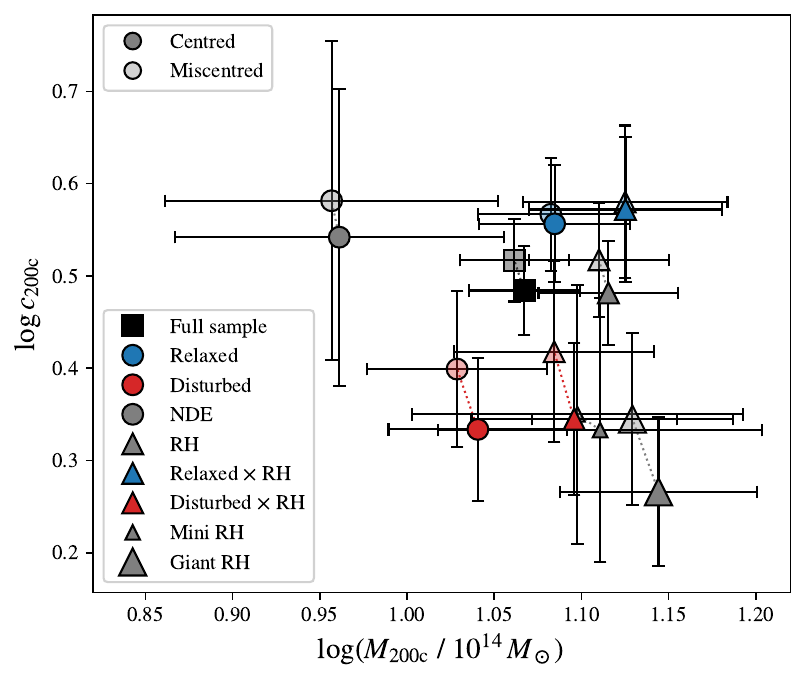}
    \caption{Mass ($\log M_{200\mathrm{c}}$) and concentration ($\log c_{200\mathrm{c}}$) derived from X-ray-centred stacked mass profiles for each cluster population. Markers with full colours show the centred model, and markers with faded colours show the miscentred model. Note that the cluster populations shown are not independent.}
    \label{fig: stack_logM_logc}
\end{figure}

\begin{figure}[ht!]
    \centering
    \includegraphics[width=\columnwidth]{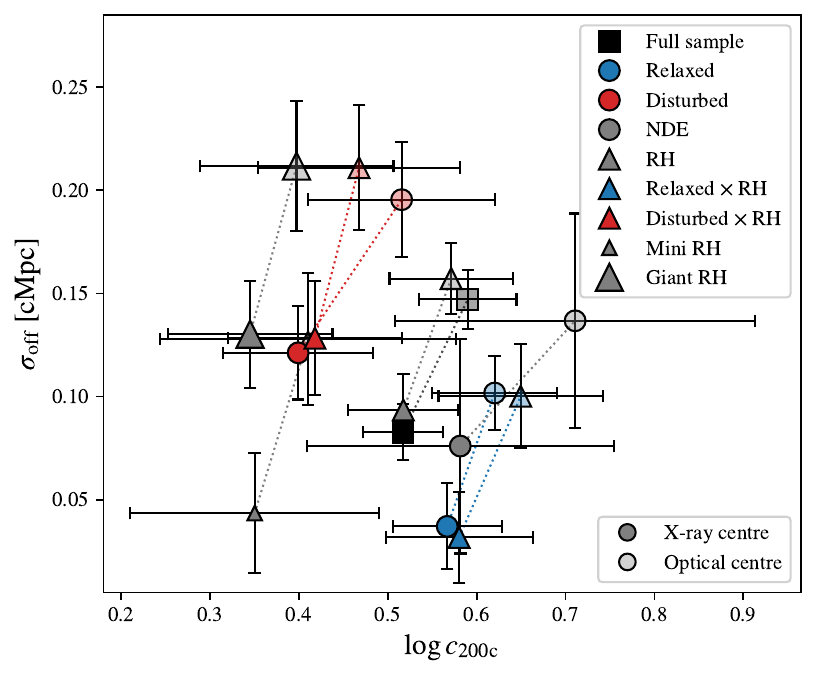}
    \caption{Concentration ($\log c_{200\mathrm{c}}$) and miscentring offset scale ($\sigma_{\rm off}$) from the miscentred model for each cluster population. Markers with full colours show stacked profiles centred on the X-ray peak, and markers with faded colours show profiles centred on the BCG. Note that the cluster populations shown are not independent.}
    \label{fig: stack_logc_sigmaoff}
\end{figure}

\begin{table*}[ht!]
\centering
\caption{Stacked weak lensing mass, concentration, and miscentring parameters for different cluster populations.}
\label{tab: stacked_wl_results_xray}
\resizebox{\textwidth}{!}{
\begin{tabular}{lcccccccc}
\hline
Population
& $N$
& $n_{\rm gal}$
& S/N$_{\Delta\Sigma}^{<4 \mathrm{cMpc}}$
& $M_{200\mathrm{c}}^{\rm cen}$
& $c_{200\mathrm{c}}^{\rm cen}$
& $M_{200\mathrm{c}}^{\rm mis}$
& $c_{200\mathrm{c}}^{\rm mis}$
& $\sigma_{\rm off}$ \\
\hline

Full Sample
& 33
& 231.94
& 34.6
& $11.84 \pm 0.79$
& $2.96 \pm 0.29$
& $11.83 \pm 0.75$
& $3.12 \pm 0.32$
& $0.080 \pm 0.014$ \\

\addlinespace

Relaxed
& 16
& 124.66
& 27.3
& $12.48 \pm 1.04$
& $3.44 \pm 0.44$
& $12.44 \pm 1.07$
& $3.51 \pm 0.46$
& $0.038 \pm 0.021$ \\

Disturbed
& 17
& 106.31
& 20.8
& $11.00 \pm 1.11$
& $2.13 \pm 0.33$
& $10.80 \pm 1.10$
& $2.47 \pm 0.43$
& $0.119 \pm 0.021$ \\

\addlinespace

No Diffuse Emission (NDE)
& 3
& 27.49
& 9.6
& $9.18 \pm 1.77$
& $3.47 \pm 1.12$
& $9.07 \pm 1.78$
& $3.78 \pm 1.36$
& $0.070 \pm 0.047$ \\

Radio Halo (RH)
& 21
& 142.67
& 29.7
& $13.41 \pm 1.03$
& $2.90 \pm 0.33$
& $13.12 \pm 1.04$
& $3.17 \pm 0.39$
& $0.090 \pm 0.017$ \\

\addlinespace

Mini RH
& 5
& 37.08
& 14.7
& $12.94 \pm 2.51$
& $2.13 \pm 0.65$
& $13.08 \pm 2.51$
& $2.15 \pm 0.63$
& $0.043 \pm 0.027$ \\

Giant RH
& 14
& 79.56
& 20.6
& $13.89 \pm 1.52$
& $1.86 \pm 0.31$
& $13.48 \pm 1.50$
& $2.19 \pm 0.41$
& $0.131 \pm 0.026$ \\

\addlinespace

Relaxed $\times$ RH
& 8
& 67.87
& 22.0
& $13.89 \pm 1.58$
& $3.51 \pm 0.59$
& $13.87 \pm 1.55$
& $3.55 \pm 0.60$
& $0.035 \pm 0.023$ \\

Disturbed $\times$ RH
& 13
& 74.14
& 19.3
& $12.35 \pm 1.40$
& $2.24 \pm 0.39$
& $12.03 \pm 1.37$
& $2.62 \pm 0.53$
& $0.128 \pm 0.027$ \\

\hline
\end{tabular}
}
\tablefoot{
Results are derived using X-ray centring. Values are given as CBI $\pm$ SBI. The superscripts cen and mis refer to the centred and miscentred models, respectively. $M_{200\mathrm{c}}$, $\sigma_{\rm off}$, and $n_{\rm gal}$ are in units of $10^{14}\,M_\odot$, comoving Mpc, and arcmin$^{-2}$, respectively. $n_{\rm gal}$ is the number density of the sources within the fitted radial range. Mass and concentration are fitted in logarithmic space, and their linear uncertainties are obtained by first-order propagation.}
\end{table*}

The concentration of an individual cluster is mainly constrained by the innermost radial bins, where the lensing signal is most affected by shape noise, cluster-member contamination, and miscentring. Individual concentrations are therefore noisy and partly driven by the adopted priors, uniform in $\log c_{200\mathrm{c}} \in [0, \log 20]$, and their scatter is too large to resolve differences between cluster populations. Such differences can be constrained either by combining the individual measurements in a hierarchical analysis, as done by \citetalias{Umetsu2026} for the concentration--mass relation, or by stacking. Stacking convergence maps in equatorial coordinates averages out the anisotropies of the projected mass distributions. Azimuthally averaged tangential reduced shear profiles therefore provide a more robust description of the halo properties, and we derive population-level constraints from stacked shear profiles rather than from stacked mass maps. The gain in S/N$_{\Delta\Sigma}$ allows us to constrain the concentration and miscentring of each population jointly, which remain only weakly constrained in individual cluster fits.

Table~\ref{tab: stacked_wl_results_xray} lists the results of the centred and miscentred models fitted to each stacked profile. Below, we first compare the two models, then discuss the effect of the centre choice, and finally compare the cluster populations. When comparing two measurements of a parameter $p$, we quote their difference $\Delta p$ and its significance $N_\sigma = |\Delta p|/\sqrt{\sigma_1^2 + \sigma_2^2 - 2\rho\,\sigma_1\sigma_2}$, where $\sigma_1$ and $\sigma_2$ are the SBI of the two measurements and $\rho$ the correlation coefficient of their errors. The correlation vanishes between the populations that we compare (Relaxed and Disturbed, Mini RH and Giant RH, Relaxed $\times$ RH and Disturbed $\times$ RH), which share no clusters, whereas for the same population stacked about two centres it is estimated as described below. For mass and concentration, $\Delta p$ is computed in logarithmic space and given in dex. Between the two models, which are fitted to the same profile, we quote only $\Delta p$.

Figure~\ref{fig: stack_logM_logc} compares the two models for X-ray-centred profiles. The masses are almost unchanged, with $|\Delta\log M_{200\mathrm{c}}| \leq 0.013$ for all populations, well below the statistical uncertainties ($0.03$--$0.09$~dex). The concentration, instead, is systematically higher in the miscentred model, since part of the suppression of the inner signal is now attributed to miscentring rather than to a shallower profile. The difference is small for relaxed populations ($\Delta\log c_{200\mathrm{c}} = +0.010$ for Relaxed and $+0.005$ for Relaxed $\times$ RH), and largest for the populations with the lowest concentrations and the largest offsets ($\Delta\log c_{200\mathrm{c}} = +0.065$ for Disturbed, $+0.067$ for Disturbed $\times$ RH, and $+0.071$ for Giant RH). The Mini RH population is an exception: despite a low concentration in the centred model ($c_{200\mathrm{c}}^{\rm cen} = 2.13 \pm 0.65$), its concentration barely changes ($\Delta\log c_{200\mathrm{c}} = +0.005$), consistent with its small offset scale. This suggests that the shallower profile of this population is not driven by miscentring.

To test for a systematic centre-dependent bias in the stacked constraints, we compared the centred-model mass and concentration obtained under X-ray, optical, and WL centring. The optical stacks exclude A115 and A586, which have no optical centre. The stacked profiles of a population about two centres share most of their sources, so the errors of the two fits are strongly correlated. We estimated $\rho$ by propagating the shape-noise covariance between the two profiles, computed from the sources shared by each pair of radial bins and from the difference of their tangential directions, to the fitted parameters through the model derivatives. We find $\rho = 0.92$--$0.99$ for the mass and $\rho = 0.78$--$0.96$ for the concentration, which is constrained by the inner bins, where the two centres differ most. These values neglect the LSS contribution, which is nearly identical for two close centres, and are therefore conservative. The optical and X-ray centring give consistent results, with $|\Delta\log M_{200\mathrm{c}}| \leq 0.021$ and $|\Delta\log c_{200\mathrm{c}}| \leq 0.08$ ($N_\sigma \leq 2.0$) for all populations, the largest differences being found for the Giant RH and Disturbed $\times$ RH populations. The WL centring yields instead higher masses for all populations, and lower or similar concentrations than the X-ray centring. For the full sample, we find $\Delta\log M_{200\mathrm{c}} = +0.028$ ($N_\sigma = 3.1$) and $\Delta\log c_{200\mathrm{c}} = -0.052$ ($N_\sigma = 2.3$) between the WL and X-ray centring, and $\Delta\log M_{200\mathrm{c}} = +0.034$ ($N_\sigma = 3.0$) and $\Delta\log c_{200\mathrm{c}} = -0.056$ ($N_\sigma = 2.2$) between the WL and optical centring. The shift follows the mass--concentration degeneracy, as expected if the WL centre, measured on a smoothed and noisy map, is offset from the densest core and lowers the inner signal. It is comparable to the statistical uncertainties of the full-sample fit, but does not affect the population comparisons below, which are based on the X-ray and optical centres.

In the miscentred model, the centre choice affects instead the miscentring parameters (Fig.~\ref{fig: stack_logc_sigmaoff}). For all populations, optical centring yields larger offset scales, with $\Delta\sigma_{\rm off} = +0.06$ to $+0.08$~cMpc ($N_\sigma = 2.0$--$3.3$, except for the NDE population), and higher concentrations, with $\Delta\log c_{200\mathrm{c}} = +0.04$ to $+0.13$ ($N_\sigma \leq 1.2$). These $N_\sigma$ neglect the correlation between the two centres, which the shared-source estimate does not capture for the offset term. For the full sample, we find $\sigma_{\rm off} = 0.146 \pm 0.014$~cMpc and $c_{200\mathrm{c}}^{\rm mis} = 3.77 \pm 0.47$, compared to $0.080 \pm 0.014$~cMpc and $3.12 \pm 0.32$ with X-ray centring. Since the centred-model results from the two centres are nearly identical (e.g., $c_{200\mathrm{c}}^{\rm cen} = 2.98 \pm 0.29$ and $2.96 \pm 0.29$ for the full sample), the stacked profiles themselves are consistent. The difference arises from the offset term in Eq.~(\ref{eq: like_off}): the separations between the BCG and the WL centre are larger than those between the X-ray peak and the WL centre, which leads to a larger $\sigma_{\rm off}$ and, through the degeneracy between the two parameters, to a higher concentration. The two centres give the same ordering of the populations, and we use the X-ray-centred results in the following.

All populations fall within the same broad mass range ($M_{200\mathrm{c}}^{\rm mis} \simeq 9.07$--$13.87\times10^{14}\,M_\odot$, corresponding to a factor of approximately 1.5 in mass), and no significant mass difference is observed between relaxed ($M_{200\mathrm{c}}^{\rm mis} = 12.44 \pm 1.07\times10^{14}\,M_\odot$) and disturbed clusters ($M_{200\mathrm{c}}^{\rm mis} = 10.80 \pm 1.10\times10^{14}\,M_\odot$), with $\Delta\log M_{200\mathrm{c}} = 0.061$ ($N_\sigma = 1.1$). Since the masses from the two models also agree within $0.013$~dex, mass differences between subsamples do not drive the trends in concentration and miscentring discussed below.

A separation between populations emerges when the sample is split by dynamical state. Relaxed clusters exhibit a higher concentration ($c_{200\mathrm{c}}^{\rm mis} = 3.51 \pm 0.46$) and a smaller offset scale ($\sigma_{\rm off} = 0.038 \pm 0.021$~cMpc) than disturbed clusters ($c_{200\mathrm{c}}^{\rm mis} = 2.47 \pm 0.43$, $\sigma_{\rm off} = 0.119 \pm 0.021$~cMpc). The offset scales differ by $\Delta\sigma_{\rm off} = 0.080$~cMpc ($N_\sigma = 2.7$, and $N_\sigma = 2.9$ with optical centring). The concentrations differ by $\Delta\log c_{200\mathrm{c}} = 0.152$ ($N_\sigma = 1.6$), compared to $\Delta\log c_{200\mathrm{c}} = 0.208$ ($N_\sigma = 2.4$) in the centred model. Part of the concentration difference found with centred profiles therefore arises from the larger offsets of disturbed clusters. This is consistent with expectations: relaxed systems are more centrally concentrated and well-centred \citep{NFW1997, Neto2007}, whereas mergers produce shallower profiles and larger centre offsets \citep{Cui2016, Finner2025}.

The radio-based classification alone shows weaker discrimination than the X-ray morphological classification. The radio halo population as a whole ($N = 21$) occupies an intermediate regime, with $c_{200\mathrm{c}}^{\rm mis} = 3.17 \pm 0.39$ and $\sigma_{\rm off} = 0.090 \pm 0.017$~cMpc, close to the full-sample values ($c_{200\mathrm{c}}^{\rm mis} = 3.12 \pm 0.32$, $\sigma_{\rm off} = 0.080 \pm 0.014$~cMpc). This reflects the heterogeneous mix of dynamical states within the radio halo population, where the radio classification alone does not distinguish between systems hosting extended merger-driven emission and those with more compact diffuse radio sources in otherwise regular clusters. Refining the radio classification by distinguishing between giant and mini radio haloes removes some of this ambiguity and reveals a closer agreement with the dynamical state. The NDE population, based on only three clusters, has large uncertainties ($c_{200\mathrm{c}}^{\rm mis} = 3.78 \pm 1.36$, $\sigma_{\rm off} = 0.070 \pm 0.047$~cMpc) that are consistent with both the relaxed and the full-sample values.

Clusters with mini radio haloes have a small offset scale ($\sigma_{\rm off} = 0.043 \pm 0.027$~cMpc), consistent with the relaxed population, in line with all Mini RH hosts lying below the median disturbance of the sample. Their concentration ($c_{200\mathrm{c}}^{\rm mis} = 2.15 \pm 0.63$) is lower than that of the relaxed population, but the uncertainties are large owing to the small sample size ($N = 5$). A low concentration together with a well-centred mass distribution may indicate haloes that have not yet reached virial equilibrium, for example following minor mergers. These can perturb the cluster core and induce gas sloshing without displacing the centre of mass, a mechanism associated with mini radio haloes \citep{Mazzotta2008, ZuHone2013}. Clusters hosting giant radio haloes, by contrast, show a large offset scale ($\sigma_{\rm off} = 0.131 \pm 0.026$~cMpc) and a low concentration ($c_{200\mathrm{c}}^{\rm mis} = 2.19 \pm 0.41$), closely matching the disturbed population. The two radio halo classes are thus separated in offset scale ($\Delta\sigma_{\rm off} = 0.088$~cMpc, $N_\sigma = 2.3$), but not in concentration ($\Delta\log c_{200\mathrm{c}} = 0.008$, $N_\sigma = 0.1$). Removing the four giant haloes classified from visual inspection alone gives consistent results for the remaining ten clusters ($\sigma_{\rm off} = 0.133 \pm 0.031$~cMpc and $c_{200\mathrm{c}}^{\rm mis} = 1.93 \pm 0.44$), and the separation from the Mini RH population in offset scale is unchanged ($N_\sigma = 2.2$). The two classes also differ in redshift, with medians of 0.15 for Mini RH and 0.29 for Giant RH hosts, and three of the five mini haloes are classified from visual inspection alone. This supports the interpretation that giant radio haloes are preferentially associated with merger-driven activity, while more compact diffuse emission can arise across a broader range of dynamical states, including partially relaxed systems with residual non-thermal activity \citep{Cassano2023}.

Combining radio and dynamical classifications confirms these trends. The Relaxed $\times$ RH population occupies the high-concentration, low-miscentring regime ($c_{200\mathrm{c}}^{\rm mis} = 3.55 \pm 0.60$, $\sigma_{\rm off} = 0.035 \pm 0.023$~cMpc), indicating that even in the presence of diffuse radio emission, the less disturbed systems retain well-defined centres and steep density profiles. Conversely, the Disturbed $\times$ RH population lies in the low-concentration, high-miscentring regime ($c_{200\mathrm{c}}^{\rm mis} = 2.62 \pm 0.53$, $\sigma_{\rm off} = 0.128 \pm 0.027$~cMpc). The two populations differ by $\Delta\sigma_{\rm off} = 0.093$~cMpc ($N_\sigma = 2.6$) and by $\Delta\log c_{200\mathrm{c}} = 0.132$ ($N_\sigma = 1.2$), compared to $\Delta\log c_{200\mathrm{c}} = 0.194$ ($N_\sigma = 1.9$) in the centred model. The Disturbed $\times$ RH and Giant RH populations overlap strongly (12 of the 13 Disturbed $\times$ RH clusters host a giant radio halo, a 92\% overlap). These results support the established connection between giant radio haloes and merger activity \citep{Cassano2010, Cuciti2021}.

Overall, Figs.~\ref{fig: stack_logM_logc} and~\ref{fig: stack_logc_sigmaoff} show that the miscentring offset scale is the most robust tracer of cluster dynamical state among the stacked WL parameters, with consistent trends across morphological and radio-based classifications and centre choices. Concentration differences between populations persist when miscentring is modelled jointly, but at a lower significance than in centred fits.




\section{Conclusion} \label{sec: Conclusion}

\subsection{Summary} \label{sec: Summary}

We have presented a weak lensing analysis of 33 galaxy clusters drawn from the CHEX-MATE-AMALGAM sample, combining LoTSS-DR3 and MeerKAT radio observations with the AMALGAM shear catalogues \citep{Gavazzi2026}. We adopted the background samples of \citet{Umetsu2026}, selected in colour--colour space for 22 clusters and with an empirical cluster-membership score for the other 11. We calibrated the detection of projected substructures, and characterised the positional accuracy of the WL peaks, with simulated 2:1 mergers observed with the source catalogue of each cluster.

Our main results are as follows.

\begin{enumerate}

\item We measured apparent separations between the X-ray peak, the BCG, and the main WL peak, with WL positional uncertainties estimated from bootstrap realisations of the convergence maps (Sect.~\ref{sec: Centre offsets from single WL mass maps}). All three separations correlate with the disturbance parameter $D$: the WL-to-X-ray separation shows the strongest association ($\rho_{\mathrm{S}} = 0.53 \pm 0.05$, $p = 0.002$), followed by the X-ray-to-optical ($\rho_{\mathrm{S}} = 0.52 \pm 0.01$, $p = 0.003$) and WL-to-optical separations ($\rho_{\mathrm{S}} = 0.42 \pm 0.05$, $p = 0.019$). These correlations hold when any single cluster is removed, and the within-basin positional uncertainties of the main WL peaks do not correlate with $D$. When the main WL peak is reselected in each noise realisation, the WL-to-X-ray correlation persists ($p < 0.05$ in 83\% of the maps), whereas the WL-to-optical correlation becomes marginal ($p < 0.05$ in 42\%). Our median WL-to-X-ray separation, 0.49~arcmin, agrees with that found by \citetalias{Umetsu2026} for the 41 CHEX-MATE-AMALGAM clusters.

\item Our three-step detection of projected substructures leaves a false detection in 7\% of the noise-only mocks (Sect.~\ref{sec: Simulated mergers}). It recovers both haloes of a 2:1 merger in 9\%, 42\%, and 54\% of the mocks for separations of $R_{500\mathrm{c}}^{\mathrm{SZ}}/4$, $R_{500\mathrm{c}}^{\mathrm{SZ}}/2$, and $R_{500\mathrm{c}}^{\mathrm{SZ}}$, respectively. Two components closer than about one FWHM are rarely resolved, while at large separation the detection is limited by the signal of the secondary halo. Seventeen clusters have at least two WL peaks. Their $\kappa$-aperture ratio $q$ correlates with $D$ ($\rho_{\mathrm{S}} = 0.63 \pm 0.15$, $p = 0.006$, Sect.~\ref{sec: subhalo mass ratios from single WL mass maps}), and the correlation persists at fixed separation in units of the FWHM. Some clusters below the median $D$ of the sample show high ratios, such as A697 ($q = 0.90 \pm 0.24$), which also hosts a giant radio halo, suggesting merger activity not captured by its projected X-ray morphology (Appendix~\ref{sec: outliers}).

\item Fitting mass, concentration, and offset scale jointly to the stacked profiles, with the offset scale anchored by the measured separations between the stacking centre and the WL centre (Sect.~\ref{sec: Mass, concentration and miscentring from stacked WL mass profiles}), relaxed and disturbed clusters differ mainly in offset scale ($\sigma_{\mathrm{off}} = 0.038 \pm 0.021$ and $0.119 \pm 0.021$~cMpc, $N_\sigma = 2.7$). Their concentrations ($c_{200\mathrm{c}} = 3.51 \pm 0.46$ and $2.47 \pm 0.43$) differ by $N_\sigma = 1.6$, compared with $N_\sigma = 2.4$ when miscentring is not modelled, so part of the concentration contrast of centred fits arises from the larger offsets of disturbed clusters. The masses of the centred and miscentred models agree within 0.013~dex, and the relaxed and disturbed populations do not differ significantly in mass ($N_\sigma = 1.1$), so mass differences do not drive these trends. Optical centring gives larger offset scales and concentrations, but the same ordering of the populations. WL centring yields a full-sample mass higher by 0.028~dex ($N_\sigma = 3.1$) and a concentration lower by 0.052~dex ($N_\sigma = 2.3$) than X-ray centring, once the correlation between the two stacks is included.

\item The radio classification separates the stacked WL results less clearly than the X-ray disturbance (Sect.~\ref{sec: Mass, concentration and miscentring from stacked WL mass profiles}). The radio halo population as a whole lies between the relaxed and disturbed populations. Clusters hosting giant radio haloes have a larger offset scale than those hosting mini haloes ($0.131 \pm 0.026$ against $0.043 \pm 0.027$~cMpc, $N_\sigma = 2.3$), but a similar concentration ($2.19 \pm 0.41$ and $2.15 \pm 0.63$, $N_\sigma = 0.1$). The difference in offset scale persists when the giant haloes classified from visual inspection alone are removed. These comparisons rely on five mini haloes, three of them classified from visual inspection alone, at lower redshift than the giant haloes (median $z = 0.15$ against 0.29). Moreover, 12 of the 13 disturbed clusters with a radio halo host a giant radio halo, so the radio and X-ray results are not independent, and the three clusters without diffuse emission give only weak constraints.

\end{enumerate}

Taken together, apparent centre separations, projected substructure, and the miscentring of stacked profiles consistently follow the X-ray dynamical state of our sample. Weak lensing thus provides a complementary gravitational probe of cluster mass structure, in which clusters hosting giant radio haloes show larger offsets between their X-ray and mass centres, in line with the merger--radio halo connection. These results apply to the selected sample, which is on average less disturbed than the parent CHEX-MATE sample (Appendix~\ref{sec: selection effects}).

\subsection{Future directions}
\label{sec: future directions}

The analysis presented here can be extended in several directions. A first extension is the detailed study of individual high-S/N clusters, such as A370 (S/N$_{\Delta\Sigma}^{<4\,\mathrm{Mpc}} = 10.74$, S/N$_{\kappa}^{<R_{500\mathrm{c}}} = 10.98$) or A209 (S/N$_{\Delta\Sigma}^{<4\,\mathrm{Mpc}} = 8.07$, S/N$_{\kappa}^{<R_{500\mathrm{c}}} = 9.14$), for which multi-component mass modelling can separate the main halo from substructures, constrain merger mass ratios, and directly connect the projected dark matter distribution to the spatial properties of the radio emission and the X-ray-emitting gas. Well-studied systems such as A2744 \citep[S/N$_{\Delta\Sigma}^{<4\,\mathrm{Mpc}} = 5.27$, S/N$_{\kappa}^{<R_{500\mathrm{c}}} = 5.52$;][]{Rajpurohit2021} and A1689 \citep[S/N$_{\Delta\Sigma}^{<4\,\mathrm{Mpc}} = 11.93$, S/N$_{\kappa}^{<R_{500\mathrm{c}}} = 8.71$;][]{Chappuis2025} are also natural targets for such analyses. In cases where multiple convergence peaks are detected, separate NFW fits to each component can provide direct constraints on merger configurations \citep[e.g.,][]{HyeongHan2024, Finner2025}.

A second direction is the measurement of projected halo ellipticity from WL mass maps, for example, by stacking clusters aligned along the major axis of the convergence distribution \citep[e.g.,][]{Okabe2025}. The ellipticity of the projected dark matter distribution encodes both the intrinsic halo triaxiality and the anisotropy induced by mergers, and can be compared to the morphology and orientation of diffuse radio emission and associated relics.

Finally, the upcoming \Euclid data releases will provide a major step forward. The \Euclid DR1 footprint partially overlaps with the LoTSS-DR3 survey and MeerKAT observations (Fig.~\ref{fig: sky_coverage}), and its combination of depth ($n_{\mathrm{gal}} \simeq 30~\mathrm{arcmin}^{-2}$) and large sky coverage will enable this analysis to be extended to cluster samples orders of magnitude larger, spanning a wider range of cluster redshifts and masses. This increase in statistical power will be key to transforming the indicative trends identified here into robust constraints on the link between dark matter assembly and diffuse radio emission.



\begin{acknowledgements}
We are grateful to the members of the CHEX-MATE Lensing and Radio Working Groups for useful discussions.
L.I. acknowledges financial support from the INAF grants 2023 ``Testing the origin of giant radio halos with joint LOFAR'' (1.05.23.05.11) and ``Gravitational lensing detection of matter distribution at galaxy cluster boundaries and beyond'' (1.05.23.06.17).
K.U. acknowledges support from the National Science and Technology Council, Taiwan (grants NSTC 112-2112-M-001-027-MY3 and NSTC 115-2112-M-001-027-) and from the Academia Sinica Investigator Award (grant AS-IA-112-M04).
M.R., F.G., and A.B. acknowledge the financial contribution from the INAF GO grant 1.05.24.02.10 ``Extended Radio Emission in Galaxy Clusters at deep focus with MeerKAT''.
A.B. and M.B. acknowledge support from the ERC CoG $\vec{B}$ELOVED, GA N.101169773.
J.S. acknowledges support from NASA grants 80NSSC25K0006 and 80NSSC25K8009.
The results reported in this article are based on data obtained with \textit{XMM-Newton}, an ESA science mission with instruments and contributions directly funded by ESA Member States and NASA.
\textit{Planck} (\texttt{www.esa.int/Planck}) was an ESA project with instruments provided by two scientific consortia funded by ESA member states (in particular the lead countries France and Italy), with contributions from NASA (USA) and telescope reflectors provided by a collaboration between ESA and a scientific consortium led and funded by Denmark.
This work is based on observations from the Canada-France-Hawaii Telescope, which is operated by the National Research Council of Canada, the Centre National de la Recherche Scientifique, and the University of Hawaii, and on data collected at Subaru Telescope and obtained from SMOKA, which is operated by the Astronomy Data Center, National Astronomical Observatory of Japan.
LOFAR data products were provided by the LOFAR Surveys Key Science project (LSKSP; \texttt{https://lofar-surveys.org/}) and were derived from observations with the International LOFAR Telescope (ILT). LOFAR \citep{vanHaarlem2013} is the Low Frequency Array designed and constructed by ASTRON. It has observing, data processing, and data storage facilities in several countries, which are owned by various parties (each with their own funding sources), and which are collectively operated by the ILT foundation under a joint scientific policy. The efforts of the LSKSP have benefited from funding from the European Research Council, NOVA, NWO, CNRS-INSU, the SURF Co-operative, the UK Science and Technology Funding Council and the J\"ulich Supercomputing Centre.
The MeerKAT telescope is operated by the South African Radio Astronomy Observatory, which is a facility of the National Research Foundation, an agency of the Department of Science and Innovation. The MGCLS data products were provided by the South African Radio Astronomy Observatory and the MGCLS team and were derived from observations with the MeerKAT radio telescope.
\end{acknowledgements}





\citestyle{aa}
\bibliographystyle{aa}
\bibliography{biblio, Euclid}


\appendix

\section{Data validation} \label{sec: Data validation}

\subsection{Disturbance versus morphological parameter}
\label{sec: D vs M}

\begin{figure}[ht!]
\centering
\includegraphics[width=\columnwidth]{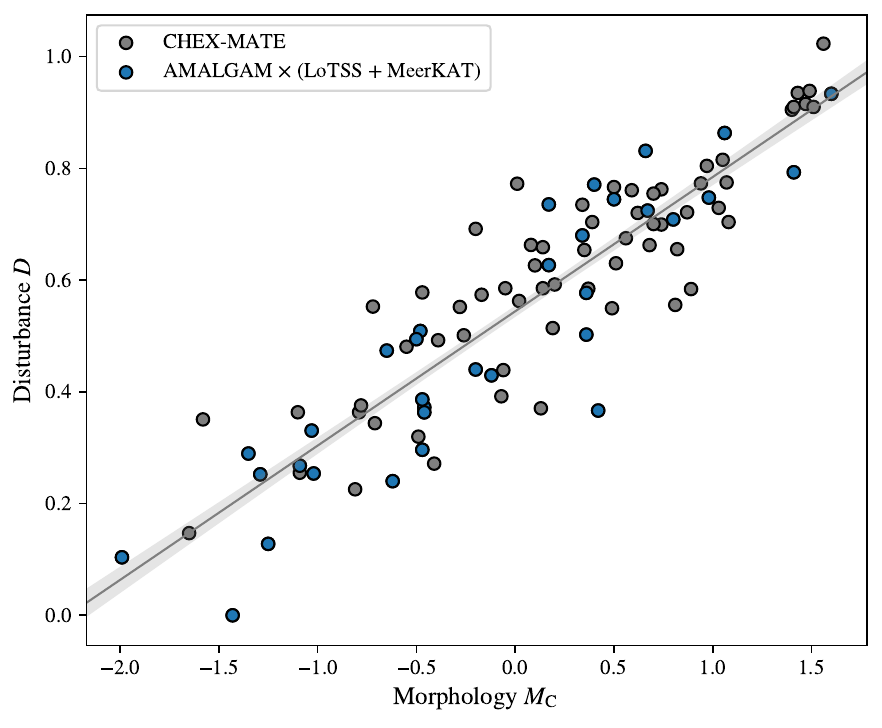}
\caption{Disturbance $D$ versus morphological parameter $M_\mathrm{C}$ from \citet{Campitiello2022} for the CHEX-MATE sample and the AMALGAM subsample covered by LoTSS-DR3 and MeerKAT. The grey line and shaded region show the best-fitting BCES relation and its uncertainty.}
\label{fig: M_vs_D_scatter}
\end{figure}

While \citet{Campitiello2022} combined four morphological indicators into $M_\mathrm{C}$ (the light concentration $c$, the centroid shift $w$, and the power ratios $P_2/P_0$ and $P_3/P_0$), we evaluate the dynamical state of our sample using only the $c$--$w$ disturbance parameter $D$, since power ratios are more strongly affected by orientation-induced systematic errors and noise. Here we quantify the scatter between the two parameters.

Figure~\ref{fig: M_vs_D_scatter} compares $D$ with $M_\mathrm{C}$ for the CHEX-MATE sample and the AMALGAM subsample. To quantify the level of agreement, we perform a BCES regression fit to the full sample. The best-fitting relation yields a slope of $0.24 \pm 0.01$ and an intercept of $0.54 \pm 0.01$, with an intrinsic scatter of $\sigma_{\rm int} = 0.09$. The two parameters are tightly correlated, confirming that $D$ traces the same overall dynamical information as $M_\mathrm{C}$, while the intrinsic scatter indicates only moderate additional variance between them.

\subsection{Mass and concentration comparison with Umetsu et al.}
\label{sec: Mass comparison with Umetsu et al.}
\begin{figure}[ht!]
    \centering
    \includegraphics[width=\columnwidth]{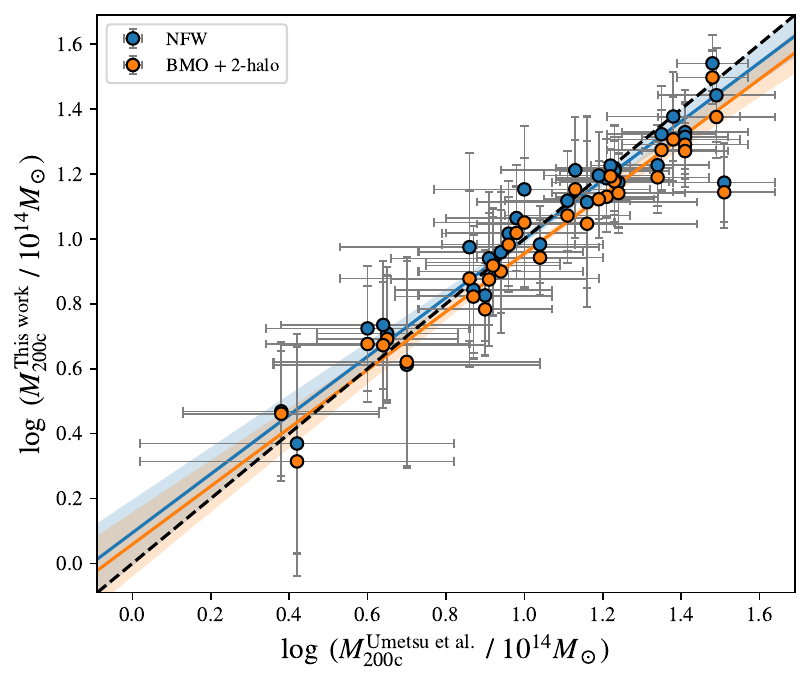}
    \par\medskip
    \includegraphics[width=\columnwidth]{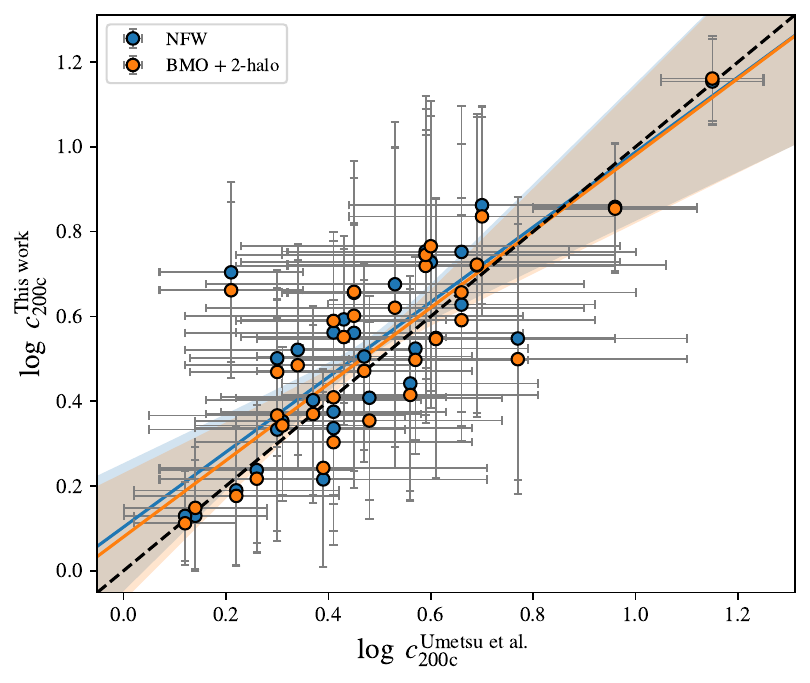}
    \caption{Comparison of the masses (top) and concentrations (bottom) from our X-ray-centred individual profiles with those of \citetalias{Umetsu2026}, for our NFW (blue) and fiducial BMO-plus-two-halo (orange) fits. The solid lines and shaded regions show the best-fitting BCES orthogonal relations and their uncertainties, while the dashed line indicates the one-to-one relation.}
    \label{fig: WLmass_validation}
\end{figure}

\begin{figure}[ht!]
    \centering
    \includegraphics[width=\columnwidth]{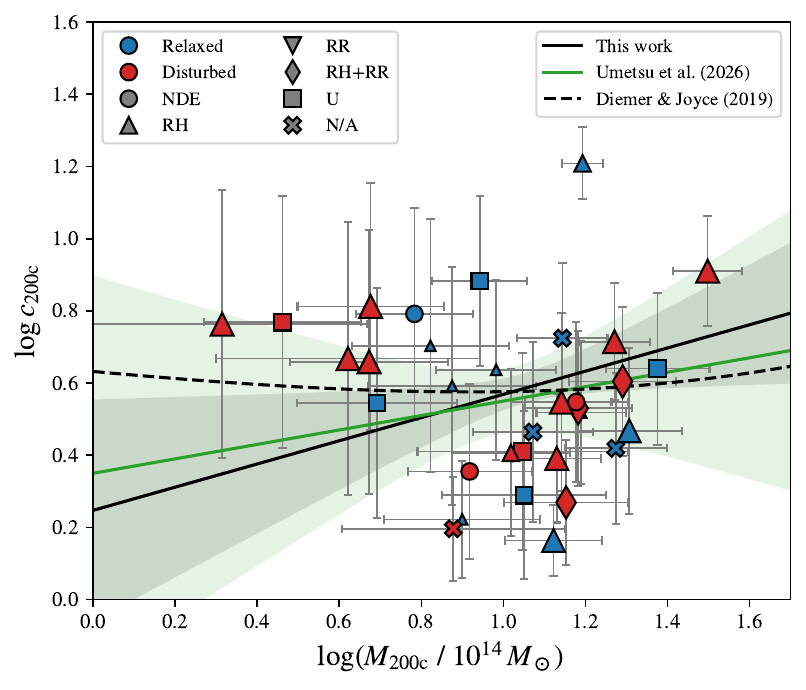}
    \caption{Concentration--mass relation of the individual clusters, from the X-ray-centred BMO-plus-two-halo fits. Concentrations are divided by 0.89 and rescaled to $z = 0.25$ with the redshift dependence of \citetalias{Umetsu2026} (Eq.~\ref{eq: c-M-z}). The black line and shaded region show our BCES($Y|X$) relation and its uncertainty, and the green line and region the relation of \citetalias{Umetsu2026}. The dashed line shows the relation of \citet{DiemerJoyce2019} at $z = 0.25$.}
    \label{fig: single_logc_logM}
\end{figure}

We use individual masses and concentrations to compare our measurements with the analysis of \citetalias{Umetsu2026}, based on the same CHEX-MATE-AMALGAM catalogues, background selections, and X-ray centres. Our fiducial model is a BMO profile plus a two-halo term, whereas \citetalias{Umetsu2026} fitted a centred NFW profile over 0.3--3~$h^{-1}$~cMpc. For this comparison, we also refit our X-ray-centred profiles with a centred NFW profile, including the reduced-shear correction and the LSS covariance.

Since both analyses use the same sources, their measurement errors are correlated. Following \citetalias{Umetsu2026}, we approximate the correlation coefficient of each cluster by the overlap fraction of the two fitted source samples, $\rho = W_{12}/(W_1 W_2)^{1/2}$. Here $W_1$ and $W_2$ are the sums of the weights $w_{\Delta\Sigma}$ of the AMALGAM sources within our radial range and within that of \citetalias{Umetsu2026}, both selected from the same catalogue around the same X-ray centre, and $W_{12}$ is the sum over the sources common to both. We find $\rho = 0.95$ in the median, with a range of 0.69--1.00. The overlap is lowest at high redshift, where our radial range in physical units corresponds to larger comoving radii. We use the same coefficient for the masses and the concentrations. This approximation neglects the different radial weighting of the two fits.

We fit the relations of Fig.~\ref{fig: WLmass_validation} with the BCES orthogonal estimator, including for each cluster the error covariance $\rho\,\sigma_1\sigma_2$, where $\sigma_1$ and $\sigma_2$ are the uncertainties of our measurement and of that of \citetalias{Umetsu2026}. The coefficient uncertainties are the analytic BCES estimates, and the intrinsic scatter is the variance of the residuals minus the variance expected from the measurement errors and their covariance. For the NFW masses, we find a slope of $0.91 \pm 0.10$ and an intercept of $0.09 \pm 0.10$, a mean difference of $\Delta\log M_{200\mathrm{c}} = -0.005 \pm 0.016$ (median $-0.003$), and an intrinsic scatter of 0.06~dex. For the concentrations, the slope is $0.88 \pm 0.31$ and the intercept is $0.10 \pm 0.15$, with an intrinsic scatter of 0.10~dex. Our concentrations are higher on average by $\Delta\log c_{200\mathrm{c}} = 0.047 \pm 0.024$ (median 0.032), a $2\,\sigma$ difference that is small compared with the uncertainties of the individual concentrations, of about 0.2~dex. The intercepts are given at $\log(M_{200\mathrm{c}}/10^{14}\,M_\odot) = 0$ and $\log c_{200\mathrm{c}} = 0$, outside the range of the data, so they are strongly correlated with the slopes, and the mean differences give a more direct comparison. The two analyses therefore give consistent masses, and concentrations that agree within $2\,\sigma$. Since both analyses use the same data, this is a consistency check rather than a test of the absolute mass scale.

Our fiducial BMO-plus-two-halo fits give masses and concentrations close to those of the NFW refits of the same profiles, lower by only $0.046 \pm 0.004$~dex and $0.015 \pm 0.005$~dex, respectively, as expected from the definition of the mass of the truncated profile (0.04 and 0.015~dex). This agrees with \citetalias{Umetsu2026}, who found, using the underlying-NFW definition, nearly indistinguishable projected NFW and BMO-plus-two-halo profiles over their fitting range, which extends to about $1.9\,R_{200\mathrm{c}}$, below the truncation radius, and sub-percent differences between the masses and concentrations recovered by the two models from BAHAMAS mock clusters. Our fiducial masses and concentrations are therefore also close to those of \citetalias{Umetsu2026}, with mean differences of $-0.051 \pm 0.015$~dex (median $-0.048$) in mass, mostly due to the mass definition, and $0.032 \pm 0.024$~dex (median 0.008) in concentration. The corresponding BCES relations have slopes of $0.90 \pm 0.10$ for the masses and $0.90 \pm 0.31$ for the concentrations, and intercepts of $0.06 \pm 0.10$ and $0.08 \pm 0.15$, respectively (Fig.~\ref{fig: WLmass_validation}).

\citetalias{Umetsu2026} constrained the concentration--mass--redshift relation of the CHEX-MATE-AMALGAM sample with a hierarchical Bayesian regression, which forward-models the relation between the WL and true halo masses. We fit our individual concentrations with the same relation,
\begin{equation}
\log\left(\frac{c_{200\mathrm{c}}}{0.89}\right) = \alpha + \beta \log\left(\frac{M_{200\mathrm{c}}}{M_{\rm piv}}\right) + \gamma \log\left(\frac{1+z_{\rm d}}{1+z_{\rm piv}}\right) ,
\label{eq: c-M-z}
\end{equation}
where $M_{\rm piv} = 10^{15}\,M_\odot$ and $z_{\rm piv} = 0.25$ are the pivot mass and redshift. The normalisation $10^{\alpha}$ is the concentration at the pivot, and $\beta$ and $\gamma$ are the slopes of the mass and redshift dependences. The factor 0.89 corrects the underestimate of WL concentrations found by \citetalias{Umetsu2026} on BAHAMAS mock clusters. We apply this factor only to compare the two relations. \citetalias{Umetsu2026} found $\alpha = 0.55 \pm 0.09$, corresponding to $c_{200\mathrm{c}} = 3.53 \pm 0.71$ at the pivot, $\beta = 0.20 \pm 0.54$, $\gamma = -0.13 \pm 1.18$, and an intrinsic scatter of $0.22 \pm 0.04$~dex. Our regression does not aim to improve on this result, but checks that our individual concentrations are consistent with it. We fix $\gamma$ to their value, since the narrow redshift range of our sample does not constrain it. The redshift term then changes the concentrations by less than 0.012~dex.

We fit $\log c_{200\mathrm{c}}$ on $\log M_{200\mathrm{c}}$ with the BCES($Y|X$) estimator, including for each cluster the covariance between the mass and concentration errors, estimated from its MCMC chain. These errors are anticorrelated, with a median correlation coefficient of $-0.63$, which affects the fitted slope. With the pivot at $10^{15}\,M_\odot$, the uncertainty on $\alpha$ includes the covariance between slope and intercept. We find $\alpha = 0.57 \pm 0.04$, corresponding to $c_{200\mathrm{c}} = 3.70 \pm 0.37$ at the pivot, and $\beta = 0.32 \pm 0.29$ (Fig.~\ref{fig: single_logc_logM}), in agreement with \citetalias{Umetsu2026}, although the regressions differ: \citetalias{Umetsu2026} used 41 clusters, modelled the intrinsic scatter and the distribution of true halo masses, and fitted true rather than WL masses, and the two results share the same observations. Both relations are also consistent with the prediction of \citet{DiemerJoyce2019}, which gives $c_{200\mathrm{c}} = 3.76$ at the pivot and is nearly flat over our mass range. Our intrinsic scatter is consistent with zero, because the observed scatter of the individual concentrations is smaller than their measurement errors. This reflects the partial dependence of the individual concentrations on the prior, which limits the interpretation of this regression.

\section{Giant radio haloes in clusters classified as relaxed}
\label{sec: outliers}

Two clusters in our sample, A697 and MACSJ0417, are classified as relaxed based on their X-ray morphology ($D = 0.44$ and $D = 0.39$, respectively, below the median of the sample), yet they host giant radio haloes, with $3R_{\rm e}/R_{500\mathrm{c}}^{\mathrm{SZ}} = 0.33$ and $0.49$, respectively, the former being classified as giant from its extended morphology. This highlights the limitations of a simple binary picture in which giant radio haloes are exclusively associated with major mergers.

A697 lies close to the median disturbance of the AMALGAM subsample, near the relaxed--disturbed boundary ($D = 0.44$).
Independent evidence for the complex dynamical state of A697 comes from \citet{Girardi2006}, who found non-Gaussianity in the galaxy velocity distribution, small-scale substructures in the central region from X-ray and 2D galaxy data, and elongated X-ray emission in the SSE--NNW direction, leading them to conclude that A697 is undergoing multiple mergers occurring mainly along the line of sight with a transverse component, a geometry that would naturally suppress the X-ray morphological signal in projection.
More recently, \citet{Macario2010} reported a steep-spectrum radio halo from deep 325~MHz GMRT observations. While the X-ray morphology does not show the strong asymmetries typically associated with major mergers, it is consistent with a dynamically complex system, and the thermal and non-thermal components are broadly co-spatial, suggesting the system may be a multiple merger whose geometry does not produce a clear X-ray signature in projection. The 2D convergence map (third panel of Fig.~\ref{fig: single_mass_maps_profiles_part2}) reveals a bimodal projected mass distribution, with two WL peaks of significance $\mathrm{S/N}_\kappa^{(\mathcal{R})} = 6.9$ and $5.6$, separated by $3.4$~arcmin (892~kpc, or 2.5~FWHM), and a $\kappa$-aperture ratio $q = 0.90 \pm 0.24$ (Table~\ref{tab: wl 2d properties}). The main WL peak lies only $0.29$~arcmin (${\sim}\,77$~kpc) from the X-ray centre and $0.33$~arcmin (${\sim}\,87$~kpc) from the BCG, while the X-ray and optical centres themselves are separated by just $0.10$~arcmin (${\sim}\,25$~kpc). This tight alignment of the baryonic tracers with the primary dark matter peak suggests that the main halo has retained its core structure, while the secondary convergence detection points to an underlying mass substructure not captured by the X-ray disturbance parameter alone. Together, the steep-spectrum halo and the bimodal mass distribution are more consistent with a system in the late stages of a merger, viewed in a geometry that suppresses the X-ray morphological signal, than with a relaxed cluster.

\citet{Pandge2019} performed a multi-wavelength analysis of MACSJ0417 combining \textit{Chandra}, Subaru, HST, GMRT, and Bolocam data, and found that it is best described as a dissociative merger with a mass ratio of ${\sim}\,6$:1. Despite this ratio, the main cluster has retained a substantial fraction of its gas, with the X-ray, dark matter, and galaxy distributions remaining broadly co-spatial. A cold front and an offset between the SZ and X-ray peaks \citep{Botteon2018} provide additional evidence for sloshing activity induced by the encounter. The 2D convergence map (tenth panel of Fig.~\ref{fig: single_mass_maps_profiles_part3}) again shows a bimodal projected mass distribution, with two WL peaks of significance $\mathrm{S/N}_\kappa^{(\mathcal{R})} = 8.6$ and $4.2$, separated by $3.0$~arcmin (1065~kpc, or 2.2~FWHM), and $q = 0.59 \pm 0.16$. Here, the main WL peak is offset by $0.20$~arcmin (${\sim}\,69$~kpc) from the X-ray centre and $0.18$~arcmin (${\sim}\,63$~kpc) from the BCG, while the X-ray and optical centres are nearly coincident, $0.03$~arcmin (${\sim}\,12$~kpc) apart. The close alignment of the X-ray and optical centres with the dominant dark matter peak, combined with the separation from the secondary mass component, indicates a dissociative merger where the gas and galaxies remain bound to the main cluster component.

The bimodal WL distribution of both clusters provides evidence for ongoing or recent merger activity not fully captured by the X-ray disturbance parameter $D$. This is not surprising: $D$ provides a relative ranking of dynamical state within the CHEX-MATE sample rather than an absolute physical threshold, and the relaxed--disturbed boundary is defined by the median of the AMALGAM subsample, which is on average less disturbed than the parent CHEX-MATE sample. A cluster can therefore sit below the median $D$ and still be undergoing a moderate or late-stage merger whose X-ray signature is suppressed by projection, yet whose turbulence is sufficient to power a giant radio halo. These two systems illustrate that the halo--merger connection is better understood as a continuum rather than a binary.

\section{CHEX-MATE and AMALGAM selection effects}
\label{sec: selection effects}

The CHEX-MATE sample is not a random draw from the halo mass function. As an SZ-selected sample with a high S/N threshold, it preferentially includes massive clusters near the high end of the halo mass function, which are more likely to be dynamically active and to host radio haloes. It therefore already probes an active subset of the cluster population.

The CHEX-MATE-AMALGAM sample consists of the CHEX-MATE clusters covered by the current AMALGAM data products \citepalias{Umetsu2026}, and no selection on the WL S/N is applied. Our 33 clusters are on average less disturbed than the parent CHEX-MATE sample (median $D = 0.47$ against $0.59$), so that the most disturbed systems are less represented, together with the disturbed $\times$ (giant) radio halo population. This difference is found within both tiers, with median values of $D = 0.30$ against 0.59 for Tier~1 and 0.49 against 0.70 for Tier~2, for our clusters and the other CHEX-MATE clusters, respectively, and the $D$ distributions of the two samples differ with $p = 0.008$ (two-sample Kolmogorov--Smirnov test).

Excluding the clusters for which the radio classification is not applicable, the radio halo fraction is $21/29 \simeq 72\%$ in our sample, against $55/88 \simeq 63\%$ among the 95 CHEX-MATE clusters with radio coverage. The trends reported in this work therefore apply to the selected sample. Selection can either weaken or strengthen the observed differences between populations, and a quantitative treatment of the selection function, for example through comparisons with mock catalogues from cosmological simulations, is beyond the scope of this work and will be addressed in future analyses.

\section{Additional materials} \label{sec: Additional materials}

\begin{sidewaystable*}[ht!]
\caption{Summary of X-ray, radio, and optical cluster properties.}
\label{tab: general cluster properties}
\centering
\resizebox{\textheight}{!}{
\begin{tabular}{llcccccccccccccc}
\toprule
Planck Name & Lit. Name & Tier & RA & Dec & $z_{\rm d}$ & $R_{500\mathrm{c}}^{\mathrm{SZ}}$ & Radio class. & $R_{\rm e}$ & RH class. & Dyn. state & $c$ & $w (\mathrm{e}^{-1})$ & $D$ & RA$_{\rm BCG}$ & Dec$_{\rm BCG}$ \\
\midrule

PSZ2 G008.94-81.22 & A2744 & 2 & 3.58 & -30.39 & 0.31 & 4.87 & RH, RR & $0.96 \pm 0.03$ & giant (Re) & disturbed & 0.19 & 0.53 & 0.86 & 3.59 & -30.40 \\
PSZ2 G041.45+29.10 & A2254 & 1 & 259.44 & 19.68 & 0.18 & 6.48 & RH & -- & giant (vis) & disturbed & 0.16 & 0.31 & 0.77 & 259.44 & 19.68 \\
PSZ2 G046.10+27.18 & MACSJ1731 & 2 & 262.91 & 22.86 & 0.39 & 3.86 & RH & -- & giant (vis) & disturbed & 0.15 & 0.22 & 0.71 & 262.92 & 22.87 \\
PSZ2 G046.88+56.48 & A2069 & 1 & 231.03 & 29.89 & 0.11 & 9.40 & RH & $2.87 \pm 0.11$ & giant (Re) & disturbed & 0.14 & 0.33 & 0.79 & 231.10 & 30.01 \\
PSZ2 G049.22+30.87 & RXJ1720 & 1 & 260.04 & 26.63 & 0.16 & 7.15 & RH & -- & mini (vis) & relaxed & 0.62 & 0.01 & 0.00 & 260.04 & 26.63 \\
PSZ2 G053.53+59.52 & A2034 & 1 & 227.55 & 33.51 & 0.11 & 9.58 & RH, U & $1.35 \pm 0.01$ & giant (Re+vis) & disturbed & 0.22 & 0.31 & 0.75 & 227.55 & 33.49 \\
PSZ2 G055.59+31.85 & A2261 & 2 & 260.61 & 32.13 & 0.22 & 5.99 & RH & $0.32 \pm 0.01$ & mini (Re+vis) & relaxed & 0.46 & 0.06 & 0.37 & 260.61 & 32.13 \\
PSZ2 G056.93-55.08 & MACSJ2243 & 2 & 340.84 & -9.60 & 0.45 & 3.70 & RH, RR & $0.88 \pm 0.04$ & giant (Re) & disturbed & 0.17 & 0.25 & 0.72 & 340.83 & -9.59 \\
PSZ2 G077.90-26.63 & A2409 & 1 & 330.22 & 20.97 & 0.15 & 7.46 & RH* & -- & mini (vis) & relaxed & 0.40 & 0.05 & 0.33 & 330.22 & 20.97 \\
PSZ2 G083.29-31.03 & MACSJ2228 & 2 & 337.14 & 20.62 & 0.41 & 3.66 & RH & $0.67 \pm 0.02$ & giant (Re) & disturbed & 0.27 & 0.14 & 0.58 & 337.14 & 20.62 \\
PSZ2 G106.87-83.23 & A2813 & 2 & 10.85 & -20.62 & 0.29 & 4.81 & cRH & -- & unclassified & disturbed & 0.34 & 0.09 & 0.47 & 10.85 & -20.62 \\
PSZ2 G107.10+65.32 & A1758 & 2 & 203.16 & 50.56 & 0.28 & 5.00 & RH, RR & $0.61 \pm 0.03$ & giant (Re+vis) & disturbed & 0.19 & 0.45 & 0.83 & 203.16 & 50.56 \\
PSZ2 G159.91-73.50 & A209 & 2 & 22.97 & -13.61 & 0.21 & 6.63 & RH & $1.20 \pm 0.28$ & giant (Re) & disturbed & 0.31 & 0.19 & 0.63 & 22.97 & -13.61 \\
PSZ2 G172.98-53.55 & A370 & 2 & 39.97 & -1.58 & 0.37 & 3.91 & RH & $0.75 \pm 0.10$ & giant (Re) & disturbed & 0.23 & 0.09 & 0.50 & 39.97 & -1.57 \\
PSZ2 G179.09+60.12 & A1068 & 1 & 160.19 & 39.95 & 0.14 & 7.26 & RH & $0.88 \pm 0.07$ & mini (Re+vis) & relaxed & 0.65 & 0.04 & 0.27 & 160.19 & 39.91 \\
PSZ2 G186.37+37.26 & A697 & 2 & 130.74 & 36.37 & 0.28 & 5.57 & RH & $0.61 \pm 0.02$ & giant (Re+vis) & relaxed & 0.32 & 0.07 & 0.44 & 130.74 & 36.37 \\
PSZ2 G205.93-39.46 & MACSJ0417 & 2 & 64.39 & -11.91 & 0.44 & 3.98 & RH & $0.65 \pm 0.05$ & giant (Re) & relaxed & 0.38 & 0.06 & 0.39 & 64.39 & -11.91 \\
PSZ2 G226.18+76.79 & A1413 & 1 & 178.82 & 23.41 & 0.14 & 8.13 & RH & -- & mini (vis) & relaxed & 0.44 & 0.04 & 0.30 & 178.83 & 23.40 \\
PSZ2 G228.16+75.20 & MACSJ1149 & 2 & 177.40 & 22.40 & 0.55 & 3.24 & RH & -- & giant (vis) & disturbed & 0.21 & 0.30 & 0.74 & 177.40 & 22.40 \\
PSZ2 G238.69+63.26 & A1201 & 1 & 168.23 & 13.43 & 0.17 & 6.21 & RH & -- & giant (vis) & disturbed & 0.28 & 0.24 & 0.68 & 168.23 & 13.44 \\
PSZ2 G313.33+61.13 & A1689 & 2 & 197.87 & -1.34 & 0.18 & 7.42 & RH & -- & unclassified & relaxed & 0.55 & 0.04 & 0.29 & 197.87 & -1.34 \\

\addlinespace

PSZ2 G066.68+68.44 & A1902 & 1 & 215.42 & 37.29 & 0.16 & 6.22 & NDE & -- & -- & relaxed & 0.47 & 0.03 & 0.25 & 215.42 & 37.29 \\
PSZ2 G073.97-27.82 & A2390 & 2 & 328.40 & 17.69 & 0.23 & 6.22 & NDE & -- & -- & disturbed & 0.44 & 0.11 & 0.49 & 328.40 & 17.70 \\
PSZ2 G087.03-57.37 & A2631 & 2 & 354.41 & 0.27 & 0.28 & 4.93 & NDE & -- & -- & disturbed & 0.26 & 0.31 & 0.74 & 354.42 & 0.27 \\

\addlinespace

PSZ2 G028.89+60.13 & A2009 & 1 & 225.08 & 21.37 & 0.15 & 6.94 & U & -- & -- & relaxed & 0.52 & 0.02 & 0.13 & 225.08 & 21.37 \\
PSZ2 G050.40+31.17 & A2259 & 1 & 260.04 & 27.67 & 0.16 & 6.40 & U & -- & -- & disturbed & 0.36 & 0.11 & 0.51 & 260.04 & 27.67 \\
PSZ2 G067.17+67.46 & A1914 & 1 & 216.51 & 37.83 & 0.17 & 7.35 & U & -- & -- & relaxed & 0.48 & 0.03 & 0.25 & 216.49 & 37.82 \\
PSZ2 G187.53+21.92 & A586 & 1 & 113.08 & 31.63 & 0.17 & 6.60 & U & -- & -- & relaxed & 0.48 & 0.03 & 0.24 & -- & -- \\
PSZ2 G340.36+60.58 & A1835 & 2 & 210.26 & 2.88 & 0.25 & 5.74 & U & -- & -- & relaxed & 0.62 & 0.02 & 0.10 & 210.26 & 2.88 \\

\addlinespace

PSZ2 G072.62+41.46 & A2219 & 2 & 250.08 & 46.71 & 0.23 & 6.73 & N/A & -- & -- & relaxed & 0.32 & 0.05 & 0.36 & 250.08 & 46.71 \\
PSZ2 G092.71+73.46 & A1763 & 2 & 203.83 & 41.00 & 0.23 & 5.98 & N/A & -- & -- & relaxed & 0.29 & 0.05 & 0.37 & 203.83 & 41.00 \\
PSZ2 G111.61-45.71 & MS0015 & 2 & 4.64 & 16.44 & 0.55 & 3.09 & N/A & -- & -- & relaxed & 0.23 & 0.06 & 0.43 & 4.64 & 16.44 \\
PSZ2 G124.20-36.48 & A115 & 1+2 & 13.96 & 26.41 & 0.20 & 6.54 & N/A & -- & -- & disturbed & 0.30 & 0.90 & 0.93 & -- & -- \\

\bottomrule
\end{tabular}
}
\tablefoot{$R_{500\mathrm{c}}^{\mathrm{SZ}}$ and $R_{\rm e}$ are expressed in arcminutes. Radio classification: (c)RH = (candidate) radio halo, RR = radio relic, NDE = no diffuse emission, U = uncertain, N/A = classification not applicable. The method used for the radio halo size class is given in brackets: Re for $R_{\rm e}$, vis for visual inspection. -- indicates unavailable data.}
\end{sidewaystable*}

\clearpage

\begin{sidewaystable*}[ht!]
\caption{Summary of 2D weak lensing cluster properties.}
\label{tab: wl 2d properties}
\centering
\resizebox{\textheight}{!}{
\begin{tabular}{llcccccccccccc}
\toprule
Planck Name & Lit. Name & FWHM & S/N$_\kappa^{<R_{500\mathrm{c}}}$ & RA$_{\mathrm{WL}}$ & Dec$_{\mathrm{WL}}$ & S/N$_{\kappa,\rm min}$ & $\Omega_{\rm min}$ & S/N$^{\rm saddle}_{\kappa,\rm min}$ & $\Delta \theta_{\rm WL\to Xray}$ & $\Delta \theta_{\rm WL\to Opt}$ & $\Delta \theta_{\rm Xray\to Opt}$ & $q$ & $R_{\rm sep}$ \\
\midrule

PSZ2 G008.94-81.22 & A2744 & 553 & 5.52 & 3.57 & -30.40 & 3.02 & 0.31 & 0.124 & $0.079 \pm 0.032$ & $0.083 \pm 0.032$ & 0.131 & -- & -- \\
PSZ2 G041.45+29.10 & A2254 & 316 & 2.20 & 259.45 & 19.66 & 3.51 & 0.00 & $\cdots$ & $0.733 \pm 0.019$ & $0.755 \pm 0.019$ & 0.052 & -- & -- \\
PSZ2 G046.10+27.18 & MACSJ1731 & 447 & 6.94 & 262.91 & 22.87 & 3.13 & 0.73 & 0.002 & $0.157 \pm 0.026$ & $0.115 \pm 0.026$ & 0.074 & -- & -- \\
PSZ2 G046.88+56.48 & A2069 & 236 & 1.05 & 231.03 & 29.91 & 3.56 & 0.00 & $\cdots$ & $0.479 \pm 0.012$ & $0.771 \pm 0.012$ & 0.854 & $0.96 \pm 0.32$ & 296 \\
PSZ2 G049.22+30.87 & RXJ1720 & 321 & 3.40 & 260.03 & 26.62 & 3.36 & 0.66 & 0.137 & $0.070 \pm 0.019$ & $0.070 \pm 0.019$ & 0.006 & $0.73 \pm 0.21$ & 435 \\
PSZ2 G053.53+59.52 & A2034 & 262 & 3.89 & 227.53 & 33.50 & 3.55 & 0.00 & $\cdots$ & $0.790 \pm 0.014$ & $0.759 \pm 0.014$ & 0.138 & $0.91 \pm 0.28$ & 871 \\
PSZ2 G055.59+31.85 & A2261 & 252 & 9.40 & 260.61 & 32.13 & 3.55 & 1.05 & 0.021 & $0.029 \pm 0.013$ & $0.029 \pm 0.013$ & 0.002 & $0.85 \pm 0.12$ & 646 \\
PSZ2 G056.93-55.08 & MACSJ2243 & 421 & 4.69 & 340.83 & -9.60 & 3.10 & 0.39 & $\cdots$ & $0.079 \pm 0.025$ & $0.116 \pm 0.025$ & 0.155 & -- & -- \\
PSZ2 G077.90-26.63 & A2409 & 218 & 4.65 & 330.23 & 20.97 & 3.48 & 1.03 & 0.009 & $0.064 \pm 0.015$ & $0.042 \pm 0.015$ & 0.030 & -- & -- \\
PSZ2 G083.29-31.03 & MACSJ2228 & 404 & 2.80 & 337.14 & 20.63 & 3.15 & 0.22 & 0.182 & $0.126 \pm 0.030$ & $0.107 \pm 0.030$ & 0.033 & -- & -- \\
PSZ2 G106.87-83.23 & A2813 & 367 & 4.41 & 10.85 & -20.62 & 3.15 & 0.87 & 0.006 & $0.027 \pm 0.019$ & $0.056 \pm 0.019$ & 0.083 & $0.57 \pm 0.16$ & 599 \\
PSZ2 G107.10+65.32 & A1758 & 418 & 4.85 & 203.15 & 50.56 & 3.25 & 0.99 & 0.018 & $0.085 \pm 0.022$ & $0.073 \pm 0.022$ & 0.025 & $0.80 \pm 0.21$ & 798 \\
PSZ2 G159.91-73.50 & A209 & 198 & 9.14 & 22.96 & -13.60 & 3.70 & 0.87 & 0.662 & $0.074 \pm 0.012$ & $0.045 \pm 0.012$ & 0.030 & $0.73 \pm 0.15$ & 371 \\
PSZ2 G172.98-53.55 & A370 & 661 & 10.98 & 39.97 & -1.57 & 2.87 & 0.00 & 0.001 & $0.130 \pm 0.036$ & $0.096 \pm 0.036$ & 0.117 & -- & -- \\
PSZ2 G179.09+60.12 & A1068 & 321 & 2.42 & 160.18 & 39.97 & 3.28 & 0.00 & $\cdots$ & $0.123 \pm 0.028$ & $0.448 \pm 0.028$ & 0.326 & -- & -- \\
PSZ2 G186.37+37.26 & A697 & 357 & 6.41 & 130.74 & 36.36 & 3.39 & 1.08 & 0.017 & $0.052 \pm 0.027$ & $0.059 \pm 0.027$ & 0.017 & $0.90 \pm 0.24$ & 892 \\
PSZ2 G205.93-39.46 & MACSJ0417 & 487 & 5.42 & 64.40 & -11.90 & 3.24 & 0.67 & 0.011 & $0.049 \pm 0.024$ & $0.045 \pm 0.024$ & 0.008 & $0.59 \pm 0.16$ & 1065 \\
PSZ2 G226.18+76.79 & A1413 & 198 & 5.23 & 178.82 & 23.40 & 3.60 & 1.27 & 0.018 & $0.113 \pm 0.014$ & $0.114 \pm 0.014$ & 0.005 & $0.86 \pm 0.17$ & 310 \\
PSZ2 G228.16+75.20 & MACSJ1149 & 489 & 7.04 & 177.40 & 22.40 & 2.94 & 0.48 & $\cdots$ & $0.387 \pm 0.029$ & $0.305 \pm 0.029$ & 0.082 & $1.12 \pm 0.22$ & 767 \\
PSZ2 G238.69+63.26 & A1201 & 294 & 1.86 & 168.21 & 13.44 & 3.46 & 0.00 & 0.235 & $0.202 \pm 0.017$ & $0.208 \pm 0.017$ & 0.012 & -- & -- \\
PSZ2 G313.33+61.13 & A1689 & 402 & 8.71 & 197.87 & -1.34 & 3.16 & 2.09 & 0.005 & $0.019 \pm 0.013$ & $0.015 \pm 0.013$ & 0.004 & $0.18 \pm 0.05$ & 993 \\

\addlinespace

PSZ2 G066.68+68.44 & A1902 & 224 & 5.56 & 215.42 & 37.28 & 3.44 & 0.46 & 0.412 & $0.132 \pm 0.018$ & $0.134 \pm 0.018$ & 0.004 & $0.37 \pm 0.14$ & 995 \\
PSZ2 G073.97-27.82 & A2390 & 351 & 5.42 & 328.40 & 17.69 & 3.42 & 1.38 & 0.020 & $0.063 \pm 0.021$ & $0.064 \pm 0.021$ & 0.005 & $0.97 \pm 0.17$ & 609 \\
PSZ2 G087.03-57.37 & A2631 & 336 & 4.56 & 354.40 & 0.26 & 3.25 & 0.84 & 0.061 & $0.178 \pm 0.020$ & $0.116 \pm 0.020$ & 0.113 & -- & -- \\

\addlinespace

PSZ2 G028.89+60.13 & A2009 & 213 & 5.09 & 225.07 & 21.36 & 3.43 & 0.66 & 0.011 & $0.074 \pm 0.017$ & $0.077 \pm 0.017$ & 0.004 & $0.58 \pm 0.18$ & 492 \\
PSZ2 G050.40+31.17 & A2259 & 225 & 2.09 & 260.05 & 27.66 & 3.48 & 0.46 & 0.401 & -- & -- & 0.040 & -- & -- \\
PSZ2 G067.17+67.46 & A1914 & 297 & 5.16 & 216.51 & 37.82 & 3.39 & 1.38 & 0.391 & $0.109 \pm 0.020$ & $0.055 \pm 0.020$ & 0.164 & $0.34 \pm 0.12$ & 1340 \\
PSZ2 G187.53+21.92 & A586 & 303 & 4.20 & 113.08 & 31.64 & 3.41 & 1.11 & 0.181 & $0.041 \pm 0.016$ & -- & -- & $0.44 \pm 0.17$ & 908 \\
PSZ2 G340.36+60.58 & A1835 & 487 & 5.51 & 210.26 & 2.87 & 3.18 & 0.78 & 0.003 & $0.064 \pm 0.025$ & $0.063 \pm 0.025$ & 0.002 & -- & -- \\

\addlinespace

PSZ2 G072.62+41.46 & A2219 & 330 & 5.14 & 250.08 & 46.71 & 3.49 & 1.42 & 0.027 & $0.037 \pm 0.020$ & $0.045 \pm 0.020$ & 0.026 & -- & -- \\
PSZ2 G092.71+73.46 & A1763 & 360 & 5.86 & 203.81 & 40.99 & 3.35 & 0.89 & 0.012 & $0.223 \pm 0.024$ & $0.290 \pm 0.024$ & 0.068 & -- & -- \\
PSZ2 G111.61-45.71 & MS0015 & 478 & 6.52 & 4.64 & 16.44 & 2.87 & 0.46 & $\cdots$ & $0.057 \pm 0.033$ & $0.034 \pm 0.033$ & 0.025 & -- & -- \\
PSZ2 G124.20-36.48 & A115 & 358 & 3.92 & 13.96 & 26.40 & 3.28 & 0.49 & 0.208 & $0.769 \pm 0.013$ & -- & -- & -- & -- \\
\bottomrule
\end{tabular}
}
\tablefoot{
FWHM and $R_{\rm sep}$ are given in kpc, $\Omega_{\rm min}$ in arcmin$^2$, and centre offsets are normalised to $R_{500\mathrm{c}}^{\mathrm{SZ}}$. S/N$_{\kappa,\rm min}$, $\Omega_{\rm min}$, and S/N$^{\rm saddle}_{\kappa,\rm min}$ are the thresholds of the three detection steps calibrated for each cluster, and $\cdots$ indicates that the false-detection target is met without step 3. RA$_{\mathrm{WL}}$ and Dec$_{\mathrm{WL}}$ give the WL centre used to centre the WL profiles, whereas the separations are measured from the main WL peak. Uncertainties on the separations are the RMS displacement of the main WL peak within its basin over the bootstrap realisations. $q$ is the $\kappa$-aperture ratio of the second to main WL peaks with its noise uncertainty, and $R_{\rm sep}$ the projected separation of the two peaks. -- indicates unavailable data.
}
\end{sidewaystable*}

\begin{sidewaystable*}[ht!]
\caption{Summary of 1D weak lensing cluster properties.}
\label{tab: wl 1d properties}
\centering
\resizebox{\textheight}{!}{
\begin{tabular}{llccccccccc}
\toprule
Planck Name & Lit. Name & $n_{\rm gal}$ & S/N$_{\Delta\Sigma}^{<4 \mathrm{Mpc}}$ & $M_{200\mathrm{c}}^{\mathrm{Xray}}$ & $M_{200\mathrm{c}}^{\mathrm{Opt}}$ & $M_{200\mathrm{c}}^{\mathrm{WL}}$ & $c_{200\mathrm{c}}^{\mathrm{Xray}}$ & $c_{200\mathrm{c}}^{\mathrm{Opt}}$ & $c_{200\mathrm{c}}^{\mathrm{WL}}$ \\
\midrule

PSZ2 G008.94-81.22 & A2744      &  4.63 &  5.27 & $19.52 \pm 5.89$ & $19.30 \pm 5.87$ & $20.39 \pm 5.89$ &  $3.56 \pm 1.70$ &  $3.13 \pm 1.46$ &  $3.23 \pm 1.34$ \\
PSZ2 G041.45+29.10 & A2254      &  3.94 &  2.69 &  $4.18 \pm 3.10$ &  $4.53 \pm 2.90$ &  $3.30 \pm 3.15$ &  $4.17 \pm 3.63$ &  $4.72 \pm 4.16$ &  $2.54 \pm 2.12$ \\
PSZ2 G046.10+27.18 & MACSJ1731  & 10.92 &  8.15 & $18.65 \pm 3.72$ & $17.38 \pm 3.47$ & $20.93 \pm 4.16$ &  $4.55 \pm 1.69$ &  $6.22 \pm 2.62$ &  $3.07 \pm 0.97$ \\
PSZ2 G046.88+56.48 & A2069      &  4.94 &  1.95 &  $2.06 \pm 1.68$ &  $0.40 \pm 0.36$ &  $2.72 \pm 1.87$ &  $5.24 \pm 4.47$ &  $3.66 \pm 3.28$ &  $4.19 \pm 3.43$ \\
PSZ2 G049.22+30.87 & RXJ1720    &  2.68 &  4.13 &  $6.64 \pm 2.92$ &  $6.20 \pm 2.83$ &  $6.67 \pm 2.76$ &  $4.54 \pm 3.66$ &  $4.37 \pm 3.56$ &  $5.04 \pm 4.02$ \\
PSZ2 G053.53+59.52 & A2034      &  1.13 &  5.04 & $11.14 \pm 6.57$ & $11.89 \pm 6.68$ & $13.92 \pm 7.82$ &  $2.32 \pm 1.46$ &  $2.15 \pm 1.33$ &  $2.04 \pm 1.24$ \\
PSZ2 G055.59+31.85 & A2261      & 12.03 &  8.93 & $15.48 \pm 3.89$ & $15.68 \pm 3.94$ & $18.64 \pm 4.37$ &  $2.94 \pm 1.34$ &  $2.74 \pm 1.30$ &  $1.74 \pm 0.57$ \\
PSZ2 G056.93-55.08 & MACSJ2243  &  9.87 &  6.35 & $15.21 \pm 4.58$ & $15.62 \pm 4.68$ & $12.83 \pm 3.79$ &  $2.96 \pm 1.46$ &  $2.58 \pm 1.32$ &  $4.52 \pm 2.68$ \\
PSZ2 G077.90-26.63 & A2409      &  4.38 &  5.29 &  $7.94 \pm 3.48$ &  $8.16 \pm 3.54$ &  $8.04 \pm 3.23$ &  $1.50 \pm 0.56$ &  $1.56 \pm 0.68$ &  $1.64 \pm 0.75$ \\
PSZ2 G083.29-31.03 & MACSJ2228  & 13.90 &  3.68 &  $4.70 \pm 2.09$ &  $4.97 \pm 2.30$ &  $6.26 \pm 2.61$ &  $3.99 \pm 3.36$ &  $2.29 \pm 1.63$ &  $2.42 \pm 1.77$ \\
PSZ2 G106.87-83.23 & A2813      &  9.75 &  5.78 & $10.43 \pm 3.44$ &  $9.97 \pm 3.45$ &  $9.89 \pm 3.54$ &  $2.26 \pm 1.20$ &  $2.66 \pm 1.69$ &  $2.64 \pm 1.52$ \\
PSZ2 G107.10+65.32 & A1758      &  7.07 &  5.60 & $14.22 \pm 4.95$ & $14.83 \pm 5.07$ & $12.27 \pm 4.51$ &  $1.65 \pm 0.66$ &  $1.68 \pm 0.68$ &  $3.73 \pm 2.51$ \\
PSZ2 G159.91-73.50 & A209       & 16.44 &  8.07 & $13.49 \pm 3.36$ & $14.15 \pm 3.41$ & $15.33 \pm 3.58$ &  $2.20 \pm 0.90$ &  $1.83 \pm 0.63$ &  $1.65 \pm 0.52$ \\
PSZ2 G172.98-53.55 & A370       &  8.47 & 10.74 & $31.45 \pm 6.02$ & $41.62 \pm 7.58$ & $39.82 \pm 7.20$ &  $7.15 \pm 2.51$ &  $3.45 \pm 1.00$ &  $3.42 \pm 0.99$ \\
PSZ2 G179.09+60.12 & A1068      &  3.85 &  3.95 &  $7.50 \pm 3.55$ &  $5.36 \pm 3.50$ &  $7.35 \pm 3.20$ &  $3.52 \pm 2.68$ &  $2.24 \pm 1.66$ &  $4.77 \pm 3.59$ \\
PSZ2 G186.37+37.26 & A697       &  9.98 &  6.66 & $13.25 \pm 3.62$ & $13.19 \pm 3.55$ & $14.02 \pm 3.99$ &  $1.29 \pm 0.29$ &  $1.36 \pm 0.35$ &  $1.31 \pm 0.30$ \\
PSZ2 G205.93-39.46 & MACSJ0417  & 10.48 &  5.96 & $20.26 \pm 6.05$ & $20.67 \pm 5.78$ & $19.64 \pm 5.21$ &  $2.56 \pm 1.36$ &  $2.27 \pm 1.15$ &  $3.53 \pm 1.78$ \\
PSZ2 G226.18+76.79 & A1413      &  6.07 &  7.55 &  $9.60 \pm 3.22$ &  $9.91 \pm 3.51$ &  $9.27 \pm 3.11$ &  $3.90 \pm 2.24$ &  $3.49 \pm 1.91$ &  $4.41 \pm 2.66$ \\
PSZ2 G228.16+75.20 & MACSJ1149  & 13.14 &  5.05 & $13.85 \pm 3.89$ & $13.47 \pm 3.85$ & $12.97 \pm 3.75$ &  $3.05 \pm 1.74$ &  $2.56 \pm 1.21$ &  $3.27 \pm 1.88$ \\
PSZ2 G238.69+63.26 & A1201      &  3.66 &  3.32 &  $4.75 \pm 1.95$ &  $4.86 \pm 1.81$ &  $6.15 \pm 1.63$ &  $5.83 \pm 4.59$ &  $6.37 \pm 5.18$ & $11.70 \pm 5.31$ \\
PSZ2 G313.33+61.13 & A1689      & 11.78 & 11.93 & $15.59 \pm 1.77$ & $15.57 \pm 1.66$ & $15.88 \pm 1.61$ & $14.49 \pm 3.33$ & $15.38 \pm 3.20$ & $14.58 \pm 3.24$ \\

\addlinespace

PSZ2 G066.68+68.44 & A1902      &  5.95 &  5.02 &  $6.07 \pm 1.99$ &  $6.30 \pm 1.94$ &  $6.10 \pm 1.90$ &  $5.56 \pm 3.76$ &  $4.89 \pm 3.25$ &  $6.26 \pm 3.93$ \\
PSZ2 G073.97-27.82 & A2390      &  7.31 &  6.48 & $15.04 \pm 4.35$ & $14.08 \pm 4.25$ & $14.80 \pm 4.12$ &  $3.14 \pm 1.60$ &  $3.40 \pm 1.79$ &  $3.44 \pm 1.86$ \\
PSZ2 G087.03-57.37 & A2631      & 10.79 &  4.95 &  $8.27 \pm 2.88$ &  $6.66 \pm 2.59$ &  $8.51 \pm 2.88$ &  $2.01 \pm 1.12$ &  $2.70 \pm 1.84$ &  $2.47 \pm 1.51$ \\

\addlinespace

PSZ2 G028.89+60.13 & A2009      &  5.23 &  4.03 &  $4.92 \pm 2.22$ &  $4.61 \pm 2.11$ &  $5.21 \pm 2.16$ &  $3.16 \pm 2.31$ &  $3.23 \pm 2.33$ &  $3.02 \pm 2.14$ \\
PSZ2 G050.40+31.17 & A2259      &  6.08 &  3.05 &  $2.89 \pm 1.28$ &  $2.67 \pm 1.40$ &  $2.33 \pm 1.45$ &  $5.27 \pm 4.24$ &  $4.06 \pm 3.37$ &  $2.95 \pm 2.39$ \\
PSZ2 G067.17+67.46 & A1914      &  6.46 &  5.97 &  $8.76 \pm 2.34$ &  $8.79 \pm 2.48$ &  $8.68 \pm 2.51$ &  $6.85 \pm 3.70$ &  $6.42 \pm 3.92$ &  $6.66 \pm 3.79$ \\
PSZ2 G187.53+21.92 & A586       &  3.85 &  5.83 & $11.23 \pm 5.17$ &               -- & $11.66 \pm 4.99$ &  $1.75 \pm 0.94$ &               -- &  $1.89 \pm 1.18$ \\
PSZ2 G340.36+60.58 & A1835      &  3.80 &  7.60 & $23.76 \pm 6.92$ & $24.37 \pm 7.76$ & $26.72 \pm 7.89$ &  $3.88 \pm 1.88$ &  $3.84 \pm 1.98$ &  $3.24 \pm 1.60$ \\

\addlinespace

PSZ2 G072.62+41.46 & A2219      &  7.37 &  6.51 & $11.80 \pm 3.99$ & $12.37 \pm 4.18$ & $12.15 \pm 4.14$ &  $2.60 \pm 1.49$ &  $2.32 \pm 1.24$ &  $2.49 \pm 1.35$ \\
PSZ2 G092.71+73.46 & A1763      &  6.16 &  7.10 & $18.79 \pm 5.39$ & $17.34 \pm 4.95$ & $17.97 \pm 5.15$ &  $2.34 \pm 1.13$ &  $2.86 \pm 1.48$ &  $2.84 \pm 1.41$ \\
PSZ2 G111.61-45.71 & MS0015     & 15.63 &  4.37 & $13.92 \pm 3.53$ & $13.20 \pm 3.53$ & $13.66 \pm 3.58$ &  $4.59 \pm 2.19$ &  $5.14 \pm 2.68$ &  $4.53 \pm 2.19$ \\
PSZ2 G124.20-36.48 & A115       &  3.80 &  4.23 &  $7.55 \pm 4.71$ &               -- &  $8.04 \pm 5.52$ &  $1.41 \pm 0.47$ &               -- &  $1.39 \pm 0.47$ \\

\bottomrule
\end{tabular}
}
\tablefoot{
$M_{200\mathrm{c}}$ is in units of $10^{14}\,M_\odot$ and $n_{\rm gal}$ is given in arcmin$^{-2}$. The superscript on $M_{200\mathrm{c}}$ and $c_{200\mathrm{c}}$ denotes the centre adopted for the corresponding WL mass profile fit (X-ray peak, optical/BCG position, or WL-derived centre). -- indicates unavailable data.
}
\end{sidewaystable*}

\clearpage

\begin{figure*}[p]
    \centering
    \includegraphics[width=\textwidth,height=\textheight,keepaspectratio]{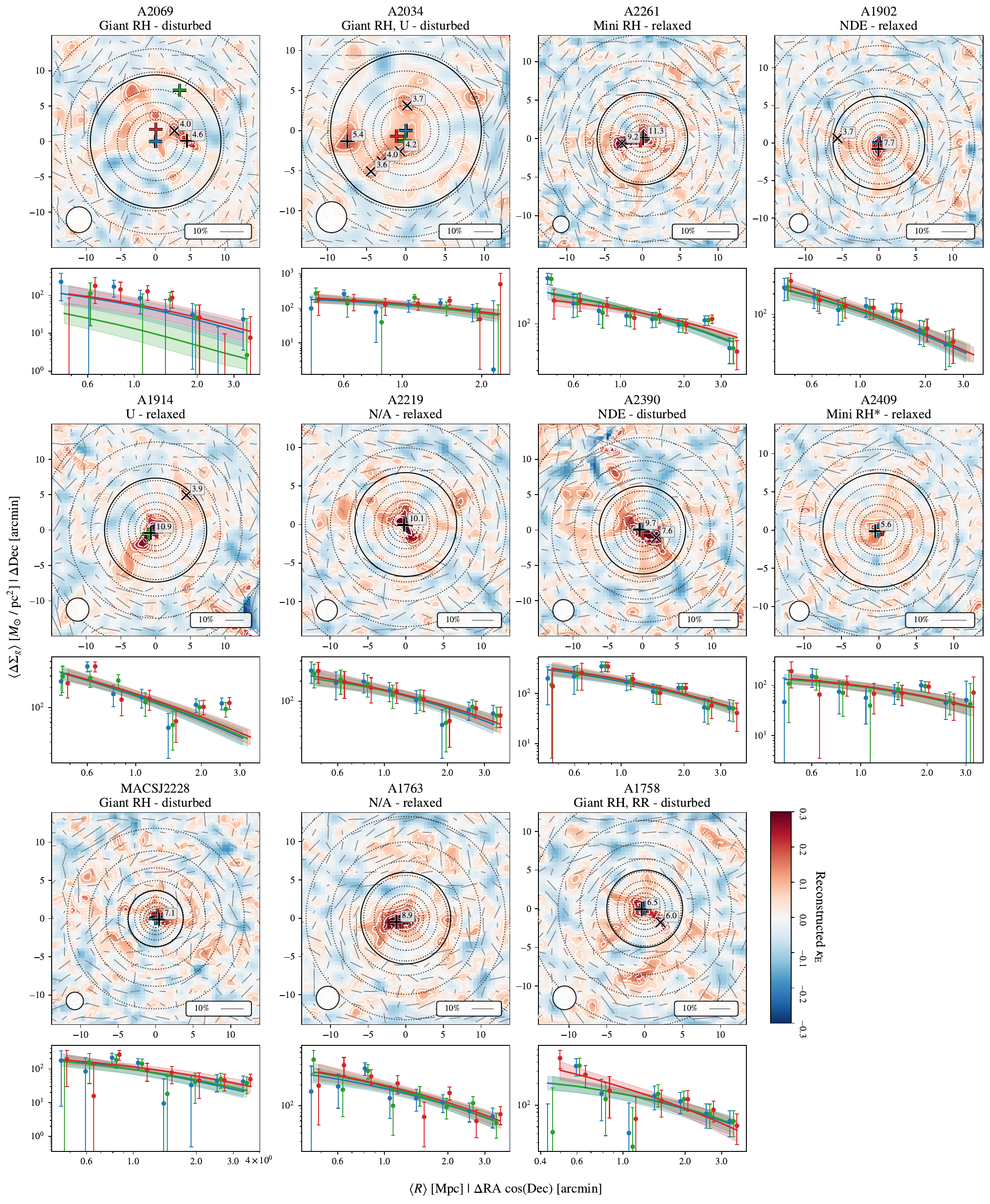}
    \caption{
    Individual WL mass maps and radial profiles for the first 11 clusters of the sample.
    \textit{Top}: WL mass map for each cluster. The blue, green, and red crosses indicate the X-ray, optical, and WL centres, respectively. Black crosses and associated numbers represent WL peak detections and their $\mathrm{S/N}_\kappa^{(\mathcal{R})}$ from the watershed segmentation $\mathcal{R}$. The bottom left white circle shows the FWHM of the Gaussian smoothing kernel, and the bottom right horizontal bar indicates the 10\% reduced shear reference. The black circle represents $R_{500\mathrm{c}}^{\mathrm{SZ}}$.
    \textit{Bottom}: Corresponding WL radial profiles. The coloured points show the profiles measured using the X-ray (blue), optical (green), and WL (red) centres. Solid lines and shaded regions indicate the median and 16th--84th percentiles of the centred model posteriors for each centre choice.
    }
    \label{fig: single_mass_maps_profiles_part1}
\end{figure*}

\begin{figure*}[p]
    \centering
    \includegraphics[width=\textwidth,height=\textheight,keepaspectratio]{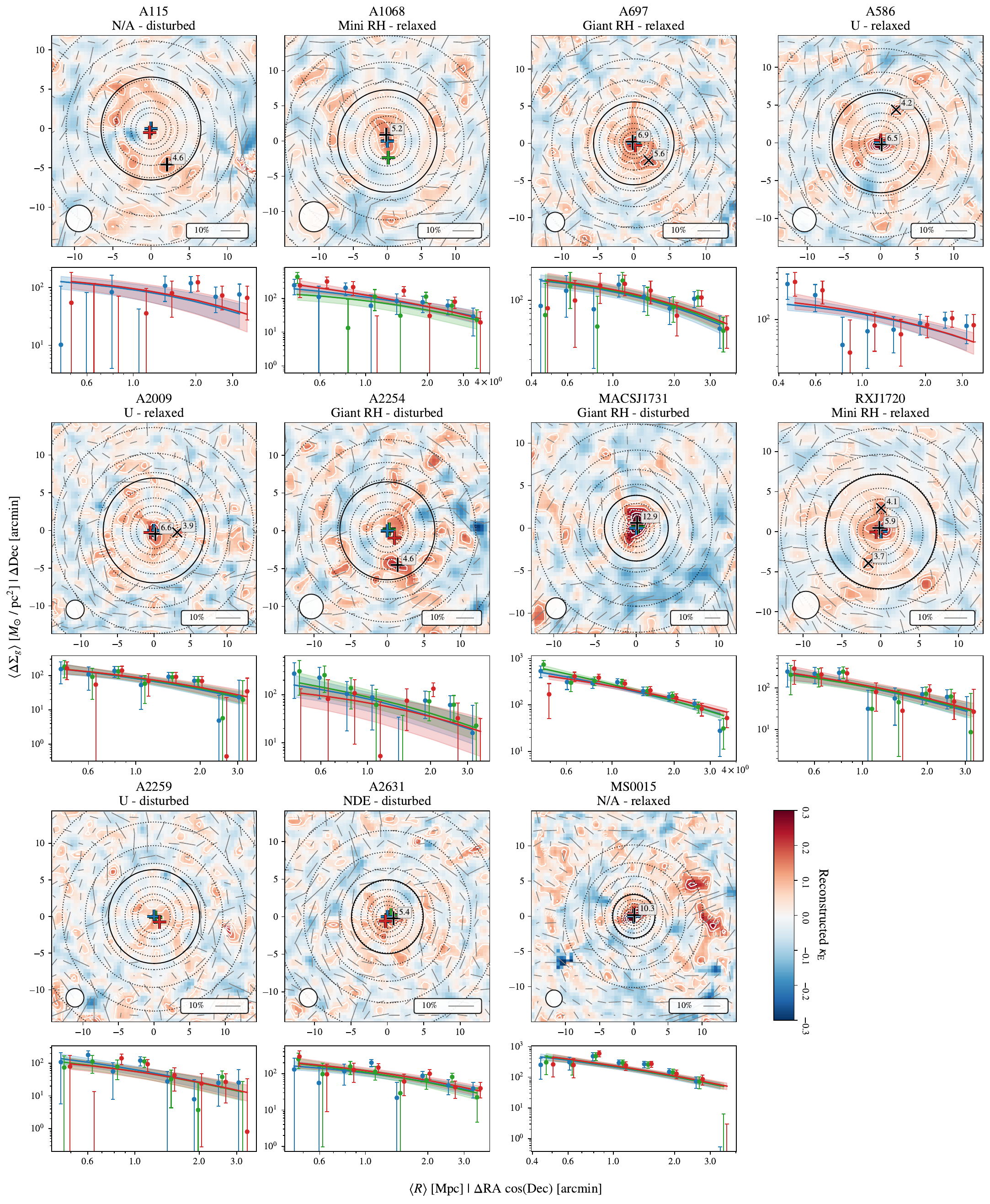}
    \caption{
    As for Fig.~\ref{fig: single_mass_maps_profiles_part1}, but for the next 11 clusters of the sample.
    }
    \label{fig: single_mass_maps_profiles_part2}
\end{figure*}

\begin{figure*}[p]
    \centering
    \includegraphics[width=\textwidth,height=\textheight,keepaspectratio]{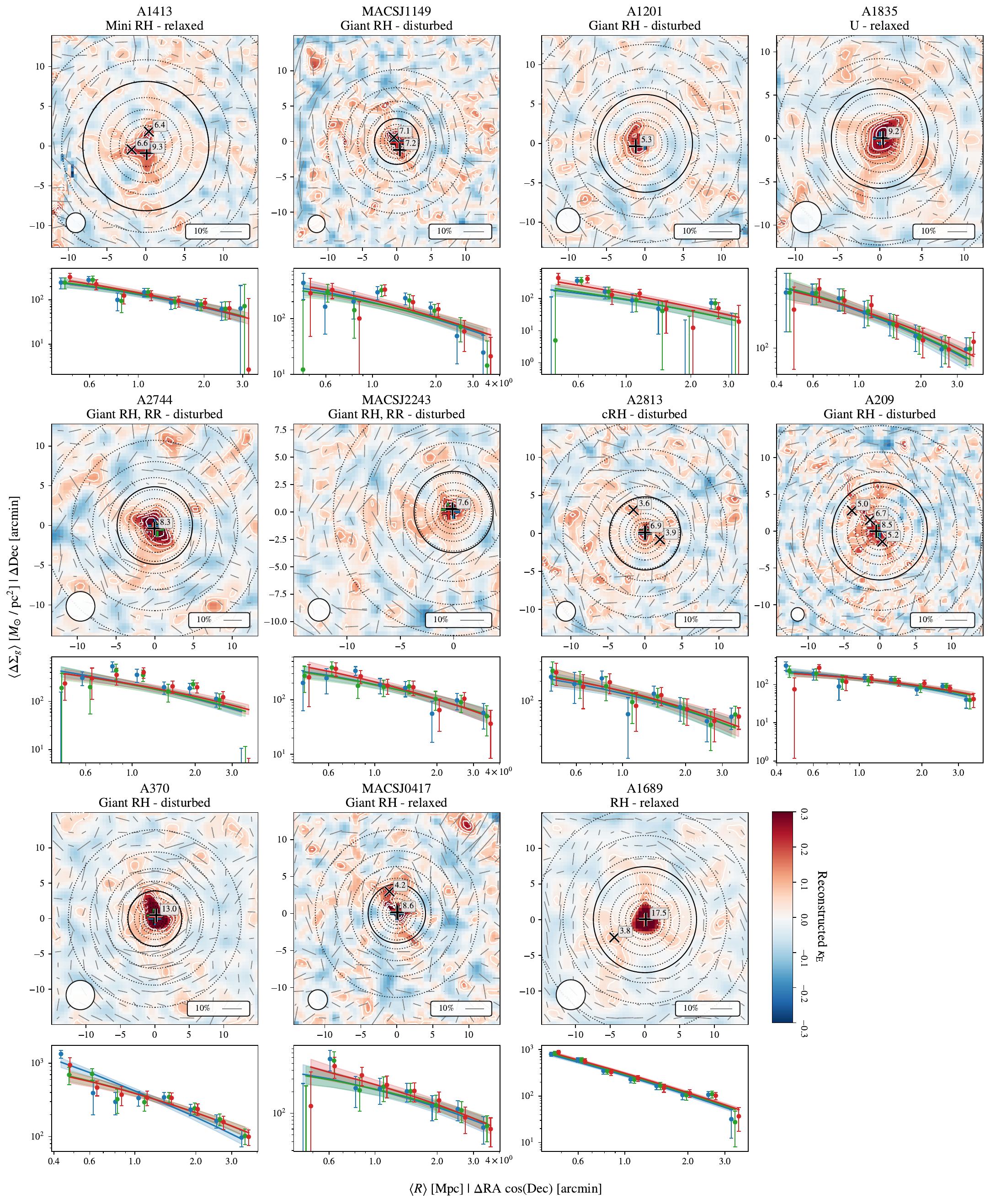}
    \caption{
    As for Fig.~\ref{fig: single_mass_maps_profiles_part1}, but for the last 11 clusters of the sample.
    }
    \label{fig: single_mass_maps_profiles_part3}
\end{figure*}


\label{lastpage}
\end{document}